\RequirePackage{fix-cm}
\documentclass[aps,prd,10pt,twocolumn,preprintnumbers,amsmath,amssymb,nofootinbib,superscriptaddress]{revtex4-1}
\usepackage{comment}
\usepackage{graphicx}
\usepackage{dcolumn}
\usepackage{amssymb,amsmath,bm}
\usepackage{color}
\usepackage{natbib}
\usepackage[colorlinks,linkcolor=red,citecolor=blue,urlcolor=blue ]{hyperref}
\usepackage{multirow}
\usepackage{enumitem}
\usepackage{mathptmx} 
\usepackage[utf8]{inputenc}
\usepackage{tensor}
\usepackage{amssymb} 
\usepackage{lettrine}
\usepackage[normalem]{ulem}
\usepackage{empheq}

\usepackage{graphicx,rotating,hyperref,xcolor,colortbl,bm,amssymb,amsmath}
\usepackage{tabularx}
\usepackage[utf8]{inputenc} 
\usepackage[T1]{fontenc}

\usepackage{dutchcal}

\newcommand{\calh}{{\mathcal{h}}}

\def\beq{\begin{equation}}
\def\eeq{\end{equation}}

\def\bea{\begin{eqnarray}}
\def\eea{\end{eqnarray}}

\def\dd{{\rm d}}
\def\ii{{\rm i}}

\def\AmpGW{{\cal A}}
\def\Diso{\bar{\mathcal{D}}}%
\def\Doppler{\Lambda}%
\def\AmpGWstar{\tilde{\cal P}_\star}
\newcommand{\sinc}{{\rm sinc}}

\newcommand{\be}{\begin{equation}}
\newcommand{\ee}{\end{equation}}

\newcommand{\gr}[1]{{\bm #1}}

\newcommand{\troisj}[6]{\left(\begin{array}{ccc}
      #1 & #2 & #3 \\
      #4 & #5 & #6\end{array}\right)}

\definecolor{rossos}{cmyk}{0,1,1,0.55}
\definecolor{blu}{cmyk}{1,1,0,0.3}
\definecolor{bluc}{cmyk}{1,1,0,0.1}
\definecolor{verde}{cmyk}{0.92,0,0.59,0.25}
\hypersetup{colorlinks, bookmarksopen, bookmarksnumbered,
citecolor=blu, linkcolor=bluc, pdfstartview=FitH, urlcolor=rossos}

\begin{document}

\title{How isotropic is the nanohertz sky? \\Anisotropies and their detectability with pulsar timing arrays}
\author{Giulia Cusin}
\email{cusin@iap.fr}
\affiliation{Institut d'Astrophysique de Paris, UMR-7095 du CNRS et de Sorbonne Universit\'e, Paris, France}
\affiliation{Département de Physique Théorique and Center for Astroparticle Physics, Université de Genève, Quai E. Ansermet 24, CH-1211 Genève 4, Switzerland}
\author{Cyril Pitrou}
\email{pitrou@iap.fr}
\affiliation{Institut d'Astrophysique de Paris, UMR-7095 du CNRS et de Sorbonne Universit\'e, Paris, France}

\date{\today}

\begin{abstract}
\noindent
Pulsar timing arrays (PTAs) have found evidence of a gravitational-wave background through the Hellings--Downs (HD) correlation of the timing residuals. We describe the PTA correlations of an anisotropic background through the multipoles $\AmpGW_{LM}$ of the angular distribution of the gravitons, including the pulsar term and the finite number of pulsars. Averaged over the pairs at fixed separation, the correlation keeps the HD shape for any sky, and the expected anisotropies shift the measured HD curve by much less than its error. We forecast the errors on $\AmpGW_{LM}$ with a Fisher matrix, and give an analytic estimate which reproduces them within $20\%$ up to $L=10$ for an IPTA-like array. The multipoles $L\le2$ are measured mostly by the auto-correlations of the pulsars, provided their noise is known, while for $L\ge3$ the pulsar term acts as a noise, even for noiseless pulsars. For an unresolved background of supermassive black hole binaries, the clustering and the kinematic dipole are out of reach, even with $10^4$ noiseless pulsars and in cross-correlation with galaxy surveys, because of the noise of the reconstructed map. The discreteness of the sources, a signature of their astrophysical origin, is however within reach: the shot noise of the unresolved population could be detected by the SKAO PTA with a signal-to-noise ratio of 4 in ten years, if its pulsars have a timing precision of 30~ns and their noise is known, as shown in a companion paper.
\end{abstract}
\maketitle
\tableofcontents

\section{Introduction}

Pulsar timing arrays (PTAs) have found evidence for a stochastic background of gravitational waves (GWs) at nanohertz frequencies~\cite{NANOGrav:2023gor,EPTA:2023fyk,Reardon:2023gzh,Xu:2023wog}. The evidence rests on the Hellings--Downs (HD) correlation of the timing residuals of pulsar pairs~\cite{Hellings:1983fr}, the signature of a background of GWs. The most likely source is the population of supermassive black hole binaries~\cite{Sesana:2008mz,NANOGrav:2023hfp}, but the HD correlation itself could also be attributed to a primordial stochastic background. Besides the HD correlation, the arrays measure the amplitude and the spectral shape of the background. For the characteristic strain $h_c\propto f^{-2/3}$ of circular binaries driven by GW emission, NANOGrav finds the amplitude $2.4^{+0.7}_{-0.6}\times10^{-15}$ (median and 90\% credible interval) at the frequency $1/{\rm yr}$; with a free spectral index the spectrum is somewhat flatter, and $f^{-2/3}$ lies within its 99\% credible region~\cite{NANOGrav:2023gor}. The amplitudes measured by the different arrays agree within $1\sigma$~\cite{InternationalPulsarTimingArray:2023mzf}.

It is then natural to study the angular distribution of the background to understand its origin. A background produced by discrete sources is anisotropic, since the sources trace the large-scale structure, and their finite number produces what we call hereafter shot noise~\cite{Alonso:2020mva, Cusin:2019jpv,Taylor:2020bumpy,Becsy:2022pkn,Sato-Polito:2023spo,Allen:2024mtn,Cusin:2025xle}. A cosmological background also has angular anisotropies, but with different correlation properties and a typically much smaller amplitude. In addition, in both cases, our motion with respect to the frame of the sources produces a kinematic dipole~\cite{Cusin:2022cbb,Tasinato:2023zcg, Fumagalli:2026kin, Cusin:2024git}. Recent works have computed the shot noise and the clustering of this background~\cite{Lin:2026shot}, the variation of the shot noise between realisations of the population of binaries~\cite{Lin:2026var}, and what the anisotropies can teach us about this population~\cite{Zaldarriaga:2026aniso}, in connection with the search for its brightest sources~\cite{Goncharov:2026joint}. Current searches find no significant anisotropy~\cite{Taylor2015,NANOGrav:2023tcn,Grunthal:2024sor,Chen:2026ppta}, which is not in tension with a background of binaries given the sensitivity of present arrays~\cite{Lemke:2024detect}, and the bounds on the higher multipoles are driven by the prior~\cite{Depta:2024ykq}.

This paper addresses two questions. The first is how anisotropies modify the correlations of the pulsar timing data. The HD curve is replaced by a generalised HD function, which depends on the orientation of each pair of pulsars and not only on its separation~\cite{Mingarelli:2013dsa,Gair:2014rwa,Taylor:2013esa,Grimm:2024lfj,Grimm:2024hgi}, and we show to what extent the HD curve can be recovered in this context. The second is how well anisotropies can be measured, and which of those expected for the PTA background are within reach of current and future arrays. To answer these questions, we describe the background with the distribution function of the graviton gas, whose angular dependence is expanded in multipoles $\AmpGW_{LM}$. We derive the correlations of the timing data for any sky, including the pulsar term and the finite number of pulsars, and we give the estimators of the multipoles of the background and of the HD curve, and their errors (Secs.~\ref{SecTools}--\ref{SecStochastic}). We relate their errors to the variance of the HD correlation discussed in the literature, due to the randomness of the GW field~\cite{Allen:2022dzg,Allen:2022ksj,Pitrou:2024scp} and of the sky~\cite{Grimm:2024lfj,Grimm:2024hgi}.

Our main results are the following. First, anisotropies do not affect the test of the HD correlation. They change the correlation of each pair of pulsars, but once the correlations are averaged over the pairs at fixed separation the HD shape is recovered for any sky, and only the variance changes, by a relative amount $C^{\AmpGW}_L/C^{\AmpGW}_0$ (Sec.~\ref{SecAvBeta}), in agreement with Refs.~\cite{Grimm:2024lfj,Grimm:2024hgi}. For a real array the average runs over a finite number of pairs, and a small part of the anisotropies leaks into the measured curve. For the expected anisotropies this leakage is small: about $10^{-3}$ of the error on the curve for the kinematic dipole, and below $10\%$ for the shot noise of a background of binaries, which is its largest anisotropy (Sec.~\ref{SecVarHD}). 

Second, anisotropies are measured through the multipoles $\AmpGW_{LM}$, for which we give estimators and errors. For a given array the estimation of the errors follows from the Fisher matrix of the timing data (Sec.~\ref{SecCatalogue}). Averaging the covariance of the data over the positions of the pulsars, which we call the stochastic approach, gives an analytic estimate of these errors, accurate to $20\%$ up to $L=10$ for an IPTA-like array, which shows how they scale with the number of pulsars, their noise and the observation time (Sec.~\ref{SecStochastic}). Two limitations are intrinsic. The pulsar term acts as a noise for the multipoles $L\ge3$. Even for noiseless pulsars, they are measured much less precisely than the monopole (Sec.~\ref{SecPerfect}). The multipoles $L\ge3$ are mainly measured from the cross-correlations of different pulsars, while the multipoles $L\le2$ are measured mostly through the auto-correlations of the pulsars, hence only if their noise is known (Sec.~\ref{SecDetection}).

Third, the anisotropies which trace the large-scale structure and our peculiar motion are out of reach. For a background of supermassive black hole binaries we consider what is left once each array has subtracted the binaries that it resolves individually, with the method of~\cite{CusinPitrou:shotnoise} (Sec.~\ref{SecArrPop}). Its clustering is not detectable, even in cross-correlation with galaxy surveys and with $10^4$ pulsars, and its kinematic dipole is smaller than the dipole, of random direction, produced by its shot noise. The limit is the noise of the reconstructed map. Better timing reduces it, but the clustering decreases almost as much: a more precise array measures the background up to higher frequencies, where it resolves the nearby binaries which dominate the clustering on large scales.

Fourth, what pulsar timing arrays can see is the discreteness of the sources. Besides single bright sources, the shot noise of the unresolved background is the only anisotropy within reach, and it tests whether the bulk of the signal, and not only its brightest sources, is made of binaries, since a cosmological background has none. Its detection requires estimators which analyse each frequency separately, developed in a companion paper~\cite{CusinPitrou:shotnoise} (Secs.~\ref{SecShotToDet} and~\ref{SecConclusions}). 

The paper is both a review and a research article. It collects in a single formalism results scattered in the literature: the correlations of the timing data for an anisotropic sky and the generalised HD function~\cite{Mingarelli:2013dsa,Gair:2014rwa,Grimm:2024lfj}, the variance of the HD curve~\cite{Allen:2022dzg,Grimm:2024lfj}, the Fisher forecasts of the multipoles for a given array~\cite{Ali-Haimoud:2020ozu,Ali-Haimoud:2020iyz,Depta:2024ykq}, and the expected anisotropies of a background of binaries~\cite{Sato-Polito:2023spo,Allen:2024mtn,Lemke:2024detect,Cusin:2025xle}.

To our knowledge, the following results are new. The pulsar term limits the measurement of the multipoles $L\ge3$, even for noiseless pulsars, which explains why their errors decrease slowly with the number of pulsars, as found numerically in~\cite{Depta:2024ykq} (Sec.~\ref{SecPerfect}). The stochastic approach is introduced here and validated against the Fisher matrix of a given array (Secs.~\ref{SecStochastic} and~\ref{SecStochVsCat}). We compute the leakage of the anisotropies into the HD curve measured by a real array (Sec.~\ref{SecVarHD} and App.~\ref{AppLeak}). Finally, we forecast the detectability of the anisotropies of the background which remains once the resolved binaries are subtracted, including the noise of the reconstructed map (Sec.~\ref{ToDet}), and we summarise the best detection strategy discussed in~\cite{CusinPitrou:shotnoise}. 

The paper is organised as follows. Section~\ref{definitions} introduces the description of the background, with the expansion of GWs in plane waves, their statistics, the spectrum, and the conditions under which a population of binaries can be treated as a stochastic background. Section~\ref{PulsarRedshift} derives the redshift induced on the signal of a pulsar, with its Earth and pulsar terms, and its relation to the timing residuals. Section~\ref{PulsarCorrelation} computes the correlation of the redshifts of two pulsars for an anisotropic sky, in direction and multipole space, in time and frequency; it then adds the pulsar term, defines the generalised HD function, and ends with polarized backgrounds. Section~\ref{SecTools} collects the statistical tools used in the rest of the paper, namely the likelihood of the data, the Fisher matrix, the estimator which reaches its bound, and marginalised errors. The next three sections compute the errors on the multipoles $\AmpGW_{LM}$, on the HD curve and on the angular power spectrum of the energy density, in three settings. Section~\ref{SecPerfect} considers an ideal array, made of noiseless pulsars. Section~\ref{SecCatalogue} presents the catalogue approach, in which the positions and the noise are those of a given array, and the estimators are built with the full covariance of the timing data, whose Fisher matrix gives the Cram\'er--Rao bound. Section~\ref{SecStochastic} presents the stochastic approach, which gives not the error of a given array but an analytic estimate of it. The two approaches are compared in Sec.~\ref{SecStochVsCat}, and Sec.~\ref{SecVarHD} computes the error on the HD curve measured by a real array and the leakage of the anisotropies into it. In Sec.~\ref{SecDetection} we apply the catalogue and stochastic approaches to an array representative of the third IPTA data release and to EPTA DR2new, after modelling the noise of the pulsars. In Sec.~\ref{ToDet} we estimate the signal-to-noise ratio of the anisotropies of a background of supermassive black hole binaries from a reference population, its shot noise and its clustering, also in cross-correlation with galaxy surveys, and of the kinematic dipole, for current arrays and for those of the SKA era. In Sec.~\ref{SecConclusions} we compare our results with previous work, summarise them and give an outlook. The appendices collect the mathematical tools, several technical derivations, and the data of the EPTA DR2new array. 

\emph{Notation. }Several averages appear in this paper, over different random quantities.
\begin{itemize}
\item $\langle\dots\rangle_{h}$: average over the realizations of the GW field, Gaussian and stationary, for a given distribution of the graviton gas $\mathcal{D}(\gr{k})$, Eq.~\eqref{Defstath}. 
\item $\langle\dots\rangle_{\cal N}$: average over the realizations of the pulsar noise, Eq.~\eqref{Ncorsivo}.
\item $\langle\dots\rangle_{\rm psr}$: average over the positions of the pulsars, drawn uniformly on the sky. This average is used only in the stochastic approach, Sec.~\ref{SecStochastic}, where it gives the pulsar shot noise, App.~\ref{PoissonPulsarAverage}. In the catalogue approach, Sec.~\ref{SecCatalogue}, the positions are those of a given array.
\item $\langle\dots\rangle_\beta$: average over the orientations of a pair of pulsars at fixed separation, Eq.~\eqref{AvOrient}. Unlike the other averages, this one is performed on the data.
\item $\langle\dots\rangle_{\rm cos}$: average over the realizations of the Universe, i.e.\ of the anisotropies $\AmpGW_{LM}$, e.g.\ for a background tracing the large-scale structure.
\end{itemize}
A variance without subscript, ${\rm Var}(X)$, is taken over $\langle\dots\rangle_h$ and $\langle\dots\rangle_{\cal N}$, for the given sky: it is the error of a measurement of our sky. In the stochastic approach it also includes $\langle\dots\rangle_{\rm psr}$, since the positions of the pulsars are then random. A subscript indicates another average, ${\rm Var}_{\rm psr}$ over the positions of the pulsars alone and ${\rm Var}_{\rm tot}$ also over $\langle\dots\rangle_{\rm cos}$. The main symbols are collected in Table~\ref{TabSymbols}.

\begin{table*}
\centering\footnotesize\setlength{\tabcolsep}{3pt}\renewcommand{\arraystretch}{1.2}
\begin{tabularx}{\textwidth}{@{}l>{\raggedright\arraybackslash}X>{\raggedright\arraybackslash}p{2.6cm}@{}}
\hline\hline
Symbol & Meaning & Eq.\\
\multicolumn{3}{@{}l@{}}{\rule{0pt}{2.6ex}\textbf{The background}}\\
$\gr{k}$, $k=2\pi f$ & wave vector of a GW mode, seen coming from $\hat{\gr{k}}$ & \eqref{hijExpansion}\\
$f$ & frequency, conjugate to the time $\eta$ & \eqref{FourierDefinition}\\
$\mathcal{D}(\gr{k})$, $\Diso(k)$, $\AmpGW(\hat{\gr{k}})$, $\AmpGW_{LM}$ & distribution function of the graviton gas, its isotropic part, the angular distribution and its multipoles & \eqref{Defstath}, \eqref{AnisoStat}\\
$\tilde{\cal P}(f)$, $n_\Omega$ & spectral function; spectral index of $\Omega_{\rm GW}$, $n_\Omega=3+\alpha$ ($2/3$ for binaries) & \eqref{DefPf}, \eqref{gamma}\\
$C^{\AmpGW}_L$ & spectrum of our sky, i.e.\ angular power spectrum of the $\AmpGW_{LM}$ & \eqref{AngularSpA}\\
$N^{\rm sh}$, $N_{\rm eff}$ & shot noise of the sources in a frequency bin; effective number of sources, $N^{\rm sh}/C^{\AmpGW}_0=1/N_{\rm eff}$ & \eqref{DefNeff}, Sec.~\ref{SecShotToDet}\\
\multicolumn{3}{@{}l@{}}{\rule{0pt}{2.6ex}\textbf{Pulsars and their redshift}}\\
$\gr{n}_i$, $\chi_i$, $\beta_{ij}$ & direction and distance of pulsar $i$; angle between $\gr{n}_i$ and $\gr{n}_j$ & \eqref{DefPulsarObserver}, \eqref{Defmul}\\
$z=z^{\rm E}-z^{\rm P}$ & pulsar redshift: Earth and pulsar terms & \eqref{DefPulsarObserver}\\
$\tilde z(\gr{n},f)$, $\tilde z_{\ell m}(f)$ & redshift in frequency space, and its multipoles & \eqref{FourierDefinition}, \eqref{ExpansionzlmYlm}\\
$F^{\rm E}_\ell$, $F^{\rm P}_\ell(k\chi)$, $F_\ell$, $\ell_{\max}$ & multipoles of the antenna pattern: Earth, pulsar, total; the pulsar term vanishes beyond $\ell_{\max}\simeq k\chi$ & \eqref{Fellcompact}, \eqref{Fellpulsar}, \eqref{Ftotpattern}\\
\multicolumn{3}{@{}l@{}}{\rule{0pt}{2.6ex}\textbf{Correlations}}\\
$\mu^{\rm E}(\beta)$, $C^{\rm HD,E}_\ell$, $C^{\rm E}_\ell(f)$ & HD curve (Earth term), its multipoles, and the angular power spectrum of the redshift, $\tilde{\cal P}(f)\,C^{\rm HD,E}_\ell$ & \eqref{DefHD}, \eqref{DefClHD}, \eqref{Cz}\\
$\mathcal{M}^{\rm E}(\gr{n}_1,\gr{n}_2)$ & generalised HD function (Earth term) & \eqref{GeneralisedHD}\\
$\mathcal{M}_{LM}$, $\mathcal{M}^{LM}_{ij}$ & generalised overlap reduction functions, for two directions and for a pair of pulsars & \eqref{MLM}, \eqref{GHDexp}\\
$a_{L\ell\ell'}$ & coupling of $\ell$, $\ell'$ by a multipole $L$ of the sky & \eqref{clm}\\
$\mathcal{M}^{\rm E}(\gr{n},\gr{n})$, $q_L$ & Earth-term variance of a pulsar (generalised HD at zero separation), which depends only on $L\le2$; its coefficients & \eqref{Mnn}, \eqref{qL}\\
$\mathcal{M}_{ij}$, $\mu_{ij}$ & correlation of pulsars $i$ and $j$, with the pulsar term, for any sky and for an isotropic sky & \eqref{Mtot}, \eqref{GHDexp}\\
$\mathcal{M}(\gr{n}_1,\gr{n}_2)$ & the same correlation as a function of two directions, used for the multipoles of the data & \eqref{whitemodel}\\
$N^{\rm P}$, $C^{\rm HD}_\ell$ & shot noise of the pulsar term, $4\pi/(3N_p)$; spectrum of the data, $C^{\rm HD,E}_\ell+N^{\rm P}$ & \eqref{DefNP}, \eqref{DefClHDtot}\\
$\ell_{\rm cut}$, $\ell_\star$ & highest multipole $\ell$ of the data, $(\ell_{\rm cut}+1)^2\simeq N_p$; multipole above which $N^{\rm P}$ dominates, $(3N_p)^{1/4}$ & Sec.~\ref{MuPulsar}\\
\multicolumn{3}{@{}l@{}}{\rule{0pt}{2.6ex}\textbf{Data and noise of an array}}\\
$N_p$, $N_f$ & number of pulsars and of frequency modes & \eqref{NfPerfect}\\
$\tilde{\cal P}^{\rm pos}(f_1,f_2)$ & spectral function of the residuals after the fit of the timing model & \eqref{DefSpolf1f2}\\
${\cal N}_i$, ${\cal N}$, $w_i$, $N^{\rm psr}_\ell$ & noise of pulsar $i$, weighted noise, weights, pulsar shot noise & \eqref{Ncorsivo}--\eqref{DefNoisef}, \eqref{Cp}\\
\multicolumn{3}{@{}l@{}}{\rule{0pt}{2.6ex}\textbf{Estimators and forecasts}}\\
$\hat\Gamma(\beta)$, $N_\beta$ & estimator of the HD curve; number of pairs of pulsars in an angular bin & \eqref{Gammahat}, \eqref{Gammabin}\\
$\mathcal{F}_{AB}$ & Fisher matrix of the parameters $\lambda_A$ & \eqref{FisherDef}\\
$\sigma_L$, ${\cal N}^{\Omega_{\rm GW}}_L$ & error on $\AmpGW_{LM}$; noise spectrum of the map of the energy density & \eqref{sigmaLregimes}, \eqref{VarA}, \eqref{NellOmega}\\
$L_{\max}$ & highest multipole $L$ of the angular distribution $\AmpGW_{LM}$ included in the analysis; we take $L_{\max}=\lfloor\sqrt{N_p}\rfloor$ & Sec.~\ref{SecFisherVar}  \\
\hline\hline
\end{tabularx}
\caption{Main symbols, and the equations where they are defined. A tilde denotes a Fourier transform, a hat an estimator (or a unit vector, $\hat{\gr{k}}$).}
\label{TabSymbols}
\end{table*}

\section{GW background: general concepts and definitions}\label{definitions}

A PTA does not see gravitational waves directly. It measures the arrival times of the pulses, whose residuals are the time integral of the redshift imprinted by the GWs on the signal of each pulsar, along the line of sight from the pulsar to the observer (Sec.~\ref{PulsarRedshift}). Before computing this redshift, we need a description of the background itself. Since the pulsars are galactic objects, we neglect the cosmological expansion and take spacetime to be flat, so that GWs satisfy $\Box h_{ij}=0$ with the flat-space d'Alembertian. We expand them on tensor plane waves (Sec.~\ref{GWExp}), give the statistics of the amplitudes of these waves (Sec.~\ref{stat}), and introduce the three quantities used throughout the paper, which are the distribution function of the gravitons $\mathcal{D}(\gr{k})$, the multipoles $\AmpGW_{LM}$ of its angular dependence, and the spectral function $\tilde{\cal P}(f)$ (Sec.~\ref{Omega}). We end with the conditions under which a population of binaries can be described as such a stochastic background (Sec.~\ref{SecValidity}).

\subsection{GW mode expansion}\label{GWExp}

GWs are tensor perturbations of the metric, which we expand on tensor-valued harmonic functions. In flat space, the harmonic functions of a wave travelling along the $z$ axis are\footnote{This normalization is the usual one for a stochastic GW background. It differs from the one used for the tensor modes of the CMB in~\cite{Hu:1997hp,Pitrou:2019ifq}.}
\be\label{defQ}
Q_{ij}^{(\pm 2)}({\bm k} = k \gr{e}_z,{\bm x}) =e^{(\pm 2)}_{ij}(\gr{e}_z) {\rm
  e}^{\ii {\bm k} \cdot {\bm x}}\,,
\ee
where the helicity tensor basis is 
\be\label{DefPolarization}
e^{(\pm 2)}_{ij}(\gr{e}_z) \equiv (e^x_i \pm \ii e^y_i) (e^x_j \pm \ii e^y_j)\,.
\ee

For any other direction of propagation, the construction is rotated. If the mode direction is $\hat{\gr{k}}=(\theta_k,\phi_k)$, then we use the rotation $R_{\hat{\gr{k}}}=R(\phi_k,\theta_k,0)$, with the Euler angles defined in~\eqref{DefEulerAngles}, and define 
\be\label{DefQijGeneral}
Q_{ij}^{(\pm 2)}({\bm k},\gr{x}) = R_{\hat{\gr{k}}}[Q_{ij}^{(\pm 2)}(k \bm{e}_z,\gr{x})]\,.
\ee
A harmonic function in a general direction is thus the rotated helicity basis times the plane wave,
\begin{subequations}
\begin{align}
Q_{ij}^{(\pm 2)}({\bm k},{\bm x}) &\equiv e^{(\pm 2)}_{ij}(\hat{\gr{k}}) {\rm
  e}^{\ii {\bm k} \cdot {\bm x}}\,,\label{DefGeneralQij}\\
e^{(\pm 2)}_{ij}(\hat{\gr{k}}) &\equiv (R_{\hat{\gr{k}}})_i^{\,\,k} (R_{\hat{\gr{k}}})_j^{\,\,l} e^{(\pm 2)}_{kl}(\gr{e}_z)  \,.
\end{align}
\end{subequations}
Reversing the direction exchanges the helicities and conjugates the harmonic function,
\begin{subequations}
\bea\label{rotQ}
e^{(\pm 2)}_{ij}(-\hat{\gr{k}}) &=&e^{(\mp 2)}_{ij}(\hat{\gr{k}}) \,,\\
Q_{ij}^{(\pm 2)}(-{\bm k},\gr{x}) &=& Q_{ij}^{(\pm 2) \star}({\bm k},\gr{x})\,.\label{ConjugateQij}
\eea
\end{subequations}

Here $-\hat{\gr{k}}$ has the angles $(\pi-\theta_k,\phi_k+\pi)$. The basis vectors attached to a direction $\hat{\gr{k}}$ are the rotated ones, $R_{\hat{\gr{k}}}\gr{e}_x=\gr{e}_\theta$ and $R_{\hat{\gr{k}}}\gr{e}_y=\gr{e}_\phi$, the unit vectors of the spherical coordinates at $\hat{\gr{k}}$. At $-\hat{\gr{k}}$ they are $(\gr{e}_\theta,-\gr{e}_\phi)$. The second one changes sign, which exchanges the two helicities and gives~\eqref{rotQ}.%

With this basis, a GW background can be decomposed into plane waves coming from different directions in several equivalent ways, depending on how the time dependence is treated~\cite{Pitrou:2024scp}. We decompose it, in the local Minkowski spacetime with time coordinate $\eta$, into travelling (progressive) plane waves, each with the phase $k\eta+\gr{k}\cdot\gr{x}$,
\be\label{hijExpansion}
h_{ij}(\eta,\gr{x}) = {\rm Re} \left(\int \frac{\dd^3 \gr{k}}{(2\pi)^3} \sum_{m=\pm 2}
h^{(m)}(\gr{k}) {\rm e}^{\ii k \eta}Q_{ij}^{(m)}(\gr{k},\gr{x}) \right)\,,
\ee
with $Q^{(m)}_{ij}$ given by~\eqref{DefGeneralQij}. The amplitude $h^{(m)}(\gr{k})$ multiplies a plane wave travelling in the direction $-\hat{\gr{k}}$, i.e.\ seen coming from $\hat{\gr{k}}$.\footnote{Eq.~(7.1) of Allen~\cite{Allen:2024bnk} is a similar decomposition, but it uses negative frequencies where we use the two helicities, and a different normalization.}

Finally, we introduce the combination
\be\label{DefH}
H^{(m)}(\gr{k},\eta) \equiv \frac{1}{2}\left(h^{(m)}(\gr{k}){\rm
    e}^{\ii k \eta}+h^{(-m)\star}(\gr{k}){\rm  e}^{-\ii k \eta}\right)\,,
\ee
which satisfies 
\be\label{PropertyH}
H^{(m)\star}(\gr{k},\eta)  = H^{(-m)}(\gr{k},\eta)\,.
\ee
This combination has a simple meaning. Since $e^{(m)\star}_{ij}=e^{(-m)}_{ij}$, Eq.~\eqref{hijExpansion} reads, at any position,
\be\label{hijGeneral}
h_{ij}(\eta,\gr{x})=\int\frac{\dd^3\gr{k}}{(2\pi)^3}\sum_{m=\pm2}H^{(m)}(\gr{k},\eta+\hat{\gr{k}}\cdot\gr{x})\,e^{(m)}_{ij}(\hat{\gr{k}})\,,
\ee
and at the observer, $\gr{x}=0$,
\be\label{hijObserver}
h_{ij}(\eta,\gr{0})=\int\frac{\dd^3\gr{k}}{(2\pi)^3}\sum_{m=\pm2}H^{(m)}(\gr{k},\eta)\,e^{(m)}_{ij}(\hat{\gr{k}})\,.
\ee
Thus $h^{(m)}(\gr{k})$ is the constant complex amplitude of the wave of helicity $m$ coming from $\hat{\gr{k}}$, while $H^{(m)}$ is the coefficient of $e^{(m)}_{ij}(\hat{\gr{k}})$ in the real field, which depends on time and position only through the phase $k(\eta+\hat{\gr{k}}\cdot\gr{x})$ of the travelling wave. In the basis of linear polarizations below, the relation between the two is the usual one between a real quantity and its complex notation, Eq.~\eqref{HReh}. 

The plus and cross polarizations, which are linear polarizations, are defined by

\begin{align}
e^{(\pm2)}_{ij}(\hat{\gr{k}})&=e^+_{ij}(\hat{\gr{k}})\pm\ii e^\times_{ij}(\hat{\gr{k}})\,,\nonumber\\
e^+_{ij}(\hat{\gr{k}})&=e^\theta_ie^\theta_j-e^\phi_ie^\phi_j\,,\quad e^\times_{ij}(\hat{\gr{k}})=e^\theta_ie^\phi_j+e^\phi_ie^\theta_j\,,
\end{align}
where $e^\theta_i$ and $e^\phi_i$ are the components of the unit vectors $\gr{e}_\theta=R_{\hat{\gr{k}}}\gr{e}_x$ and $\gr{e}_\phi=R_{\hat{\gr{k}}}\gr{e}_y$ of the spherical coordinates at $\hat{\gr{k}}$. For $\hat{\gr{k}}=\gr{e}_z$ they are $e^x_i$ and $e^y_i$, as in~\eqref{DefPolarization}. On this basis, the amplitudes $h^{+,\times}$ and the fields $H^{+,\times}$ are related to the helicity ones by
\begin{subequations}
\begin{align}
h^{(\pm 2)}(\gr{k}) &= \frac12\left[h^+(\gr{k}) \mp \ii h^\times(\gr{k})\right]\,,\\
H^{(\pm2)}(\gr{k},\eta) &= \frac12\left[H^+(\gr{k},\eta) \mp\ii H^\times(\gr{k},\eta)\right]\,.
\end{align}
\end{subequations}
and to each other by
\be\label{HReh}
H^{+,\times}(\gr{k},\eta ) = {\rm Re}\left(h^{+,\times}(\gr{k}) \,{\rm e}^{\ii k \eta}\right)\,.
\ee

\subsection{Statistics of the GW background}\label{stat}

For an unpolarized and stationary background, the two-point function of the wave modes satisfies the following relations  
\begin{align}\label{Defstath}
\langle h^{(m)}(\gr{k}) h^{(m')\star}(\gr{k}')\rangle_{h} &=
(2\pi)^3 \delta_{m m'} \delta(\gr{k}-\gr{k}')2 \mathcal{D}(\gr{k})\,,\nonumber\\
\langle h^{(m)}(\gr{k}) h^{(m')}(\gr{k}')\rangle_{h}&=0\,,
\end{align}
which are two independent rules. The second does not follow from the first, since $h^{(m)\star}(\gr{k})$ is not related to $h^{(-m)}(\gr{k})$. The average $\langle\dots\rangle_{h}$ is the ensemble average over the realizations of the GW background, for a given distribution $\mathcal{D}(\gr{k})$; the other averages used in this paper are listed in the Introduction. A polarized background has in addition a difference between the intensities of the two helicities (circular polarization) or a correlation between them (linear polarization); what changes in that case is given in Sec.~\ref{SecPolarized}.

The  $2$-point function of the modes $H^{(m)}$ 
can be derived from their definition
~\eqref{DefH}
\bea\label{EqStatH}
\langle H^{(m)}(\gr{k},\eta) H^{(m')\star}(\gr{k}',\eta')\rangle_{h} &=\delta_{m m'} (2\pi)^3 \delta(\gr{k}-\gr{k}')\nonumber\\
&\times \mathcal{D}(\gr{k}) \cos[k (\eta-\eta')]\,.
\eea
The correlation depends on time only through $\eta-\eta'$, as a consequence of the assumed stationarity. The correlation $\langle H^{(m)} H^{(m')}\rangle_{h}$ is not independent, since it follows from property~\eqref{PropertyH}.

\subsection{GW background spectrum}\label{Omega}

The GW spectrum $\mathcal{D}(\gr{k})$ of Sec.~\ref{stat} can be interpreted, up to some factors and powers of $\gr{k}$, as the distribution function of a gas of gravitons. For PTA observations, this implicitly promotes $\mathcal{D}(\gr{k})$ to a local function $\mathcal{D}(\gr{k},\gr{x}=0)$ at the observer position, identified with the position of the pulsar network. The set of pulsars is treated as very localized, which is valid only if the sources are very far compared with the distance between pulsars (local detector assumption). The same is done when defining a distribution function from quantum field theory, where the occupation number average, global in full generality, is then localized (e.g.\ with a Wigner transform), see~\cite{Fidler:2017pkg,Pitrou:2019hqg}.

Let us parametrize the angular dependence of the distribution function as
\be\label{AnisoStat}
\mathcal{D}(\gr{k}) = \Diso(k) \AmpGW(\hat{\gr{k}})\,,\quad \AmpGW(\hat{\gr{k}}) = \sum_{LM} \AmpGW_{LM} Y_{LM}(\hat{\gr{k}})\,,
\ee
where $k=|\gr{k}|$ and $\AmpGW_{L\,-M}=(-1)^M\AmpGW_{LM}^\star$ since the GW spectrum is real valued. This decomposition assumes the existence of a factorization between a spectral shape $\Diso(k)$ and an angular-dependent function $\AmpGW(\hat{\gr{k}})$, which we call the angular distribution of the gravitons. It means that the angular pattern of the background is the same at all frequencies.\footnote{The correlations derived below hold without it, frequency by frequency, with $\AmpGW_{LM}\to\AmpGW_{LM}(f)$, and it is needed only when frequencies are combined (Secs.~\ref{SecTools} and~\ref{SecShotToDet}).}  We stress that only the product $\Diso(k)\AmpGW(\hat{\gr{k}})$ is fixed by $\mathcal{D}(\gr{k})$: multiplying $\Diso$ by a constant and dividing $\AmpGW$ by the same constant leaves $\mathcal{D}(\gr{k})$ unchanged. We fix this constant by requiring the average of $\AmpGW$ over the directions to be one, i.e.\ $\AmpGW_{00}=\sqrt{4\pi}$, since $Y_{00}=1/\sqrt{4\pi}$. The quantity $\Diso(k)$ is then the average of $\mathcal{D}(\gr{k})$ over the directions, its isotropic part.

The energy density of GWs is~\cite{Isaacson:1968zza,Maggiore:1900zz}
\be\label{rhoGW}
\rho_{\rm GW}=\frac{\langle\partial_\eta h_{ij}\,\partial_\eta h^{ij}\rangle_{h}}{32\pi G}=\frac{1}{4\pi G}\int\frac{\dd^3\gr{k}}{(2\pi)^3}\,k^2\mathcal{D}(\gr{k})\,,
\ee
where the second equality follows from~\eqref{hijObserver} and~\eqref{EqStatH}, with $e^{(m)}_{ij}e^{(m)\star}_{ij}=4$. With $\gr{k}=2\pi f\gr{n}$, i.e.\ $\dd^3\gr{k}=(2\pi)^3f^2\dd f\,\dd^2\gr{n}$, the energy density per unit frequency and per unit solid angle is $(\pi/G)f^4\mathcal{D}(2\pi f\gr{n})$. The background energy density parameter is this quantity per logarithmic interval of frequency, in units of the critical density $\rho_c=3H_0^2/(8\pi G)$,
\be\label{Omegatot}
\Omega_{\rm GW}(\gr{n}, f)\equiv\frac{f}{\rho_c}\frac{\dd^3 \rho_{\rm GW}}{\dd^2 \gr{n}\,\dd f}(\gr{n}, f)\,,
\ee
and with~\eqref{AnisoStat} it reads
\begin{align}\label{OmegaA}
\Omega_{\text{GW}}(\gr{n}, f)&=\frac{8\pi^2}{3 H_0^2}f^5\Diso(2\pi f)\,\AmpGW(\gr{n})=\frac{\bar{\Omega}_{\text{GW}}(f)}{4\pi}\,\AmpGW(\gr{n})\,,
\end{align}
where $\bar\Omega_{\rm GW}(f)\equiv\int\dd^2\gr{n}\,\Omega_{\rm GW}(\gr{n},f)$ is the energy density integrated over the sky.\footnote{The factor $4\pi$ appears because $\Omega_{\rm GW}(\gr{n},f)$ is an energy density per unit solid angle, while $\bar\Omega_{\rm GW}(f)$ is integrated over the sky.} 

The angular dependence of the energy density is thus that of $\AmpGW(\gr{n})$, and its frequency dependence is that of the isotropic part,
\be\label{EqOmegaGW}
\bar{\Omega}_{\rm GW}(f) = \frac{8 \pi^2}{3 H_0^2} f^3  \tilde{\cal P}(f)\,,
\ee
where the spectral function
\be\label{DefPf}
\tilde{\cal P}(f) \equiv 4\pi f^2 \Diso(2 \pi f)\,,\qquad\tilde{\cal P}(-f)=\tilde{\cal P}(f)\,,
\ee
is the power spectrum of the strain. Indeed, with~\eqref{hijObserver} and~\eqref{EqStatH}, the correlation of the strain at two times is
\be\label{hhPf}
\langle h_{ij}(\eta,\gr{0})h^{ij}(\eta',\gr{0})\rangle_h=4\int_{-\infty}^{\infty}\tilde{\cal P}(f)\,{\rm e}^{\ii2\pi f(\eta-\eta')}\dd f\,,
\ee
where the factor 4 is the product of a factor 2 for the two polarizations and a factor 2 for the normalization of the polarization tensors, $e^+_{ij}e^{+ij}=e^\times_{ij}e^{\times ij}=2$.\footnote{It follows that $\tilde{\cal P}$ is the spectrum of each polarization, and it is two-sided, i.e.\ defined for negative and positive frequencies, like the redshift correlations of Sec.~\ref{PulsarCorrelation}, Eq.~\eqref{PP}. The energy density $\bar\Omega_{\rm GW}(f)$ is instead one-sided, which is why~\eqref{EqOmegaGW} contains $8\pi^2$ rather than $4\pi^2$.}

 Other spectral quantities are used in the literature. They carry the same information as $\tilde{\cal P}(f)$, and differ from it only by the way the frequencies and the polarizations are counted, and by powers of $f$. The strain spectral density $S_h(f)$ and the characteristic strain $h_c(f)$ are defined, for $f>0$, by writing the variance of the strain~\eqref{hhPf} as
\begin{align}\label{hhSpectra}
\langle h_{ij}h^{ij}\rangle_h&=4\int_{-\infty}^{\infty}\tilde{\cal P}(f)\,\dd f\nonumber\\
&=2\int_0^\infty S_h(f)\,\dd f=2\int_0^\infty h_c^2(f)\,\dd\ln f\,.
\end{align}
Hence $S_h(f)=4\tilde{\cal P}(f)$, with one factor 2 because $S_h(f)$ is one-sided and another because it sums the two polarizations, while $\tilde{\cal P}(f)$ is per polarization. We use this convention of the PTA literature~\cite{Hazboun:2019vhv}, in which the sensitivity of an array is given as an effective strain noise spectral density $S_{\rm eff}(f)$, directly compared with $S_h(f)$. Another convention, e.g.\ in~\cite{Maggiore:1900zz}, defines $S_h(f)$ per polarization, and differs by a factor 2. The characteristic strain,
\be\label{hcdef}
h_c^2(f)=4f\tilde{\cal P}(f)=fS_h(f)\,,\quad\bar\Omega_{\rm GW}(f)=\frac{2\pi^2f^2}{3H_0^2}\,h_c^2(f)\,,
\ee
is thus the dimensionless amplitude of the strain per logarithmic interval of frequency, in which PTA results are usually quoted. The energy density $\bar\Omega_{\rm GW}(f)$, per logarithmic interval of frequency and in units of the critical density, is what models of the sources predict, and it allows different frequency bands to be compared. It is common to parametrize the spectral function as~\cite{Maggiore:2018sht}
\be\label{gamma}
\tilde{\cal P}(f) = \AmpGWstar \left(\frac{f}{f_\star}\right)^\alpha\,,
\ee
with $\alpha=-7/3$ for the background of a population of inspiralling compact binaries, so that $\bar\Omega_{\rm GW}\propto f^{2/3}$ and $h_c\propto f^{-2/3}$ (see e.g.\ chapter 23 of~\cite{Maggiore:2018sht}).

The anisotropies of a stochastic background are usually characterized by the angular power spectrum of its energy density. By~\eqref{OmegaA}, the multipoles of the energy density are those of $\AmpGW$, up to a factor which depends only on the frequency, 
\begin{align}
\Omega_{\text{GW}}(\gr{n},f)&=\sum_{LM} \left(\Omega_{\text{GW}}\right)_{LM}(f)Y_{LM}(\gr{n})\,,\nonumber\\
\label{multipoles}\left(\Omega_{\text{GW}}\right)_{LM}(f) &= \frac{\bar\Omega_{\rm GW}(f)}{4\pi}\,\AmpGW_{LM}\,.
\end{align}
The angular power spectra of the energy density and of the angular distribution of the gravitons are 
\begin{align}\label{AngularSp}
\mathcal{C}_L^{\Omega_{\text{GW}}}(f)&\equiv\frac{1}{2L+1}\sum_M \left({\Omega}_{\text{GW}}\right)_{LM}(f)\left( {\Omega}_{\text{GW}}\right)^{\star}_{LM}(f)\,,\\
C^{\AmpGW}_L &\equiv\frac{1}{2L+1}\sum_M \AmpGW_{LM}\AmpGW^{\star}_{LM}\,,\label{AngularSpA}
\end{align}
so that $\mathcal{C}_L^{\Omega_{\text{GW}}}(f)=(\bar\Omega_{\rm GW}(f)/4\pi)^2\,C^{\AmpGW}_L$ and $C^{\AmpGW}_0=4\pi$. We call them throughout the spectra of our sky. They are functions of its multipoles $\AmpGW_{LM}$, neither statistical averages nor estimators built from the data. A model of the sources predicts only their average over the realisations of the Universe, $\langle C^{\AmpGW}_L\rangle_{\rm cos}$, of which the spectrum of our sky is one realisation, with a cosmic variance $2\langle C^{\AmpGW}_L\rangle_{\rm cos}^2/(2L+1)$ for a Gaussian sky. %

\subsection{Validity of the stochastic background description}\label{SecValidity}

Equation~\eqref{Defstath} describes a Gaussian, unpolarized and stationary field. For binaries, stationarity requires their frequency to change by less than a bin, $1/T$, during the observation: in ten years a binary of chirp mass $10^9M_\odot$ drifts by $0.06$~nHz at $f=1/{\rm yr}$, $2\%$ of a bin, but by about one bin at $95$~nHz. Stationarity is thus broken only by the heaviest binaries at the highest frequencies, which are rare and are the first to be resolved individually. These numbers are for circular binaries driven by GW emission. Eccentricity speeds up the evolution, by a factor $5$ for $e=0.5$, and, for orbital periods not much shorter than $T$, concentrates the emission in bursts at periastron; both break stationarity further, as does an evolution driven by the environment. Gaussianity is more demanding. For a background made of binaries this holds in a frequency bin only if many sources contribute to it~\cite{NANOGrav:2024discreteness}. How many sources contribute is measured by the shot noise of the bin.

Consider $N_s$ sources at independent random positions $\gr{n}_s$, with $\Omega_s(f)$ the energy density of source $s$ in the frequency bin, integrated over the solid angle. The energy density of the bin on the sky is 
\be
\Omega_{\rm GW}(\gr{n},f)=\sum_s\Omega_s(f)\,\delta^2_D(\gr{n},\gr{n}_s)\,,
\ee
where $\delta^2_D$ is the Dirac distribution on the sphere (App.~\ref{AppRotations}), and its multipoles are $(\Omega_{\rm GW})_{LM}(f)=\sum_s\Omega_s(f)\,Y^\star_{LM}(\gr{n}_s)$. With~\eqref{AdditionYlm2}, the angular power spectrum~\eqref{AngularSp} of a given configuration of the sources is
\be\label{CLsources}
\mathcal{C}_L^{\Omega_{\rm GW}}(f)=\frac{1}{4\pi}\sum_{s,s'}\Omega_s(f)\Omega_{s'}(f)P_L(\gr{n}_s\cdot\gr{n}_{s'})\,.
\ee
The terms $s=s'$ give $\sum_s\Omega_s^2/(4\pi)$ for every $L$ and every configuration. The terms $s\neq s'$ depend on the configuration, and vanish for $L\ge1$ when averaged over the positions of the sources, i.e.\ over the realisations of the Universe, $\langle\dots\rangle_{\rm cos}$. On average the spectrum is thus the same for all $L\ge1$,
\be
\langle\mathcal{C}_L^{\Omega_{\rm GW}}(f)\rangle_{\rm cos}=\frac{\sum_s\Omega_s^2(f)}{4\pi}\,,
\ee
and the spectrum of our sky fluctuates around this value, with the cosmic variance $2\langle\mathcal{C}_L^{\Omega_{\rm GW}}(f)\rangle_{\rm cos}^2/(2L+1)$ if no source dominates the bin. This flat spectrum is what we refer to as shot noise, or source shot noise when it must be distinguished from the pulsar shot noise of Sec.~\ref{SecCovSt}. The former is due to the finite number of GW sources and is a property of the sky, the latter to the finite number of pulsars which sample it. The monopole of the energy density, i.e.\ its angular power spectrum at $L=0$, is instead, for every configuration, 
\be
\mathcal{C}_0^{\Omega_{\rm GW}}(f)=\frac{\big[\sum_s\Omega_s(f)\big]^2}{4\pi}\,.
\ee
For $N_s$ sources of equal energy density the ratio of the two is $1/N_s$. We define the effective number of sources of the frequency bin as the number of equal sources which would give the same shot noise,
\be\label{DefNeff}
\frac{1}{N_{\rm eff}(f)}\equiv\frac{{\langle}\mathcal{C}_{L\ge1}^{\Omega_{\rm GW}}(f){\rangle_{\rm cos}}}{\mathcal{C}_0^{\Omega_{\rm GW}}(f)} = \sum_{s} \left(\frac{\Omega_s(f)}{\sum_{s'} \Omega_{s'}(f)}\right)^2\,.
\ee
$1/N_{\rm eff}(f)$ is also the mean energy fraction of the sources, each weighted by its own energy fraction $\Omega_s/\sum_{s'}\Omega_{s'}$. If one source dominates energetically in the bin then $N_{\rm eff}(f) \simeq 1$ whereas it converges to the number of sources if they have similar energy densities.

The same number measures how far the signal of the bin is from a Gaussian field. In a frequency bin the signal is a sum of sinusoids, one per binary, with independent random phases. By the central limit theorem this sum is Gaussian only when many binaries contribute comparably to it. The estimators of this paper are quadratic in the data, and we compute their variances, which involve the four-point function of the data, as for a Gaussian field. The relative error of this approximation is of order $1/N_{\rm eff}$,\footnote{For $x=\sum_sa_s\cos\varphi_s$, with fixed amplitudes $a_s$ and phases $\varphi_s$ uniform in $[0,2\pi]$, the variance is $\sigma^2=\sum_sa_s^2/2$ and the fourth moment is $\langle x^4\rangle=3\sigma^4-\frac38\sum_sa_s^4$, instead of $3\sigma^4$ for a Gaussian variable. Since the power $a_s^2$ of each source is proportional to $\Omega_s$, the relative correction is $-\sum_sa_s^4/[2(\sum_sa_s^2)^2]=-1/(2N_{\rm eff})$. For binaries, whose amplitudes, inclinations and polarization angles are also random, the correction remains of relative order $1/N_{\rm eff}$, with a coefficient, and even a sign, which depend on the distributions of these parameters~\cite{Allen:2024mtn,Lamb:2025finite}.} so that the Gaussian description holds for $N_{\rm eff}\gg1$, i.e.\ when the shot noise is small compared with the monopole. A frequency bin dominated by one or a few binaries contains instead a few sinusoids of fixed amplitudes, each elliptically polarized according to its inclination. Such sources are searched for individually, as continuous waves~\cite{NANOGrav:2023cw}, and are not described by this paper (see Sec.~\ref{ToDet} and~\cite{CusinPitrou:shotnoise}).

\section{Pulsar redshift}\label{PulsarRedshift}

We detail how gravitational waves induce a redshift $z$ of the pulsar signal, distinguishing an Earth and a pulsar contribution, and discussing their multipolar decomposition. The outcome is simple. Each contribution is a sum over the GW modes of their amplitude times an antenna pattern, and all the geometry is in the multipoles of this pattern, $F^{\rm E}_\ell$ for the Earth term (Sec.~\ref{SecObsTerm}) and $F^{\rm P}_\ell$ for the pulsar term (Sec.~\ref{SecPulsTerm} and Fig.~\ref{Fig1}). 

\subsection{General expression}\label{SecGeneralExpression}

For a pulsar in a given direction $\gr{n}$ and at distance $\chi \equiv |\gr{x}| = \eta_0-\eta$, the redshift to the pulsar is defined as (see e.g. chapter 23 of \cite{Maggiore:2018sht})
\be\label{Generalz}
z(\chi,\gr{n}) = \frac{1}{2}\int_0^\chi \dd \chi' n^i n^j \partial_\eta h_{ij}(\eta_0-\chi',\chi'
\gr{n})\,,
\ee
where, to simplify the notation, the dependence on $\eta_0$ is omitted on the left-hand side. It is the integrated Sachs--Wolfe effect of tensor modes, which gives the tensor contribution to the temperature anisotropies of the CMB~\cite{Hu:1997hp,Pitrou:2019ifq}, here in flat spacetime and integrated from the pulsar instead of the last scattering surface.
In the following, we split the redshift into an Earth term and a pulsar term as 
\be\label{DefPulsarObserver}
z(\chi,\gr{n}) = z^{\rm E}(\gr{n}) - z^{\rm P}(\chi,\gr{n})\,,
\ee
with 
\begin{subequations}\label{Defzozp}
\begin{align}
z^{\rm E}(\gr{n}) &= \frac{1}{2}\int_0^\infty \dd \chi' n^i n^j \partial_\eta h_{ij}(\eta_0-\chi',\chi'
\gr{n}) \,,\label{Defzo}\\
z^{\rm P}(\chi,\gr{n}) &= \frac{1}{2}\int_\chi^\infty \dd \chi' n^i n^j \partial_\eta h_{ij}(\eta_0-\chi',\chi'
\gr{n})  \,.
\end{align}
\end{subequations}
The Earth term is the redshift of a pulsar at infinite distance. The pulsar term is the same integral started at the pulsar, i.e.\ the redshift that an observer located on the pulsar would measure.

We want to write each term as a sum over the waves of their amplitude times a geometrical factor, itself expanded in spherical harmonics,
\be\label{MultDec}
z^{\rm E/P}(\gr{n}) = \int \frac{\dd^3 \gr{k}}{(2\pi)^3}
\sum_{m=\pm 2} \sum_\ell \zeta^{{\rm E/P}}_{\ell m}(\gr{k},\eta_0) R_{\hat{\gr{k}}}[Y_{\ell m}(\gr{n})]\,,
\ee
where $m=\pm2$ is the helicity (not the index $-\ell\le m\le\ell$ of the multipoles $z_{\ell m}$ of the redshift on the sky, Sec.~\ref{SecIsoSky}), and where from now on we always consider $\ell \geq 2$, unless specified otherwise. 
With the plane-wave expansion~\eqref{hijExpansion}, this requires the projection $Q^{(m)}_{ij}({\bf{k}}, {\bf{x}})\,n^i n^j$ on the line of sight. For a wave along $\gr{e}_z$ it is, as for the tensor modes of the CMB~\cite{Hu:1997hp,Pitrou:2019ifq},\footnote{With $\gr{x}=\chi\gr{n}$, $\mu\equiv\cos\theta=\gr{e}_z\cdot\gr{n}$ and $x\equiv k\chi$, Eq.~\eqref{defQ} gives $Q^{(\pm2)}_{ij}(k\gr{e}_z,\gr{x})n^in^j=(1-\mu^2)\,{\rm e}^{\pm2\ii\phi}\,{\rm e}^{\ii x\mu}$, and $(1-\mu^2)\,{\rm e}^{\ii x\mu}=-x^{-2}(1-\mu^2)\,\partial_\mu^2{\rm e}^{\ii x\mu}$. The Rayleigh expansion ${\rm e}^{\ii x\mu}=\sum_\ell\ii^\ell(2\ell+1)j_\ell(x)P_\ell(\mu)$, the relation $(1-\mu^2)P_\ell^{\prime\prime}(\mu)=P^2_\ell(\mu)$ and $P^2_\ell(\mu)\,{\rm e}^{\pm2\ii\phi}=[4\pi(\ell+2)!/((2\ell+1)(\ell-2)!)]^{1/2}\,Y_{\ell\,\pm2}(\gr{n})$ then give Eq.~\eqref{QnnEz}.}
\begin{align}
Q^{(m)}_{ij}(k \gr{e}_z, \gr{x}) n^i n^j = &-\sum_{\ell \geq 2} \ii^\ell\sqrt{4\pi(2\ell+1)} \sqrt{\frac{(\ell+2)!}{(\ell-2)!}}\nonumber\\
&\times\frac{j_\ell(k \chi)}{(k \chi)^2} Y_{\ell m}(\gr{n})\,.\label{QnnEz}
\end{align}

For a wave in a general direction, Eq.~\eqref{DefQijGeneral}, the result is rotated, since
\begin{align}
 R_i^{\,k} R_j^{\,l} Q^{(m)}_{kl}(k \gr{e}_z, \gr{x}) n^i n^j &=Q^{(m)}_{kl}(k
\gr{e}_z, \gr{x}) R_i^{\,k} R_j^{\,l} n^i n^j \\
&= Q^{(m)}_{ij}(k\gr{e}_z, \gr{x}) (R^{-1}\cdot n)^i (R^{-1}\cdot n)^j\,,\nonumber
\end{align}
which gives
\begin{align}
Q^{(m)}_{ij}(\gr{k}, \gr{x}) n^i n^j = &-\sum_{\ell \geq 2} \ii^\ell\sqrt{4\pi(2\ell+1)} \sqrt{\frac{(\ell+2)!}{(\ell-2)!}}\nonumber\\
&\times\frac{j_\ell(k \chi)}{(k \chi)^2} R_{\hat{\gr{k}}}[Y_{\ell m}(\gr{n})]\,,\label{EqQijninj}
\end{align}
where, using~\eqref{Ylmrotation}, a rotated spherical harmonic is
\be\label{DefYlmrotation}
R_{\hat{\gr{k}}}[Y_{\ell m}(\gr{n})] \equiv \sum_M D^\ell_{Mm}(R_{\hat{\gr{k}}}) Y_{\ell M}(\gr{n})\,,
\ee
where $D^\ell_{Mm}$ are Wigner rotation coefficients defined in appendix~\ref{AppRotations}. 

\subsection{Earth term}\label{SecObsTerm}

We now focus on the Earth term. From Eqs.~\eqref{hijExpansion},~\eqref{Defzo} and~\eqref{EqQijninj} we first get the expansion
\be\label{zolm1}
z^{\rm E}(\gr{n}) = {\rm Re}\left(\int \frac{\dd^3 \gr{k}}{(2\pi)^3}
  \sum_{m=\pm 2}
  h^{(m)}(\gr{k}){\rm e}^{\ii k\eta_0} F^{(m)}_{\rm E}(\hat{\gr{k}},\gr{n})\right)\,,
\ee
where $F^{(m)}_{\rm E}$ is the antenna pattern function in the helicity basis, explicitly given by 
\be\label{antennao}
F^{(m)}_{\rm E}(\hat{\gr{k}},\gr{n}) = \sum_{\ell \geq 2} F^{\rm E}_\ell R_{\hat{\gr{k}}}[Y_{\ell m}(\gr{n})] \,,
\ee
with multipolar coefficients
\be\label{DefFlo}
F_\ell^{\rm E} \equiv-\frac{\ii}{2}\sqrt{4\pi(2\ell+1)}\int_0^{\infty} \ii^\ell \sqrt{\frac{(\ell+2)!}{(\ell-2)!}}\frac{j_\ell(x)}{x^2}{\rm e}^{-\ii x}\dd x\,.
\ee
Using the relation~\cite{Bernardo:2022rif}\footnote{It is a special case of Eq.~6.621.1 in \cite{gradshteyn2007} with $j_\ell(x) = \sqrt{\pi/(2x)} J_{\ell+1/2}(x)$, $\beta=1$, $\nu=\ell+1/2$, $\mu=-3/2$ and $\alpha = \pm i$, taken as the limit $\alpha=\epsilon\pm i$, $\epsilon\to0^+$, along with ${}_2F_1(\ell/2-1/2,\ell/2;\ell+3/2;1)=2^{2+\ell}\Gamma(\ell+3/2)/[\sqrt{\pi}\,\Gamma(\ell+3)]$, by Gauss's theorem.}
\be
\int_0^\infty  \frac{j_\ell(x)}{x^2}
{\rm e}^{\mp \ii x} \dd x = 2(\pm\ii)^{1-\ell} \frac{(\ell-2)!}{(\ell+2)!}\,,
\ee
one gets the compact expression 
\be\label{Fellcompact}
F_\ell^{\rm E} = \sqrt{4\pi (2\ell+1)}\sqrt{\frac{(\ell-2)!}{(\ell+2)!}}\,,
\ee
where we recall that $\ell \geq 2$. Given the relation~\eqref{DlmmYslm} between Wigner rotation coefficients and spin-weighted spherical harmonics, the expansion~\eqref{antennao} with~\eqref{DefYlmrotation} is equivalent to Eq.~(2.10) of \cite{Allen:2024bnk}.

Let us examine the properties of the antenna pattern function (\ref{antennao}). First, it is clear that
\be\label{propF0}
F^{(m)}_{\rm E}(R\cdot\hat{\gr{k}},R \cdot \gr{n}) = F^{(m)}_{\rm E}(\hat{\gr{k}},\gr{n})\,,
\ee
with the polarization basis rotated together with the wave direction. In other words, rotating the direction of the wave is equivalent to rotating the line of sight by the inverse rotation, because the antenna pattern depends only on their relative orientation. From the conjugation properties~\eqref{ConjugateYlm} and \eqref{UsefulDproperty1} we deduce
\be
\left(R_{\hat{\gr{k}}}[Y_{\ell m}]\right)^\star = (-1)^m R_{\hat{\gr{k}}}[Y_{\ell\,-m}] \,,
\ee
hence using that for antenna patterns $m=\pm2$, we deduce
\be
F^{(m) \star}_{\rm E}(\hat{\gr{k}},\gr{n})  = F^{(-m)}_{\rm E}(\hat{\gr{k}},\gr{n})\,. 
\ee
With this property, the real part in~\eqref{zolm1} can be removed if we use the $H^{(m)}$ combination~(\ref{DefH}), as 
\be\label{zofHm}
z^{\rm E}(\gr{n}) = \int \frac{\dd^3 \gr{k}}{(2\pi)^3} \sum_{m=\pm 2}
  H^{(m)}(\gr{k},\eta_0)F^{(m)}_{\rm E}(\hat{\gr{k}},\gr{n})\,,
\ee
hence the multipole expansion~\eqref{MultDec} is satisfied with
\be\label{zofH}
\zeta_{\ell m}^{\rm E}(\gr{k},\eta_0)=H^{(m)}(\gr{k},\eta_0) F_\ell^{\rm E}\,.
\ee
We also get from~\eqref{Dofoppositedirection}
\be\label{RotminuskYlm}
R_{-\hat{\gr{k}}}[Y_{\ell m}(\gr{n})]=(-1)^\ell R_{\hat{\gr{k}}}[Y_{\ell\,-m}(\gr{n})]=R_{\hat{\gr{k}}}[Y_{\ell\,-m}(-\gr{n})]\,,
\ee
hence we deduce 
\be
F^{(m)}_{\rm E}(-\hat{\gr{k}},-\gr{n}) = F^{(-m)}_{\rm E}({\hat{\gr{k}}},\gr{n})=F^{(m) \star}_{\rm E}(\hat{\gr{k}},\gr{n})\,.
\ee
Therefore, the expansion~\eqref{MultDec} is equally satisfied with
\be
\zeta^{\rm E}_{\ell m}(\gr{k},\eta_0) = \frac{1}{2}\left[h^{(m)}(\gr{k}){\rm e}^{\ii k \eta_0}+(-1)^\ell h^{(m)\star}(-\gr{k}){\rm e}^{-\ii k \eta_0}\right] F_\ell^{\rm E}. \label{zofH2}
\ee

\subsection{Pulsar term}\label{SecPulsTerm}

For the pulsar term, the same steps give
\be\label{zplm1}
z^{\rm P}(\gr{n}) = {\rm Re}\left(\int \frac{\dd^3 \gr{k}}{(2\pi)^3}
  \sum_{m=\pm 2}
  h^{(m)}(\gr{k}){\rm e}^{\ii k\eta_0} F^{(m)}_{\rm P}(k \chi, \hat{\gr{k}},\gr{n})\right)\,,
\ee
with the antenna pattern
\be\label{antennap}
F^{(m)}_{\rm P}(k \chi, \hat{\gr{k}},\gr{n}) = \sum_{\ell \geq 2} F^{\rm P}_\ell(k\chi)R_{\hat{\gr{k}}}[Y_{\ell m}(\gr{n})] \,,
\ee
with 
\be\label{Fellpulsar}
F^{\rm P}_\ell(k\chi) =-\frac{\ii}{2}\sqrt{4\pi(2\ell+1)}\int_{k\chi}^{\infty} \ii^\ell \sqrt{\frac{(\ell+2)!}{(\ell-2)!}}\frac{j_\ell(x)}{x^2}{\rm e}^{-\ii x}\dd x\,,
\ee
which differs from the Earth term~\eqref{DefFlo} only by the lower bound $k\chi$ of the integral. This bound makes $F^{\rm P}_\ell$ complex and dependent on $k$ and on the distance $\chi$, and there is no compact expression like~\eqref{Fellcompact} (the integral can be written, in an involved form, with hypergeometric functions).

Since $F^{\rm P}_\ell$ is complex, the real part in~\eqref{zplm1} cannot be removed as for the Earth term, where it relied on the property $F^{(m)\star}_{\rm E}=F^{(-m)}_{\rm E}$. The two terms of the real part carry instead $F^{\rm P}_\ell$ and its complex conjugate, and the coefficients of the expansion~\eqref{MultDec} are
\begin{align}\label{zpfH}
\zeta_{\ell m}^{\rm P}(\gr{k},\eta_0,k\chi)=&\;\frac12\,h^{(m)}(\gr{k})\,{\rm e}^{\ii k\eta_0}F^{\rm P}_\ell(k\chi)\nonumber\\
&+\frac12\,h^{(-m)\star}(\gr{k})\,{\rm e}^{-\ii k\eta_0}F^{{\rm P}\star}_\ell(k\chi)\,.
\end{align}

For $k\chi\gg1$, the case of PTAs (Sec.~\ref{MuPulsar}), the modulus of $F^{\rm P}_\ell$ follows from two simple arguments, one at low and one at high $\ell$. At low $\ell$, the whole integration domain $x\ge k\chi$ is at large argument, where
\be
j_\ell(x) \simeq \frac{1}{x}\sin\left(x- \ell \frac{\pi}{2}\right)\,.
\ee
The first correction to this form is of relative order $\ell(\ell+1)/(2x)$, so that it holds on the whole domain if $\ell\lesssim\sqrt{k\chi}$. The integrand is then $\sin(x-\ell\pi/2)\,{\rm e}^{-\ii x}/x^3$. Its oscillating part, proportional to ${\rm e}^{-2\ii x}$, gives a contribution of order $(k\chi)^{-3}$, and its non-oscillating part, $(-\ii)^\ell/(2\ii x^3)$, gives the leading one,
\be
\frac{-F^{{\rm P},{\rm low}}_\ell}{\sqrt{4\pi(2\ell+1)}} \simeq \frac{1}{8 \ell^2_{\rm max}} \sqrt{\frac{(\ell+2)!}{(\ell-2)!}}\,,\qquad \ell_{\max}\equiv k\chi\,,
\ee
which grows as $\ell^2$. 

At larger $\ell$ this approximation fails, and we obtain $F^{\rm P}_\ell$ from the Earth term instead. The pulsar term is the redshift that an observer located on the pulsar would measure (Sec.~\ref{SecGeneralExpression}), so that for a plane wave it differs from the Earth term only by the phase of the wave at the pulsar. Indeed, shifting by $\chi$ the line-of-sight integral that defines $z^{\rm P}$ in~\eqref{Defzozp} relates the pulsar and Earth antenna patterns mode by mode,
\be\label{zpmode}
F^{(m)}_{\rm P}(k\chi,\hat{\gr{k}},\gr{n})={\rm e}^{-\ii\Phi}\,F^{(m)}_{\rm E}(\hat{\gr{k}},\gr{n})\,,\quad \Phi\equiv k\chi\,(1-\hat{\gr{k}}\cdot\gr{n})\,.
\ee
The pulsar terms of two directions $\gr{n}_1$ and $\gr{n}_2$ thus differ by the phase $\Phi_1-\Phi_2=k\chi\,\hat{\gr{k}}\cdot(\gr{n}_2-\gr{n}_1)$, which oscillates with the direction $\hat{\gr{k}}$ of the wave when $|\gr{n}_1-\gr{n}_2|\gg1/(k\chi)$. Summed over the directions of the waves, the pulsar terms of two such directions are uncorrelated. For pulsars at a common distance $\chi$, the correlation function of the pulsar term over the sky, whose multipoles are $|F^{\rm P}_\ell|^2/(2\ell+1)$ up to the factor $\tilde{\cal P}$, is thus a Dirac distribution smoothed on the angle $1/(k\chi)$. A Dirac distribution has equal multipoles, as seen on Eq.~\eqref{AdditionYlm2}, and the smoothing cuts them at $\ell\simeq k\chi$. The multipoles $|F^{\rm P}_\ell|^2/(2\ell+1)$ are thus constant up to $\ell_{\max}=k\chi$, and we need only their level. To obtain it, we integrate $|F^{(m)}_{\rm P}|^2$ over the directions $\gr{n}$. The functions $R_{\hat{\gr{k}}}[Y_{\ell m}(\gr{n})]$ are the $Y_{\ell m}$ rotated by $R_{\hat{\gr{k}}}$, hence orthonormal on the sphere, so that the expansion~\eqref{antennap} gives 
\be
\int\dd^2\gr{n}\,|F^{(m)}_{\rm P}(k\chi,\hat{\gr{k}},\gr{n})|^2=\sum_\ell|F^{\rm P}_\ell|^2\,,
\ee
and~\eqref{antennao} gives the same relation for the Earth term. By~\eqref{zpmode} the two patterns differ only by the phase ${\rm e}^{-\ii\Phi}$, so that $|F^{(m)}_{\rm P}|=|F^{(m)}_{\rm E}|$ at every $\gr{n}$ and the two integrals are equal. With~\eqref{Fellcompact}, this gives
\be\label{SumRuleFP}
\sum_{\ell\ge2}|F^{\rm P}_\ell|^2=\sum_{\ell\ge2}|F^{\rm E}_\ell|^2=4\pi\sum_{\ell\ge2}\frac{(2\ell+1)(\ell-2)!}{(\ell+2)!}=\frac{4\pi}{3}\,.
\ee
Divided by $4\pi$, this sum is the correlation function at zero separation, i.e.\ up to the factor $\tilde{\cal P}$ the variance of the redshift of one pulsar for an isotropic background.\footnote{For the Earth term it is $1/3$, the HD curve at zero separation (Sec.~\ref{SecIsoSky}). The pulsar term of a pulsar thus has the same variance as its Earth term, which is the origin of the factor $(1+\delta_{ij})$ of the auto-correlations (Sec.~\ref{MuPulsar}).} With $\sum_{2\le\ell\le\ell_{\max}}(2\ell+1)\simeq\ell_{\max}^2$ for $k\chi\gg1$, the level of the plateau is
\be\label{Flmpulsapproxi}
\frac{-F^{{\rm P},{\rm high}}_\ell(k\chi)}{\sqrt{4\pi(2\ell+1)}} 
\simeq \frac{1}{\sqrt{3} \ell_{\max}}\,.
\ee
The two approximations cross at $\ell\simeq(8/\sqrt3)^{1/2}\sqrt{k\chi}\simeq2\sqrt{k\chi}$, in agreement with the domain of validity of the first one, and we use
\be\label{parametrisation}
|F_\ell^{\rm P}| = {\rm min}\left(|F_\ell^{{\rm P},{\rm low}}|, |F_\ell^{{\rm P},{\rm high}}|\right)\,,
\ee
for $2 \leq \ell \leq \ell_{\max} =  k \chi$. Above $k\chi$ no approximation is needed, since there $F^{\rm P}_\ell\simeq F^{\rm E}_\ell$. The argument gives the modulus of $F^{\rm P}_\ell$ but not its phase, which is not needed here, since only $|F^{\rm P}_\ell|^2$, the spectrum of the pulsar term, is used.

\begin{figure}
\centering
\includegraphics[width=\columnwidth]{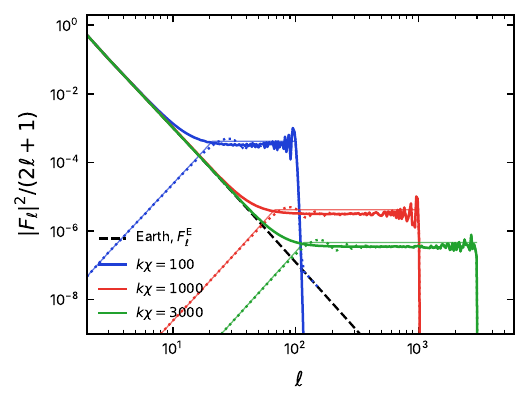}%
\caption{ Squared multipolar coefficients of the antenna pattern function, $|F_\ell|^2/(2\ell+1)$: Earth term ($F_{\ell}^{\rm E}$, black dashed line), pulsar term ($F_{\ell}^{\rm P}$, dotted lines) and total term ($F_{\ell}$, continuous lines). The thin solid lines correspond to the approximation~\eqref{parametrisation}, whose plateau, $4\pi/(3\ell_{\max}^2)$, is the sky spectrum of the pulsar term for pulsars at a common distance (not what an array measures, see the discussion after Eq.~\eqref{DefNP}). Different colors correspond to different values of $k\chi$ used for evaluating the pulsar term.}
\label{Fig1}
\end{figure}

In Fig.\,\ref{Fig1} we plot the squared multipole coefficients of the antenna pattern function, $|F_\ell|^2/(2\ell+1)$, with $F_\ell$ the total (Earth minus pulsar) coefficient of Eq.~\eqref{Ftotpattern}, which is, up to the factor $\tilde{\cal P}$, the angular power spectrum of the redshift for an isotropic background (Secs.~\ref{SecIsoSky} and~\ref{MuPulsar}). The Earth term is compared to the pulsar contribution and to its analytic approximation~\eqref{parametrisation}, for typical values of $k\chi$. For $f=1/(10~{\rm yr})$, $k\chi\simeq2\times10^3$ for a pulsar at $1$~kpc. The pulsar term grows as $\ell^4$ at low $\ell$, is flat up to $\ell_{\max}=k\chi$, and beyond it equals the Earth term, so that the total vanishes. The sum of the approximation over $\ell$ becomes exact as $k\chi$ increases.  

\subsection{From redshift to timing residuals}

In PTA experiments we observe timing residuals which are related to the pulsar redshift evolution by 
\be\label{rz}
r(\eta) = \int_{\eta_0}^\eta z(\eta') \dd \eta'\,.
\ee

The constant term, related to the reference time of the residuals, can be ignored, since it is removed when fitting the residuals~\cite{1976ApJ...205..580B,Hazboun:2019vhv}, as explained in detail in~\cite{Pitrou:2024scp}. The expressions for the timing residuals then follow from those for the redshift by the replacements
\be\label{ReplacementTimeResiduals}
z \to r\,,\qquad \tilde{\cal P}(f) \to \frac{\tilde{\cal P}(f)}{(2\pi f)^2}\,,\qquad \Diso(k) \to \frac{\Diso(k)}{k^2}\,,
\ee
so that, for the residuals of a background of massive black hole binaries, $\alpha=-13/3$ in~\eqref{gamma}.

\section{Anisotropic pulsar redshift correlation}\label{PulsarCorrelation}

We now compute the expectation of the pulsar redshift correlation $z(\gr{n}_1,\eta_1) z(\gr{n}_2, \eta_2)$ under the statistics of the graviton gas introduced in Sec.~\ref{stat}, first for the Earth term only, the pulsar term being added in a second step. The correlation can be written in four equivalent bases, related by the Fourier transform in time and by the expansion in spherical harmonics in direction, and collected in Table~\ref{TabCorr}. In all of them the correlation is the spectrum of the background times a geometrical function, $\mathcal{M}^{\rm E}(\gr{n}_1,\gr{n}_2)$ in direction space and $c^{\rm E}_{\ell_1m_1,\ell_2m_2}$ in multipole space, which is linear in the multipoles $\AmpGW_{LM}$ of the sky and reduces to the HD curve for an isotropic sky. We first recall the isotropic case, where we introduce the four bases (Sec.~\ref{SecIsoSky}). We then treat the anisotropic sky in the direction basis, where the correlation is derived in time and then written in frequency (Sec.~\ref{SecDirTime}), and in the multipole basis, where the results in time and in frequency are given without repeating the derivation (Sec.~\ref{SecFreqMult}). The rest of the paper uses mainly the generalised HD function of Sec.~\ref{SecGHD} and the coefficients $a^{\rm E}_{L\ell\ell'}$ of the multipole basis (Sec.~\ref{SecFreqMult}). Polarized backgrounds are treated in Sec.~\ref{SecPolarized}. 
\begin{table*}
\centering
\renewcommand{\arraystretch}{1.5}
\begin{tabular}{lll}
\hline\hline
Basis & Two-point function & Eqs.\\
\hline
direction and time & $\langle z^{\rm E}(\gr{n}_1,\eta_1)\,z^{\rm E}(\gr{n}_2,\eta_2)\rangle_h=\mathcal{P}(\eta_1-\eta_2)\,\mathcal{M}^{\rm E}(\gr{n}_1,\gr{n}_2)$ & \eqref{Finalzz}, \eqref{GeneralisedHD}\\
direction and frequency & $\langle\tilde z^{\rm E}(\gr{n}_1,f)\,\tilde z^{\rm E}(\gr{n}_2,f')\rangle_h=\delta(f+f')\,\tilde{\cal P}(f)\,\mathcal{M}^{\rm E}(\gr{n}_1,\gr{n}_2)$ & \eqref{Correlationdirf}\\
multipoles and time & $\langle z^{\rm E}_{\ell_1m_1}(\eta_1)\,z^{{\rm E}\star}_{\ell_2m_2}(\eta_2)\rangle_h=\mathcal{P}(\eta_1-\eta_2)\,c^{\rm E}_{\ell_1m_1,\ell_2m_2}$ & \eqref{Correlationlm}, \eqref{clm}\\
multipoles and frequency & $\langle\tilde z^{\rm E}_{\ell_1m_1}(f_1)\,\tilde z^{{\rm E}\star}_{\ell_2m_2}(f_2)\rangle_h=\delta(f_1-f_2)\,\tilde{\cal P}(f_1)\,c^{\rm E}_{\ell_1m_1,\ell_2m_2}$ & \eqref{GeneralCorrelationStar}\\
\hline
pulsar term, pairs of pulsars & $\mathcal{M}^{\rm E}(\gr{n}_i,\gr{n}_j)\to\mathcal{M}_{ij}=\mathcal{M}^{\rm E}(\gr{n}_i,\gr{n}_j)\,(1+\delta_{ij})$ & \eqref{Mtot}\\
pulsar term, multipoles & $c^{\rm E}_{\ell_1m_1,\ell_2m_2}\to c_{\ell_1m_1,\ell_2m_2}=c^{\rm E}_{\ell_1m_1,\ell_2m_2}+c^{\rm P}_{\ell_1m_1,\ell_2m_2}$, with $c^{\rm P}$ only from $L\le2$ & \eqref{CorrelationlmTot}, \eqref{cpulsar}\\
\hline
isotropic sky & $\mathcal{M}^{\rm E}(\gr{n}_1,\gr{n}_2)\to\mu^{\rm E}(\beta_{12})$, \quad $c^{\rm E}_{\ell_1m_1,\ell_2m_2}\to\delta_{\ell_1\ell_2}\delta_{m_1m_2}\,C^{\rm HD,E}_{\ell_1}$ & \eqref{DefHD}, \eqref{DefClHD}\\
\hline\hline
\end{tabular}
\caption{Two-point functions of the pulsar redshifts for an anisotropic background, in the four bases of Sec.~\ref{PulsarCorrelation}. Upper part: Earth term. Middle: how the pulsar term changes them. Lower part: isotropic limit, $\AmpGW_{LM}=\sqrt{4\pi}\,\delta_{L0}\delta_{M0}$. For timing residuals use the replacements~\eqref{ReplacementTimeResiduals}.}
\label{TabCorr}
\end{table*}

\subsection{Isotropic sky}\label{SecIsoSky}

As a warm-up, we recall the results for an isotropic background, $\AmpGW(\hat{\gr{k}})=1$, derived in~\cite{Pitrou:2024scp}. They are the monopole, $L=0$, of the general expressions of Secs.~\ref{SecDirTime} and~\ref{SecFreqMult}, and the correlations given below hold for an isotropic sky only. In the direction and time basis, the correlation of the redshifts of two pulsars is obtained by inserting the Earth term~\eqref{zofHm} in the correlation, with the statistics~\eqref{EqStatH} of the modes and the antenna pattern~\eqref{antennao}. The integral over the directions of the waves follows from~\eqref{DefYlmrotation}, the relation~\eqref{DlmmYslm} and the orthonormality~\eqref{OrthoYslm} of the spin-weighted harmonics, which give $\int\dd^2\hat{\gr{k}}\,R_{\hat{\gr{k}}}[Y_{\ell m}(\gr{n}_1)]\,R^\star_{\hat{\gr{k}}}[Y_{\ell'm}(\gr{n}_2)]=\delta_{\ell\ell'}P_\ell(\gr{n}_1\cdot\gr{n}_2)$ by the addition theorem~\eqref{AdditionYlm}. The result is (see Sec.~\ref{SecDirTime} for the general case)
\be\label{AAverage}
\langle z^{\rm E}(\gr{n}_1,\eta_1) z^{\rm E}(\gr{n}_2,\eta_2) \rangle_{h}
= {\cal P}(\eta_1-\eta_2)\mu^{\rm E}(\beta_{12})\,,
\ee
where the function  $\mu^{\rm E}$, expressed in terms of the angle $\beta_{12}$ between $\gr{n}_1$ and $\gr{n}_2$ ($\cos \beta_{12} \equiv \gr{n}_1 \cdot \gr{n}_2$), is the HD curve  (without pulsar term)
\be\label{Defmul}
\mu^{\rm E}(\beta_{12})=\sum_{\ell\geq 2} \mu^{\rm E}_\ell(\beta_{12})\,,\quad  \mu^{\rm E}_\ell(\beta_{12})\equiv\frac{|F_\ell^{\rm E}|^2}{4
\pi} P_\ell(\cos \beta_{12})\,.
\ee
With~\eqref{AdditionYlm} this leads us to define the HD multipoles as~\cite{Roebber:2016jzl,Nay:2023pwu,Allen:2024cgm,Agazie:2024qnx}
\be\label{DefClHD}
\quad C_\ell^{\rm HD,E}\equiv\frac{|F_\ell^{\rm E}|^2}{2\ell+1}=4\pi \frac{(\ell-2)!}{(\ell+2)!}\,.
\ee
With the results of appendix E of \cite{Pitrou:2024scp}, the HD curve takes the famous resummed form~\cite{Hellings:1983fr}\footnote{Following Sec.~III~E of~\cite{Gair:2014rwa}, we use Rodrigues' formula, $P_\ell(1-2x)=\frac{1}{\ell!}\frac{\dd^\ell}{\dd x^\ell}\big[x^\ell(1-x)^\ell\big]$ and apply it directly to $\mu^{\rm E}$. After $\ell$ integrations by parts, the formula gives the coefficients of the Legendre expansion in one step. For $\ell\ge2$ only $x\ln x$ contributes, with $\dd^\ell(x\ln x)/\dd x^\ell=(-1)^\ell(\ell-2)!/x^{\ell-1}$, and $\int_0^1x(1-x)^\ell\dd x=1/[(\ell+1)(\ell+2)]$ gives $|F^{\rm E}_\ell|^2/4\pi$.} 
\be\label{DefHD}
\mu^{\rm E}(\beta_{12}) = \frac{1}{3} -\frac{1}{6} x + x \ln x\,,\quad x\equiv \frac{1-\cos \beta_{12}}{2}\,.
\ee

The time dependence is that of the unequal-time power
\be\label{PP}
{\cal P}(\eta_1-\eta_2) \equiv \int \frac{4 \pi k^2 \dd k}{(2\pi)^3} 2 \Diso(k) \cos[k(\eta_1-\eta_2)]\,. 
\ee
This is the real space version of the two-sided spectral function (\ref{DefPf}), of which it is the Fourier transform. With $k=2\pi f$ and $\tilde{\cal P}(-f)=\tilde{\cal P}(f)$,
\be\label{PPFourier}
{\cal P}(\eta_1-\eta_2) = \int_{-\infty}^{\infty} \tilde{\cal P}(f) {\rm e}^{\ii 2 \pi f (\eta_1-\eta_2)}\dd f\,.
\ee

For the frequency basis, we define the Fourier transform of the pulsar redshift as
\be\label{FourierDefinition}
z(\gr{n},\eta) = \int_{-\infty}^\infty \tilde{z}(\gr{n},f) {\rm e}^{\ii 2 \pi f \eta} \dd f 
\ee
where 
\be\label{complexzf}
\tilde{z}^\star(\gr{n},f) = \tilde{z}(\gr{n},-f)\,,
\ee
and using~\eqref{PPFourier}, the correlation in the frequency basis becomes
\begin{equation}\label{CorrelationdirfIso}
\langle \tilde{z}^{\rm E}(\gr{n}_1,f) \tilde{z}^{{\rm E}}(\gr{n}_2,f') \rangle_{h}=\delta(f+f')\tilde{\cal P}(f)\,\mu^{\rm E}(\beta_{12})\,.
\end{equation}

For the multipole basis, the spherical harmonics expansion of the pulsar redshift is defined as
\be\label{ExpansionzlmYlm}
z^{\rm E}(\gr{n},\eta) = \sum_{\ell m} z^{\rm E}_{\ell m}(\eta) Y_{\ell m}(\gr{n})\,.
\ee
Since $z$ is real valued, $(-1)^m z^{\rm E}_{\ell -m}=z^{{\rm E}\star}_{\ell m}$. 
For the multipoles in Fourier space, the reality of $z$ implies $\tilde{z}^{{\rm E}\star}_{\ell m}(f) = (-1)^m \tilde{z}^{\rm E}_{\ell\, -m}(-f)$, where $\tilde z^{\rm E}_{\ell m}(f)$ is the Fourier transform~\eqref{FourierDefinition} of $z^{\rm E}_{\ell m}(\eta)$. The two-point function of the multipoles is then, in frequency space,
\be\label{Correlationlmf}
\langle \tilde{z}^{\rm E}_{\ell m}(f) \tilde{z}^{{\rm E}\star}_{\ell'
  m'}(f')\rangle_{h} = \delta_{\ell \ell'} \delta_{m m'}\delta(f-f')
C^{\text{E}}_\ell(f)\,.
\ee
where the redshift angular power spectrum in frequency space is given by 
\be\label{Cz}
C^{\text{E}}_\ell(f) = \tilde{\cal P}(f) C_\ell^{\rm HD,E}\,.
\ee
In time space the same holds with $\delta(f-f')\tilde{\cal P}(f)$ replaced by ${\cal P}(\eta_1-\eta_2)$. In an isotropic Universe the correlation is thus fully diagonal in the multipole and frequency basis, in frequency because the GW background is assumed stationary, and in multipoles because the distribution function is assumed isotropic, $\mathcal{D}(\gr{k})=\Diso(k)$.

\subsection{Anisotropic sky: direction basis}\label{SecDirTime}

We now consider a general distribution $\mathcal{D}(\gr{k})$, with the multipoles $\AmpGW_{LM}$ of Eq.~\eqref{AnisoStat}. The distributional average of the pulsar redshift correlation is  
\begin{align}\label{Startzz}
&\langle z^{\rm E}(\gr{n}_1,\eta_1) z^{\rm E}(\gr{n}_2,\eta_2) \rangle_{h} = \int \frac{\dd^3
  \gr{k}_1}{(2\pi)^3} \frac{\dd^3 \gr{k}_2}{(2\pi)^3}\sum_{m_1 m_2}\\
&\langle H^{(m_1)}(\gr{k}_1,\eta_1)
H^{(m_2)\star}(\gr{k}_2,\eta_2) \rangle_{h} F^{(m_1)}_{\rm E}(\hat{\gr{k}}_1,\gr{n}_1) F^{(m_2) \star}_{\rm E}(\hat{\gr{k}}_2,\gr{n}_2)\,.\nonumber
\end{align}
The statistics~\eqref{EqStatH} select $\gr{k}_1=\gr{k}_2$, and with~\eqref{antennao} we get
\begin{align}\label{StepGHD}
&\langle z^{\rm E}(\gr{n}_1,\eta_1) z^{\rm E}(\gr{n}_2,\eta_2) \rangle_{h} = \int \frac{\dd^3\gr{k}}{(2\pi)^3}\mathcal{D}(\gr{k})\cos(k(\eta_1-\eta_2))\nonumber\\
&\times \sum_{\ell \geq 2} \sum_{\ell'\geq 2} \sum_{m=\pm 2}   F^{\rm E}_\ell R_{\hat{\gr{k}}}[Y_{\ell m}(\gr{n}_1)] 
F^{\rm E}_{\ell'}R^\star_{\hat{\gr{k}}}[Y_{\ell'm}(\gr{n}_2)]\,.
\end{align}
The correlation is thus a sum over the directions of the waves of their intensity times the antenna patterns of the two pulsars. Then using (\ref{DefYlmrotation}) together with the Wigner rotation definition in appendix~\ref{AppRotations}, and expanding 
\be
\mathcal{D}(\gr{k})=\Diso(k)\sum_{LM} \AmpGW_{LM} Y_{LM}(\hat{\gr{k}})\,,
\ee

one gets 
\begin{align}
&\langle z^{\rm E}(\gr{n}_1,\eta_1) z^{\rm E}(\gr{n}_2,\eta_2) \rangle_{h} = \int \frac{k^2\dd k}{(2\pi)^3}\,\Diso(k)\cos(k(\eta_1-\eta_2))\nonumber\\
&\times \sum_{\ell \ell'} F_{\ell}^{\rm E} F_{\ell'}^{\rm E}\sum_{M M'}\sum_{\tilde{L}\tilde{M}} \AmpGW_{\tilde{L}\tilde{M}}Y_{\ell M}(\gr{n}_1)\left[Y_{\ell'M'}(\gr{n}_2)\right]^\star\nonumber\\
&\times \sum_{m=\pm 2} \int \dd^2\hat{\gr{k}}\, Y_{\tilde{L}\tilde{M}}(\hat{\gr{k}})D_{Mm}^{\ell}(R_{\hat{\gr{k}}})\left[D_{M'm}^{\ell'}(R_{\hat{\gr{k}}})\right]^\star\,.
\end{align}
The last line can be written as a product of three spin-weighted spherical harmonics, which in turn can be written in terms of Wigner symbols. 
After computations and recalling $\AmpGW_{LM}^\star=(-)^M\AmpGW_{L-M}$, one gets
\begin{equation}\label{Finalzz}
\langle z^{\rm E}(\gr{n}_1,\eta_1) z^{\rm E}(\gr{n}_2,\eta_2) \rangle_{h} = \mathcal{P}(\eta_1-\eta_2)\mathcal{M}^{\text{E}}({\bf{n}}_1, {\bf{n}}_2)\,,
\end{equation}
where we have defined the generalised HD function 
\begin{align}\label{GeneralisedHD}
&\mathcal{M}^{\text{E}}({\bf{n}}_1, {\bf{n}}_2)\equiv \nonumber\\
& \sum_{\ell \ell'} \sum_{m m'}\sum_{LM} F_{\ell}^{\rm E} F_{\ell'}^{\rm E}\AmpGW^\star_{LM}Y_{\ell m}(\gr{n}_1)Y_{\ell'm'}(\gr{n}_2)\sqrt{\frac{2 L+1}{4\pi}} \nonumber\\
&\times \left(\begin{array}{ccc} L& \ell&\ell'\\0&-2&2\end{array}\right)\left(\begin{array}{ccc} L& \ell&\ell'\\M&m&m'\end{array}\right)\delta_{L+\ell+\ell'}^{\text{even}}\,,
\end{align}
with
\be
\delta_{L+\ell+\ell'}^{\text{even}}\equiv \frac{1}{2}\left(1+(-1)^{L+\ell+\ell'}\right)\,,
\ee
which is one when the combination $L+\ell+\ell'$ is even, and vanishes otherwise. Equation~\eqref{GeneralisedHD} is linear in the multipoles of the sky, and its two 3j symbols are selection rules. A multipole $L$ of the sky couples the multipoles $\ell$ and $\ell'$ of the redshifts of the two pulsars only if $|\ell-\ell'|\le L\le\ell+\ell'$. For $L=0$ only $\ell=\ell'$ is left, and the sum is the HD curve.\footnote{Indeed, with $\AmpGW_{LM}=\sqrt{4\pi}\,\delta_{L0}\delta_{M0}$, the properties of the 3j symbols (App.~\ref{AppRotations}) and the addition theorem of the spherical harmonics give $\mathcal{M}^{\rm E}(\gr{n}_1,\gr{n}_2)=\mu^{\rm E}(\beta_{12})$, i.e.\ the isotropic result~\eqref{AAverage}.}

In frequency space, with the Fourier transform~\eqref{FourierDefinition}, the correlation is
\begin{equation}\label{Correlationdirf}
\langle \tilde{z}^{\rm E}(\gr{n}_1,f) \tilde{z}^{{\rm E}}(\gr{n}_2,f') \rangle_{h}=\delta(f+f')\tilde{\cal P}(f)\mathcal{M}^{\text{E}}({\bf{n}}_1, {\bf{n}}_2)\,,
\end{equation}
with the same function $\mathcal{M}^{\rm E}$. 

\subsection{Anisotropic sky: multipole basis}\label{SecFreqMult}

We now expand the redshifts in multipoles, Eq.~\eqref{ExpansionzlmYlm}. We want to find the two-point function of multipolar coefficients (the angular power spectrum). To this end, one can repeat the steps of the computation leading to~\eqref{Finalzz} and then use orthonormality of spherical  harmonics to extract the multipole space correlation 
\be\label{Correlationlm}
\langle z^{\rm E}_{\ell_1 m_1}(\eta_1)z^{{\rm E}\star}_{\ell_2 m_2}(\eta_2)\rangle_{h} = {\cal P}(\eta_1-\eta_2)c_{\ell_1 m_1, \ell_2 m_2}^{\text{E}}\,,
\ee
where 
\begin{align}
&\mathcal{M}^{\text{E}}({\bf{n}}_1, {\bf{n}}_2)= \sum_{\ell_1 m_1}\sum_{\ell_2 m_2} c_{\ell_1 m_1, \ell_2 m_2}^{\text{E}} Y_{\ell_1m_1}(\gr{n}_1) Y^\star_{\ell_2m_2}(\gr{n}_2)\label{McExp}\\ 
&c_{\ell_1 m_1, \ell_2 m_2}^{\text{E}}=(-1)^{m_1}\sum_{LM}\AmpGW_{LM}\sqrt{\frac{2L+1}{4\pi}}\nonumber\\
&\qquad\qquad\times a^{\rm E}_{L\ell_1\ell_2}\troisj{L}{\ell_1}{\ell_2}{M}{-m_1}{m_2}\,,\label{clm}\\
&a^{\rm E}_{L\ell_1\ell_2}\equiv\delta^{\rm even}_{\ell_1+\ell_2+L}F^{\rm E}_{\ell_1}F^{\rm E}_{\ell_2}\troisj{L}{\ell_1}{\ell_2}{0}{-2}{2}\,,\label{aEdef}
\end{align}
which in the isotropic limit, $\AmpGW_{LM}=\sqrt{4\pi}\,\delta_{L0}\delta_{M0}$, reduce to $c^{\rm E}_{\ell_1m_1,\ell_2m_2}=\delta_{\ell_1\ell_2}\delta_{m_1m_2}\,C^{\rm HD,E}_{\ell_1}$ by the properties of the 3j symbols (App.~\ref{AppRotations}), with the HD multipoles~\eqref{DefClHD}.

In the presence of anisotropies the correlation~\eqref{Correlationlm} of the redshift is not diagonal in multipole space, since a multipole $(L,M)$ of the sky correlates $z_{\ell_1m_1}$ and $z_{\ell_2m_2}$ only if $|\ell_1-\ell_2|\le L\le\ell_1+\ell_2$ and $m_1-m_2=M$, with a strength set by the coefficients $a^{\rm E}_{L\ell_1\ell_2}$. The anisotropic part of $\AmpGW(\hat{\gr{k}})$ thus produces the off-diagonal contributions, but it also modifies the diagonal ones. The structure of the correlations~\eqref{clm} is similar to the one induced in the CMB by an anisotropic power spectrum~\cite{Ackerman:2007nb,Kothari:2015tqa}. 

In frequency space, with the reality condition given before~\eqref{Correlationlmf}, we have for future use
\be\label{GeneralCorrelationStar}
\langle \tilde{z}^{\rm E}_{\ell_1 m_1}(f_1) \tilde{z}^{{\rm E}\star}_{\ell_2 m_2}(f_2) \rangle_{h} = \delta(f_1-f_2)\tilde{\cal P}(f_1)c_{\ell_1 m_1, \ell_2 m_2}^{\text{E}}
\ee
where the coefficients are defined in (\ref{clm}). For an isotropic sky this is Eq.~\eqref{Correlationlmf}, by~\eqref{Troisj0ll}.

\subsection{Adding the pulsar term}\label{MuPulsar}

Since $z=z^{\rm E}-z^{\rm P}$, Eqs.~\eqref{zolm1} and~\eqref{zplm1} give $z$ with the total antenna pattern $F^{(m)}_{\rm E}-F^{(m)}_{\rm P}$. By~\eqref{antennao} and~\eqref{antennap}, the Earth and pulsar patterns are expanded on the same functions $R_{\hat{\gr{k}}}[Y_{\ell m}]$, so
\be\label{Ftotpattern}
F^{(m)}_{\rm E}-F^{(m)}_{\rm P}=\sum_{\ell\ge2}F_\ell(k\chi)\,R_{\hat{\gr{k}}}[Y_{\ell m}(\gr{n})]\,.
\ee
This has exactly the form~\eqref{antennao}, with $F^{\rm E}_\ell\to F_\ell(k\chi)$. The total redshift is therefore obtained from the Earth one by this replacement alone, in every step that leads from~\eqref{antennao} to~\eqref{GeneralCorrelationStar}.%

The correlation simplifies in the limit $k\chi\gg 1$, the typical situation in PTA experiments,\footnote{Indeed, for the closest pulsar, $\chi\simeq156$\,pc, and the lowest frequency, $f\simeq3\times10^{-9}$\,Hz, $k\chi\simeq300$. For a typical distance of $1$\,kpc, $k\chi\simeq1900$.} for any anisotropy and for pulsars at different distances. The Earth antenna patterns~\eqref{antennao} and the pulsar ones~\eqref{antennap} are related mode by mode by~\eqref{zpmode}. The correlation of two pulsars $i$ and $j$ is then the integral leading to~\eqref{Finalzz}, with the integrand multiplied by $(1-{\rm e}^{-\ii\Phi_i})(1-{\rm e}^{\ii\Phi_j})$.
The term $1$ gives the Earth correlation. The phase $\Phi_i$ varies by $2k\chi_i\gg1$ over the sky, so the angular integrals of ${\rm e}^{-\ii\Phi_i}$ and ${\rm e}^{\ii\Phi_j}$ are $O(1/k\chi)$. The term ${\rm e}^{-\ii(\Phi_i-\Phi_j)}$ is suppressed in the same way for distinct pulsars, but it equals $1$ for the same pulsar. Hence, for $k\chi\gg1$,
\be
\begin{aligned}\label{Mtot}
\langle z(\gr{n}_i,\eta_1) z(\gr{n}_j,\eta_2)\rangle_{h}&\simeq{\cal P}(\eta_1-\eta_2)\,\mathcal{M}_{ij}\,,\\
\mathcal{M}_{ij}&\equiv\mathcal{M}^{\rm E}(\gr{n}_i,\gr{n}_j)\left(1+\delta_{ij}\right)\,.
\end{aligned}
\ee
The pulsar terms of distinct pulsars are uncorrelated, and the self-correlation of each pulsar is doubled. 

\begin{figure*}
\centering
\includegraphics[width=0.8\textwidth]{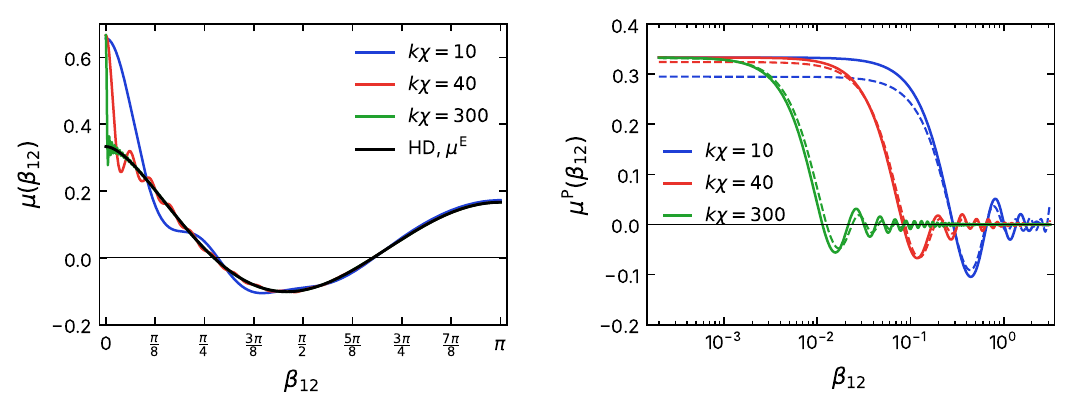}
\caption{   {\it Left:} total correlation function $\mu(k\chi,\beta_{12})$ (HD curve with the pulsar term, for two pulsars at the same distance $\chi$) for $k\chi=10,40,300$, and the HD curve $\mu^{\rm E}$ (black). As $k\chi$ increases, the pulsar term tends to $1/3$ at zero separation and vanishes at finite separation; for $k\chi=300$ it is confined to separations below $1^\circ$. {\it Right:} pulsar term alone, exact (solid) and with the approximation~\eqref{parametrisation} (dashed).} 
\label{Fig2}
\end{figure*}

Equation~\eqref{Mtot} holds for the pulsars of a real array, which are separated by much more than $1/k\chi$. Indeed, for 130 pulsars the typical separation is about $18^\circ$, while $1/k\chi$ is at most $0.2^\circ$ (Fig.~\ref{Fig2}). Each pulsar thus receives its own pulsar term, independent of those of the other pulsars, whatever the distances of the pulsars. In the covariance of the data of an array the pulsar term is a noise of each pulsar, whose variance is the generalised HD curve at zero separation. For any sky it depends only on the multipoles $L\le2$ (App.~\ref{mathcalM00}),
\be\label{Mnn}%
\mathcal{M}^{\rm E}(\gr{n},\gr{n})=\sum_{L\le2}\sum_M q_L\,\AmpGW_{LM}Y_{LM}(\gr{n})\,,
\ee
with
\be\label{qL}
q_0=\frac13\,,\quad q_1=\frac16\,,\quad q_{2}=\frac1{30}\,.%
\ee
The Earth term of the auto-correlation of a pulsar is the same function, so that the auto-correlations, $i=j$ in~\eqref{Mtot}, are sensitive only to the monopole, the dipole and the quadrupole of the sky; the multipoles $L\ge3$ require pairs of distinct pulsars.

For an isotropic sky the variance of the pulsar term of each pulsar is $\mu^{\rm E}(0)=1/3$. In multipole space a noise independent from one pulsar to the next is white, like the noise of the pixels of a CMB map, where $N_{\rm pix}$ pixels with a noise of variance $\sigma^2$ each give the noise spectrum $4\pi\sigma^2/N_{\rm pix}$. The redshifts of $N_p$ pulsars spread uniformly over the sky determine $N_p$ multipoles, those with $\ell\le\ell_{\rm cut}$, where $(\ell_{\rm cut}+1)^2\simeq N_p$, and the pulsar term adds to each of them the same spectrum,
\begin{align}\label{DefNP}
N^{\rm P}&\equiv\frac{4\pi}{3N_p}\,.
\end{align}
It is the variance $1/3$ of the pulsar term of each pulsar, spread evenly over the $N_p$ multipoles of the data. It is not the spectrum of the pulsar term on the sky, the plateau of Fig.~\ref{Fig1}, which extends up to $\ell\simeq k\chi$ and is much smaller. The spectrum of the data of the array is then
\begin{align}\label{DefClHDtot}
C_\ell^{\rm HD}&\equiv C_\ell^{\rm HD,E}+N^{\rm P}\qquad(\ell\le\ell_{\rm cut})\,.
\end{align}
The Earth term, $C^{\rm HD,E}_\ell\simeq4\pi/\ell^4$, decreases with $\ell$ and equals $N^{\rm P}$ at $\ell_\star\equiv(3N_p)^{1/4}$. The multipoles $\ell<\ell_\star$ of the data are dominated by the Earth term, and the others by the shot noise of the pulsar term. Since $\ell_\star$ grows only as $N_p^{1/4}$, from about 4 for 100 pulsars to 8 for 1600, adding pulsars adds mostly multipoles dominated by this shot noise.

For an anisotropic sky the variance~\eqref{Mnn} of a pulsar changes with its direction, as the dipole and the quadrupole of the sky. The white noise of the pulsar term is then modulated over the sky, like the noise of a CMB map with an uneven coverage, and it couples the multipole $\ell$ of the data to $\ell\pm1$ (dipole) and to $\ell$ and $\ell\pm2$ (quadrupole) as shown in App.~\ref{mathcalM00}, Eqs.~\eqref{CorrelationlmTot} and~\eqref{cpulsar}.

\subsection{Generalised HD function and HD curve}\label{SecGHD}

We now write the results above in the form used in the rest of the paper, the correlation of two pulsars of an array, and show what the anisotropies change in it. In this paper the HD curve is the function $\mu^{\rm E}(\beta)$ of the separation alone, Eq.~\eqref{DefHD}, i.e.\ the correlation of a pair for an isotropic sky. For an anisotropic sky the correlation of a given pair is the generalised HD function $\mathcal{M}_{ij}$, which depends on the single pulsar directions and not only on their separation.

For $k\chi\gg1$ the correlation~\eqref{Mtot} of two pulsars is linear in the multipoles of the angular distribution of the gravitons,
\begin{align}\label{GHDexp}
\mathcal{M}_{ij}&=(1+\delta_{ij})\sum_{LM}\AmpGW_{LM}\,\mathcal{M}^{LM}_{ij}\nonumber\\
&=\mu_{ij}+(1+\delta_{ij})\sum_{L\ge1,M}\AmpGW_{LM}\,\mathcal{M}^{LM}_{ij}\,,
\end{align}
where the factor $(1+\delta_{ij})$ accounts for the pulsar term. The monopole gives the isotropic correlation $\mu_{ij}\equiv\mu^{\rm E}(\beta_{ij})(1+\delta_{ij})$, since $\mathcal{M}^{00}_{ij}=\mu^{\rm E}(\beta_{ij})/\sqrt{4\pi}$ and $\AmpGW_{00}=\sqrt{4\pi}$. The functions
\begin{align}\label{MLM}
\mathcal{M}_{LM}(\gr{n}_1,\gr{n}_2)&=(-1)^M\sqrt{\frac{2L+1}{4\pi}}\sum_{\ell\ell'mm'}a^{\rm E}_{L\ell\ell'}\,Y_{\ell m}(\gr{n}_1)\,Y_{\ell'm'}(\gr{n}_2)\nonumber\\
&\quad\times\troisj{L}{\ell}{\ell'}{-M}{m}{m'}
\end{align}
are the generalised overlap reduction functions of~\cite{Mingarelli:2013dsa,Gair:2014rwa} (see also~\cite{Taylor:2013esa}), with our normalisation, i.e.\ the coefficients of $\AmpGW_{LM}$ in~\eqref{GeneralisedHD}, and $\mathcal{M}^{LM}_{ij}\equiv\mathcal{M}_{LM}(\gr{n}_i,\gr{n}_j)$ are their values for the pair of pulsars $i$, $j$. The generalised HD function is thus the HD curve plus a correction proportional to the multipoles $\AmpGW_{LM}$ with $L\ge1$.

\begin{figure*}
\centering
\includegraphics[width=0.9\textwidth]{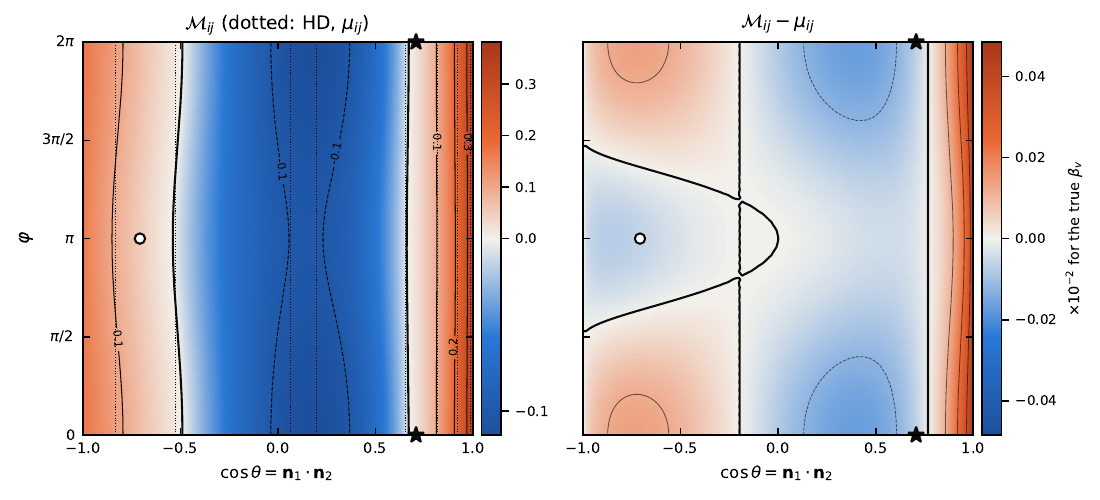}
\caption{Generalised HD correlation $\mathcal{M}_{ij}$, Eq.~\eqref{GHDexp} for $i\neq j$, as a function of the direction $\gr{n}_j=(\sin\theta\cos\varphi,\sin\theta\sin\varphi,\cos\theta)$, for $\gr{n}_i=\gr{e}_z$ and the kinematic dipole amplified by a factor 100, $\AmpGW(\hat{\gr{k}})=1+100\,\beta_v(4-n_\Omega)\,\hat{\gr{k}}\cdot\hat{\gr{v}}$, Eqs.~\eqref{OmegaLinear} and~\eqref{iso}, with $\beta_v=1.23\times10^{-3}$, $n_\Omega=2/3$, and $\hat{\gr{v}}$ at $(\theta,\varphi)=(45^\circ,0)$ (star: $\hat{\gr{v}}$; circle: $-\hat{\gr{v}}$). {\it Left:} $\mathcal{M}_{ij}$; dotted contours: HD curve $\mu_{ij}$, Eq.~\eqref{DefHD}, which depends only on $\cos\theta$. {\it Right:} $\mathcal{M}_{ij}-\mu_{ij}$, which is a hundred times smaller for the true velocity. Thick lines: zero contours.}
\label{FigGHDkin}
\end{figure*}

Unlike the HD curve, $\mathcal{M}_{ij}$ depends on the orientation of the pair, and not only on its separation. Figure~\ref{FigGHDkin} shows this for the kinematic dipole amplified by a factor 100. This dipole is due to our velocity $\beta_v=v/c=1.23\times10^{-3}$ with respect to the frame of the sources, $\AmpGW(\hat{\gr{k}})=1+\beta_v(4-n_\Omega)\,\hat{\gr{k}}\cdot\hat{\gr{v}}$, with $n_\Omega$ the spectral index of $\Omega_{\rm GW}$ (derivation in App.~\ref{AppStatAniso}). We fix $\gr{n}_i=\gr{e}_z$ and vary the direction $(\theta,\varphi)$ of $\gr{n}_j$. The correlation follows the HD curve (left panel), and the dipole adds a modulation in $\varphi$ (right panel). Since $\mathcal{M}_{ij}$ is linear in the dipole, the modulation for our true velocity is a hundred times smaller, below $5\times10^{-4}$.

This dependence on the orientation disappears once the correlations are averaged over the pairs of a given separation. This follows from a property of the functions $\mathcal{M}_{LM}$, which is used several times below. In Eq.~\eqref{MLM} the harmonics of the two directions are coupled by the 3j symbol to a total angular momentum $L$, i.e.\ the $\mathcal{M}_{LM}$ are combinations of bipolar spherical harmonics. Under a common rotation $R$ of the two directions, the $2L+1$ functions of a given $L$ therefore mix among themselves with the Wigner matrix $D^L$, exactly as the spherical harmonics of a single direction in Eq.~\eqref{Ylmrotation},
\be\label{MLMrot}
\mathcal{M}_{LM}(R^{-1}\gr{n}_1,R^{-1}\gr{n}_2)=\sum_{M'}D^L_{M'M}(R)\,\mathcal{M}_{LM'}(\gr{n}_1,\gr{n}_2)\,.
\ee
This is also required by the invariance of the correlation~\eqref{GHDexp} when the sky and the two pulsars are rotated together. Consider now a pair of pulsars of separation $\beta$, and average over all its orientations, i.e.\ over a common rotation $R$ of the two directions. We denote this average by $\langle\dots\rangle_\beta\equiv\int\dd^3R/8\pi^2$ (App.~\ref{AppRotations}). The average of a Wigner matrix over the rotations vanishes for $L\ge1$ [Eq.~\eqref{EqOrthogonalityDlmm} with $\ell'=0$], so that only the monopole survives,
\be\label{AvOrient}
\big\langle\mathcal{M}_{LM}(\gr{n}_1,\gr{n}_2)\big\rangle_\beta=\delta_{L0}\,\delta_{M0}\,\frac{\mu^{\rm E}(\beta)}{\sqrt{4\pi}}\,.
\ee
Averaging over the orientations of the pair at fixed sky is equivalent to averaging over the rotations of the sky at fixed pair, which leaves only its monopole. The anisotropies therefore change the correlation of each pair, but not its average over the orientations. For any sky this average is the HD curve, and the anisotropies, including the kinematic dipole, do not bias it. This extends to any sky the result of~\cite{Cornish:2013aba} for a single source, which gives the HD curve once averaged over the pairs at fixed separation, because the mean correlation is linear in the sky, and any sky is a superposition of such sources. For an array, $\langle\dots\rangle_\beta$ is the average over its pairs of separation $\beta$, in the limit of many pulsars.

\subsection{Polarized backgrounds}\label{SecPolarized}

The GW statistics~\eqref{Defstath} assume that the two helicities have the same intensity and are uncorrelated. A background is circularly polarized if their intensities differ, and linearly polarized if they are correlated~\cite{Seto:2006hf,Kato:2015bye,Conneely:2018wis}. Three results matter for the rest of the paper; they are derived in App.~\ref{AppPol}.

First, circular polarization is separated from the intensity by a symmetry. In the cross-spectrum of two pulsars at a positive frequency, the intensity contributes a real term, symmetric in the exchange of the two pulsars, and the circular polarization an imaginary and antisymmetric one, which vanishes for a pulsar with itself and therefore does not enter the auto-correlations. An isotropic circular polarization leaves no trace, and only its multipoles $L\ge1$ can be measured~\cite{Kato:2015bye,Belgacem:2020nda}. As a consequence, the errors on the $\AmpGW_{LM}$ are the same whether or not the multipoles of the circular polarization are fitted together with them.

Second, linear polarization is not separated from the intensity by a symmetry. It is a field of spin weight 4 on the sphere, with multipoles $L\ge4$, and it contributes to the real and symmetric part of the cross-spectra, as the intensity does, so that its multipoles can be correlated with the $\AmpGW_{LM}$. This correlation is however negligible for the lowest multipoles of the linear polarization in the regime where they can be detected at all, which requires more than about 100 pulsars and a signal-to-noise ratio of the isotropic background of at least 300~\cite{AnilKumar:2023yfw}. 

Third, a background of binaries is polarized. Two notions of polarization should be distinguished here. The polarization of a background is a property of the ensemble averages of the field, i.e.\ of its Stokes parameters, and it vanishes for the statistics~\eqref{Defstath}. The wave emitted by a single binary has instead a definite elliptical polarization, set by its inclination, i.e.\ different amplitudes in its two helicities. For random inclinations these polarizations average out, but a finite number of binaries leaves a shot noise in the polarization of the background, as in its intensity~\cite{ValbusaDallArmi:2023ydl,Belgacem:2024ohp}. The shot noise of the circular polarization is $0.97$ times that of the intensity, and that of the linear polarization $0.03$ times (App.~\ref{AppPol}). The polarization of a background of binaries is thus mostly circular, and by the first result it does not affect the measurement of the intensity.
\section{Statistical tools}\label{SecTools}

The data of the next sections are the redshifts of the pulsars at each frequency, or their multipoles. For a given sky they are Gaussian variables with zero mean (Sec.~\ref{stat}), whose covariance depends on parameters $\lambda_A$ of the background, here the multipoles $\AmpGW_{LM}$. Combining the frequencies in one likelihood uses the factorization~\eqref{AnisoStat}, in which the multipoles are the same at all frequencies, so that each frequency adds information on the same parameters. Since the redshifts are real, the modes at negative frequencies are fixed by those at positive frequencies. For a finite observation time $T$ the frequencies are discrete, with spacing $1/T$, and $\delta(0)$ is replaced by $T$ (App.~\ref{AppDiscrete}). The number of independent frequencies below $f_{\max}$ is then
\be\label{NfPerfect}
T\int_0^{f_{\max}}\dd f=\frac{N_f}{2}\,,
\ee
and each pulsar, or each multipole of the data, provides $N_f/2$ independent complex Gaussian modes.

Let us call these modes $d_a$ and ${\rm C}_{ab}$ their covariance. Their likelihood is
\begin{align}\label{lnL}
\ln\mathcal{L}=-\frac12\Big[\sum_{ab}d_a^\star\,({\rm C}^{-1})_{ab}\,d_b+\ln\det{\rm C}\Big]\,,
\end{align}
and the errors on the parameters follow from its Fisher matrix, which contains only the derivatives of the covariance, since the mean of the data is zero for all the values of the parameters,
\begin{align}\label{FisherDef}
\mathcal{F}_{AB}&\equiv\Big\langle-\frac{\partial^2\ln\mathcal{L}}{\partial\lambda^\star_A\,\partial\lambda_B}\Big\rangle\nonumber\\
&=\frac12\sum_{abcd}({\rm C}^{-1})_{ab}\,\frac{\partial{\rm C}_{bc}}{\partial\lambda^\star_A}\,({\rm C}^{-1})_{cd}\,\frac{\partial{\rm C}_{da}}{\partial\lambda_B}\,.
\end{align}
The factors $1/2$ are those of Gaussian real variables. They hold because the sums run over both positive and negative frequencies. The modes at $-f$ are the complex conjugates of those at $f$ [for the multipoles, $\tilde{z}^\star_{\ell m}(f)=(-1)^m\tilde{z}_{\ell\,-m}(-f)$], and each independent complex mode, i.e.\ two real variables, is counted twice.\footnote{Equivalently, one can keep only the independent complex modes, $f>0$, for which the likelihood is $\ln\mathcal{L}=-d^\dagger{\rm C}^{-1}d-\ln\det{\rm C}$ and the Fisher matrix is the same trace, both without the factor $1/2$.} The Fisher matrix is an average over the realisations of the GW field and of the noise, for the given sky, and in the stochastic approach of Sec.~\ref{SecStochastic} also over the positions of the pulsars. It does not include $\langle\dots\rangle_{\rm cos}$, since the anisotropies of our sky are the parameters that we measure.

The inverse of the Fisher matrix is the Cram\'er--Rao bound: no unbiased estimator of the parameters has a smaller covariance. We evaluate it for an isotropic fiducial sky, $\AmpGW_{LM}=\sqrt{4\pi}\,\delta_{L0}\delta_{M0}$, and the errors so obtained hold for skies close to it. The bound is reached by the quadratic maximum-likelihood (QML) estimator~\cite{Tegmark:1996bz}, a quadratic combination of the data weighted by their inverse covariance, from which the noise bias is subtracted. Since the covariance of the data is that of the noise plus a term linear in the multipoles $\AmpGW_{LM}$, Eq.~\eqref{GHDexp}, this estimator is unbiased for any sky, and the fiducial model enters only its weights. It is optimal when the fiducial model is the true sky, and otherwise it can be iterated, using the estimate as the new fiducial model~\cite{Bond:1998zw}. For the small anisotropies expected (Sec.~\ref{ToDet}) the isotropic sky is close to the true one, and a single application is enough.

When several parameters are fitted simultaneously, as in an actual search, the variance of one of them is the marginalised one, $(\mathcal{F}^{-1})_{AA}$. It is never smaller than the conditional one, $1/\mathcal{F}_{AA}$, the variance when the other parameters are known, and the two coincide when the Fisher matrix is diagonal. The marginalised errors depend on the set of parameters of the fit, hence, for the multipoles, on the maximum multipole $L_{\max}$ of the analysis, which amounts to the prior $\AmpGW_{LM}=0$ for $L>L_{\max}$.

\section{Ideal array: noiseless pulsars}\label{SecPerfect}

We consider first an ideal array, i.e.\ $N_p$ noiseless pulsars at given positions, whose pulsar terms are uncorrelated, as in any real array (Sec.~\ref{MuPulsar}). This is not a forecast. The errors of a real array, whose pulsars are noisy and unevenly distributed, are computed in Secs.~\ref{SecCatalogue} and~\ref{SecStochastic}. The ideal array shows instead what limits the measurements when the noise of the pulsars is negligible, namely the randomness of the GW field and the pulsar term.

The section has two parts. In Sec.~\ref{SecIdealErrors} we compute the errors on the multipoles $\AmpGW_{LM}$ from the Fisher matrix of the redshifts of the pulsars. In Sec.~\ref{SecAvBeta} we consider the HD curve measured by averaging the correlations of the pairs of a given separation, its mean and its variance.

The results of Sec.~\ref{SecIdealErrors} hold for any positions of the pulsars. A uniform coverage of the sky is assumed in two places. The first is Table~\ref{TabIdealMain}, computed for pulsars on a regular grid: the errors on $\AmpGW_{LM}$ then do not depend on $M$, and it is enough to compute $M=0$. The second is Sec.~\ref{SecAvBeta}, which considers the limit of many pulsars spread uniformly over the sky, in which the pairs of a given separation sample all orientations.

\subsection{Errors on the multipoles: the role of the pulsar term}\label{SecIdealErrors}

The data at each frequency are the redshifts $\tilde z(\gr{n}_i,f)$ of the $N_p$ pulsars. They are Gaussian, with zero mean and covariance $\delta(f-f')\,\tilde{\cal P}(f)\,\mathcal{M}_{ij}$, Eq.~\eqref{Mtot}, which depends linearly on the multipoles of the sky, Eq.~\eqref{GHDexp}.

Their Fisher matrix is~\eqref{FisherDef}. Each of the $N_f/2$ independent frequencies, Eq.~\eqref{NfPerfect}, contributes the same trace over the pulsars, in which the spectrum $\tilde{\cal P}$ cancels, and at the fiducial model $\mathcal{M}_{ij}$ reduces to $\mu_{ij}=\mu^{\rm E}(\beta_{ij})(1+\delta_{ij})$. For $M=0$, the error is then
\begin{equation}\label{sigmaLregimes}
\sigma_L^{-2}=\frac{N_f}{2}\,{\rm Tr}\big[\mu^{-1}\mathcal{K}^{L0}\mu^{-1}\mathcal{K}^{L0}\big]\,,
\end{equation}
where $\mu$ and $\mathcal{K}^{L0}$ are the $N_p\times N_p$ matrices of elements $\mu_{ij}$ and
\be
\mathcal{K}^{L0}_{ij}\equiv\partial\mathcal{M}_{ij}/\partial\AmpGW_{L0}=(1+\delta_{ij})\mathcal{M}^{L0}_{ij}\,,
\ee
the derivative of the covariance. Here $\sigma_L$ is the error on $\AmpGW_{L0}$. Since $\AmpGW_{00}=\sqrt{4\pi}$ for the fiducial sky, $\sigma_L/\sqrt{4\pi}$ is the error in units of the monopole, the quantity shown in Figs.~\ref{FigFiltered} and~\ref{FigScaling} and quoted in per cent in the text.

For the monopole the result is simple. By~\eqref{GHDexp}, $\mathcal{K}^{00}_{ij}=\mu_{ij}/\sqrt{4\pi}$, so that the trace in~\eqref{sigmaLregimes} is $N_p/4\pi$ and 
\be
4\pi\sigma_0^{-2}=\frac{N_f N_p}{2}\,.
\ee
Every one of the $N_fN_p/2$ modes of the data measures the amplitude of the background, and the relative error on this amplitude, $\sigma_0/\sqrt{4\pi}$, is $1.8\%$ for 100 pulsars and $N_f=60$.

For the other multipoles we evaluate~\eqref{sigmaLregimes} numerically, for pulsars on a regular grid which covers the sky uniformly (at random positions the errors are larger by 3 to $12\%$ on average). The functions $\mu_{ij}$ and $\mathcal{M}^{L0}_{ij}$ are integrals over the directions of the gravitons, Eq.~\eqref{StepGHD}. We repeat the computation without the pulsar term, i.e.\ without the factors $(1+\delta_{ij})$. Table~\ref{TabIdealMain} gives the results as ratios to the error on the monopole, which is small. 

Without the pulsar term all the multipoles would seem to be measured almost as well as the monopole. With it, the errors on the multipoles $L\ge2$ are several times larger, e.g.\ $9\%$ of the monopole for the octupole with 100 pulsars and $N_f=60$, and their ratio to the error on the monopole grows with the number of pulsars. The reason is that the pulsar term, uncorrelated between the pulsars, enters only the variance of each pulsar, which depends on the sky through its multipoles $L\le2$ only, Eq.~\eqref{Mnn}. It is a signal for the monopole, a weaker one for the dipole and the quadrupole, and a pure noise for $L\ge3$. A forecast which neglects the pulsar term therefore underestimates the errors on the multipoles $L\ge2$, by a factor 3 to 4 for 100 pulsars and 4 to 6 for 400.

\begin{table}
\centering\footnotesize
\begin{tabular}{llrrrr}
\hline\hline
$N_p$ & pulsar term & $L=1$ & 2 & 3 & 5\\
\hline
100 & included & 1.7 & 3.9 & 5.1 & 6.0\\
 & neglected & 1.1 & 1.2 & 1.4 & 1.8\\
\hline
400 & included & 1.8 & 4.5 & 6.6 & 7.1\\
 & neglected & 1.0 & 1.1 & 1.1 & 1.3\\
\hline
1600 & included & 1.9 & 5.3 & 8.0 & 9.3\\
 & neglected & 1.0 & 1.0 & 1.0 & 1.1\\
\hline\hline
\end{tabular}
\caption{Errors on the multipoles $\AmpGW_{L0}$ for an ideal array of $N_p$ noiseless pulsars on a regular grid, in units of the error $\sigma_0$ on the monopole, computed numerically from Eq.~\eqref{sigmaLregimes}. ``Included'': with the pulsar term, i.e.\ the errors of the ideal array. ``Neglected'': without it, i.e.\ without the factors $(1+\delta_{ij})$. Example: for 100 pulsars the error on the octupole is $5.1\,\sigma_0$, and one would find $1.4\,\sigma_0$ by neglecting the pulsar term, which underestimates the error.}
\label{TabIdealMain}
\end{table}

\subsection{HD curve: mean and cosmic variance}\label{SecAvBeta}

We now ask how the anisotropies affect the measurement of the HD curve. In real-space analyses the correlations of all the pairs of similar separation are averaged, and compared with the HD curve~\cite{NANOGrav:2023gor,EPTA:2023fyk,Reardon:2023gzh}. We consider here the limit of many noiseless pulsars spread uniformly over the sky. The pairs of a given separation then sample all orientations, so that the average over the pairs is the average $\langle\dots\rangle_\beta$ over the orientations of a pair, Eq.~\eqref{AvOrient}, and the number of pulsars enters only through the pulsar term. For a real array the pairs do not sample all orientations, and a small part of the anisotropies leaks into the measured curve (Sec.~\ref{SecVarHD}).

The estimator of the HD curve is the correlation averaged over the pairs, normalised by the spectrum of the background and averaged over the frequencies. Like the correlation function of a CMB map, it is a sum over the multipoles $\tilde z_{\ell m}(f)$ of the data, here those with $\ell\le\ell_{\rm cut}$ (Sec.~\ref{MuPulsar}),
\begin{align}\label{Gammahat}
\hat\Gamma(\beta)&\equiv\frac{2}{N_f}\int_{f>0}\dd f\,\frac{\big\langle\tilde z(\gr{n}_1,f)\,\tilde z^\star(\gr{n}_2,f)\big\rangle_\beta}{\tilde{\cal P}(f)}\nonumber\\
&=\sum_\ell\frac{2\ell+1}{4\pi}\,\hat C^{\rm HD}_\ell\,P_\ell(\cos\beta)\,,
\end{align}
where
\be\label{DefChatHD}
\hat C^{\rm HD}_\ell\equiv\frac{2}{N_f}\int_{f>0}\frac{\dd f}{\tilde{\cal P}(f)}\,\frac{\sum_m|\tilde z_{\ell m}(f)|^2}{2\ell+1}
\ee
is the power spectrum of the data, normalised by the spectrum of the background and averaged over the frequencies.\footnote{The mean of $|\tilde z_{\ell m}(f)|^2$ carries a factor $\delta(0)\to T$ (App.~\ref{AppDiscrete}), which cancels here by Eq.~\eqref{NfPerfect}.}

The mean of this estimator is the HD curve for any sky. Indeed, the mean of the product of the redshifts of two pulsars is $\tilde{\cal P}\,\mathcal{M}_{ij}$, and by~\eqref{AvOrient} the average of $\mathcal{M}_{ij}$ over the orientations of the pair leaves only the monopole of the sky. For two distinct pulsars separated by $\beta$,
\be\label{MavBeta}
\langle\hat\Gamma(\beta)\rangle_{h}=\mu^{\rm E}(\beta)\,,
\ee
whatever the anisotropies. The pulsar term contributes only at zero separation, i.e.\ to the auto-correlations, to which it adds $1/3$.\footnote{In multipole space the pulsar term is the white spectrum $N^{\rm P}$, so that $\langle\hat C^{\rm HD}_\ell\rangle_h=C^{\rm HD}_\ell$ of Eq.~\eqref{DefClHDtot} for any sky. Summed over $\ell\le\ell_{\rm cut}$ in~\eqref{Gammahat}, $N^{\rm P}$ gives $\Delta(\beta)/3$, with $\Delta$ the function~\eqref{DefDelta}, which is one at $\beta=0$ and vanishes beyond the separation of neighbouring pulsars.}

The variance of the estimator is simple for an isotropic sky. The multipoles of the data are then independent, and $\hat C^{\rm HD}_\ell$ is an average over $2\ell+1$ values of $m$ and $N_f/2$ frequencies, i.e.\ over $(2\ell+1)N_f/2$ independent complex modes. Its relative variance is therefore $2/[(2\ell+1)N_f]$, and the sum~\eqref{Gammahat} of independent terms has the variance
\begin{align}\label{VarAllen}
{\rm Var}[\hat\Gamma(\beta)]&=\frac{2}{N_f}\sum_\ell\frac{[\mu_\ell(\beta)]^2}{2\ell+1}\,,\nonumber\\
\mu_\ell(\beta)&\equiv\frac{2\ell+1}{4\pi}\,C^{\rm HD}_\ell\,P_\ell(\cos\beta)\,.
\end{align}
Without the pulsar term, $\mu_\ell=\mu^{\rm E}_\ell$, this is the cosmic variance of~\cite{Allen:2022dzg,Allen:2022ksj}. It is dominated by the quadrupole of the data, $\ell=2$, which has only five modes per frequency. It is a floor: more pulsars give access to higher multipoles of the data, but not to more modes of the lowest ones.

For an anisotropic sky the multipoles of the data are no longer independent, since a multipole $L$ of the sky correlates the multipoles $\ell$ and $\ell'$ which form a triangle with it. The variance becomes (App.~\ref{mathcalM00})
\begin{align}\label{VarGammaPerfect}
{\rm Var}[\hat\Gamma(\beta)]=&\;\frac{2}{N_f}\sum_L\frac{(2L+1)\,C^{\AmpGW}_L}{4\pi}\nonumber\\
&\times\sum_{\ell\ell'}\frac{a_{L\ell\ell'}^2}{(4\pi)^2}\,P_\ell(\cos\beta)\,P_{\ell'}(\cos\beta)\,,
\end{align}
where $C^{\AmpGW}_L$ is the spectrum of our sky, Eq.~\eqref{AngularSpA}, and $a_{L\ell\ell'}$ are the couplings of $\ell$ and $\ell'$ by the multipole $L$, Eq.~\eqref{clm}, with the pulsar term included. The variance depends on the sky only through $C^{\AmpGW}_L$, since $\hat\Gamma$ is invariant under rotations of the data. The term $L=0$ is the cosmic variance~\eqref{VarAllen}, and each multipole $L\ge1$ changes it by a relative amount of order $C^{\AmpGW}_L/C^{\AmpGW}_0$.\footnote{For the clustering of the binaries of~\cite{Cusin:2025xle}, Sec.~\ref{ToDet}, with $C^{\AmpGW}_L/C^{\AmpGW}_0\simeq3\times10^{-5}$ for $1\le L\le11$, the relative change is between $-3\times10^{-5}$ and $2\times10^{-4}$, depending on $\beta$.}

In summary, even for many noiseless pulsars the HD curve measured separation by separation has a floor, the cosmic variance~\eqref{VarAllen}, set by the number of frequencies. The anisotropies are not an obstacle to this measurement. The mean keeps the HD shape for any sky, Eq.~\eqref{MavBeta}, and the variance changes only by the relative amount $C^{\AmpGW}_L/C^{\AmpGW}_0$, Eq.~\eqref{VarGammaPerfect}. For the same reason the HD curve is not the observable with which to measure the anisotropies, which are measured through the multipoles $\AmpGW_{LM}$ (Sec.~\ref{SecIdealErrors}).

\section{Catalogue approach: a given pulsar array}\label{SecCatalogue}

The ideal array of Sec.~\ref{SecPerfect} shows what limits the measurements when the noise is negligible. We now turn to a given array, i.e.\ the catalogue of its pulsars, with their positions and their noise. Each pulsar has a noise, due to intrinsic irregularities of its rotation and to measurement errors. The data are not the redshifts themselves, but what is left of them after the fit of the timing model, over a finite observation time. Additionally,  the pulsars are unevenly distributed over the sky, so that the errors on the multipoles of a given $L$ differ and are correlated, and the pairs of a given separation do not sample all orientations.

The section is organised as follows. We first define the data, i.e.\ the Fourier modes of the redshift, or of the timing residuals, of each pulsar after the timing-model fit, and their spectra (Sec.~\ref{SecFitData}, with the derivations in App.~\ref{AppFit}). We then give their covariance and the Fisher matrix of the multipoles $\AmpGW_{LM}$, whose inverse is the Cram\'er--Rao bound for that array (Sec.~\ref{SecRealCov}). The errors on the multipoles then give the error on the angular power spectrum of the energy density (Sec.~\ref{NellOCat}).

\subsection{Data: timing-model fit and discrete frequencies}\label{SecFitData}
As shown in \cite{Hazboun:2019vhv}, errors  in  the estimate of  timing model parameters lead
to deterministic features in the timing residuals. For
example, an error in the pulse period leads to timing
residuals that grow linearly with time,  while an
error in the period derivative leads to residuals that grow
quadratically with time. Thus, we can improve
our estimates of the timing model parameters by fitting for a constant, linear and quadratic term (in some cases also a cubic spin-down model is fitted for), and subtracting these terms from the observed residuals. In this section, for consistency with the rest of the paper, we work with the redshifts. The treatment of the timing residuals follows from the relation~\eqref{rz}, and the forecasts of Sec.~\ref{SecDetection} use the residuals.

The treatment below applies both in real space, where the redshift depends on the direction $\gr{n}$ of the pulsar, and in multipole space, where it is a series of multipoles $(\ell,m)$; we thus simply denote the redshift as $z(t)$, omitting its dependence on the direction or the multipole. The fit of the residuals by a constant, a linear drift and a quadratic spin-down term, i.e.\ polynomials up to $n_{\max}=2$, amounts for the redshift, their time derivative, to a constant and a linear drift, i.e.\ $n_{\max}=1$ ($n_{\max}=2$ if a cubic spin-down is fitted in the residuals). Keeping $n_{\max}$ general, the signal after fitting, marked by the superscript pos (post-fit), is
\be\label{Defzpol}
z^{\rm pos}(t) = z(t) - \sum_{n=0}^{n_{\max}} z_n P_n(2t/T)\,,
\ee
with the coefficients
\be\label{DefznLegendre}
z_n=\frac{2n+1}{T}\int_{-T/2}^{T/2}P_n(2t/T)\,z(t)\,\dd t\,,
\ee
since the Legendre polynomials $P_n(2t/T)$ are orthogonal over the observation time (see also~\cite{Allen:2025legendre}). The fit removes the power at low frequencies. A mode of frequency $f$ keeps the fraction
\be\label{Transfer}
{\cal T}(f) = 1-\sum_{n=0}^{n_{\max}} (2n+1) j_n^2(\pi f T) \,,
\ee
of its power, the transmission function (App.~\ref{AppFit}). It is easy to check that ${\cal T}(f)\propto(fT)^{2(n_{\max}+1)}$ when $fT\ll1$. The fit of a quadratic in the timing residuals, $n_{\max}=2$, thus suppresses the lowest frequencies as $f^6$, as found in~\cite{Hazboun:2019vhv}, while the corresponding fit of a linear drift in the redshift, $n_{\max}=1$, suppresses them as $f^4$. The fit of the sky positions adds an annual modulation, which removes the power around $1/{\rm yr}$ (App.~\ref{AppFit}): one frequency bin out of 30 for an observation time of $T=10$~yr, and two or three if the proper motions and the parallax are also fitted. We neglect it, since at this frequency the noise of current arrays dominates the background, by a factor of about 360 for the IPTA-like array, and for noiseless pulsars, for which all the bins contribute equally, losing one to three bins out of 30 would increase the errors by around 3\%.

The fit acts on the measured data, signal plus noise, so that the noise is filtered in the same way. For an observation time $T$ the data are the Fourier coefficients at the discrete frequencies $f_p=p/T$, $\tilde z^{\rm pos}(f_p)\equiv\int_{-T/2}^{T/2}z^{\rm pos}(t)\,{\rm e}^{-2\pi\ii f_pt}\,\dd t$. In terms of the Fourier transform~\eqref{FourierDefinition} of the redshift they are
\be\label{zpolfn}
\tilde{z}^{\rm pos}(f_p) = \int \dd f \tilde{z}(f) \delta^T(f,f_p)\,,
\ee
where the pseudo Dirac is
\begin{align}\label{pseudoDirac}
\delta^T(f,f_p) &= T\sinc[\pi(f-f_p)T] \nonumber\\
&- T\sum_{n=0}^{n_{\max}} (2n+1) j_n(\pi f T) j_n(\pi f_p T)\,,
\end{align}
The first term is the window of a finite observation time, and the second removes the fitted polynomials. 
Since $\delta^T(f,f_p)=\delta^T(-f,-f_p)$ the reality property~\eqref{complexzf} implies $\tilde{z}^{{\rm pos},\star}(f_p) = \tilde{z}^{\rm pos}(-f_p)$.

Restoring the directional dependence in~\eqref{zpolfn},  let us compute the two-point function in direction space. From~\eqref{zpolfn} and \eqref{Correlationdirf}, with the pulsar term of Eq.~\eqref{Mtot}, we find
\be
\langle \tilde{z}^{\rm pos}(\gr{n}_1,f_1) \tilde{z}^{{\rm pos},\star}(\gr{n}_2,f_2)\rangle_{h} = \mathcal{M}({\bf{n}}_1, {\bf{n}}_2) \tilde{\cal P}^{\rm pos}(f_1,f_2)\,,
\ee
where 
\be\label{DefSpolf1f2}
\tilde{\cal P}^{\rm pos}(f_1,f_2) \equiv \int \tilde{\cal P}(f) \delta^T(f,f_1)\delta^T(f,f_2)\dd f\,.
\ee

This matrix is defined for any $f_1,f_2$, but it is needed only at the discrete frequencies, for which we write $\tilde{\cal P}^{\rm pos}_{pq} \equiv \tilde{\cal P}^{\rm pos}(f_p,f_q)$. 

The noise $n_i$ of a pulsar is independent from one pulsar to the next. If stationary, its statistics in Fourier space is of the form
\be \label{Ncorsivo}
\langle \tilde{n}_i(f) \tilde{n}^\star_j(f')\rangle_{{\cal N}} = (4\pi)^{-1}\delta_{ij} \delta(f-f'){\cal N}_i(f)\,,
\ee
where the average on the left-hand side is over the realizations of the noise.\footnote{The factor $(4\pi)^{-1}$ makes ${\cal N}_i$ the noise of a multipole of the data (Sec.~\ref{SecStochastic}) rather than of a pulsar, hence the factor $4\pi$ in Eq.~\eqref{NiFromHRS}.} Similarly, the Fourier coefficients $\tilde n^{\rm pos}_i(f_p)$ of the filtered noise of pulsar $i$ have the two-point function
\be\label{NoisePosTwoPoint}
\langle \tilde{n}_i^{\rm pos}(f_1) \tilde{n}_j^{{\rm pos},\star}(f_2)\rangle_{\mathcal{N}} = \frac{\delta_{ij}}{4\pi}{\cal N}_i^{\rm pos}(f_1,f_2)\,,
\ee
where
\be\label{DefNpolf1f2}
{\cal N}_i^{\rm pos}(f_1,f_2) \equiv \int {\cal N}_i(f) \delta^T(f,f_1)\delta^T(f,f_2)\dd f\,,
\ee
where $\delta^T(f,f_1)$ is given by  (\ref{pseudoDirac}). 

We conclude with some remarks. Since the same projection acts on signal and noise, both $\tilde{\cal P}^{\rm pos}_{pq}$ and ${\cal N}^{\rm pos}_{i,pq}$ have the form $\Pi X\Pi$, where $\Pi$ projects, in the frequency space of a given pulsar, onto the subspace orthogonal to the $n_{\max}+1$ fitted polynomials. \footnote{A constant has no component at the frequencies $f_p=p/T$, $p\neq0$, so that on these frequencies the fit acts through the other $n_{\max}$ polynomials only. The covariance of each pulsar thus has $n_{\max}$ small eigenvalues, the combinations of Fourier coefficients removed by the fit ($0.02$ and $10^{-5}$ times the others for $n_{\max}=2$ and $|p|\le30$). They vanish only for $Tf_{\max}\to\infty$, where the inverses become pseudo-inverses on the range of $\Pi$, as achieved by the matrix $G$ in~\cite{Hazboun:2019vhv} (their Eqs.~(9)--(11) and (20); see also~\cite{vanHaasterenLevin:2013}), and $N_f\to N_f-n_{\max}$, a negligible change for $Tf_{\max}\gg1$.}

\subsection{Realistic covariance}\label{SecRealCov}

We use multi-indices, $a=(\gr{n}_i,f_p)$, $b=(\gr{n}_j,f_q)$, or in compact form $a=(i,p)$, $b=(j,q)$, $c=(k,r)$, $d=(l,s)$, such that $z_a= {\tilde{z}}^{\rm pos}(\gr{n}_i,f_p)$. In that case the correlation in real space, which we separate into signal and noise, is 
\begin{align}\label{DefCab}
{\rm C}_{ab} &\equiv \langle z_a z^\star_b \rangle_{h, \mathcal{N}}= {\rm C}^S_{ab} + {\rm C}^{\cal N}_{ab} \nonumber\\
&\equiv\mathcal{M}_{ij} \tilde{\cal P}^{\rm pos}(f_p,f_q) + \delta_{ij}(4\pi)^{-1}  {\cal N}^{\rm pos}_i(f_p,f_q)\,,
\end{align}
where we used the compact notation $\mathcal{M}^{\rm E}_{ij}\equiv \mathcal{M}^{\rm E}({\bf{n}}_i, {\bf{n}}_j)$, and $\mathcal{M}_{ij}=\mathcal{M}^{\rm E}_{ij}(1+\delta_{ij})$ includes the pulsar-term self-correlation, Eq.~\eqref{Mtot}. The noise of each pulsar is assumed to be known; the effect of fitting it is discussed in Sec.~\ref{SecNoise}.

The Fisher matrix of these data is~\eqref{FisherDef}, with $a=(i,p)$ and the parameters $\lambda_A=\AmpGW_{LM}$. When inverting the matrix, we keep only the isotropic component, i.e.\ the fiducial model of Sec.~\ref{SecTools}. In (\ref{DefCab}) we replace $\mathcal{M}_{ij}\rightarrow \mu_{ij}=\mu^{\rm E}(\beta_{ij})(1+\delta_{ij})$. The derivatives of the covariance follow from the expansion~\eqref{GHDexp}, 
\be
\mathcal{M}_{ij}=\sum_{LM}\AmpGW_{LM}\mathcal{K}^{LM}_{ij}\,,
\ee
with
\be
\mathcal{K}^{LM}_{ij}\equiv(1+\delta_{ij})\mathcal{M}^{LM}_{ij}\,,
\ee 
and $\mathcal{M}^{LM}_{ij}$ the generalised overlap reduction functions~\eqref{MLM} of the pair, 
\begin{align}
    \partial {\rm C}_{ab}/\partial \AmpGW_{LM}&\equiv \tilde{\cal P}^{\rm pos}(f_p,f_q) \mathcal{K}^{LM}_{ij}\,,\\
    \partial {\rm C}_{ab}/\partial \AmpGW^\star_{LM}&\equiv \tilde{\cal P}^{\rm pos}(f_p,f_q) (-)^M\mathcal{K}^{L-M}_{ij}\,,
    \end{align}
Hence the Fisher matrix becomes
\begin{align}\label{FisherFinal}
\mathcal{F}(\AmpGW_{LM},\,\AmpGW_{L'M'})&=\frac{(-1)^M}{2}\sum_{ijkl}\sum_{pqrs}({\rm C}^{-1})_{(ip),(jq)}\,\tilde{\cal P}^{\rm pos}_{qr}\,\mathcal{K}_{jk}^{L-M}\nonumber\\
&\times({\rm C}^{-1})_{(kr),(ls)}\,\tilde{\cal P}^{\rm pos}_{sp}\,\mathcal{K}_{li}^{L'M'}\,.
\end{align}
Here ${\rm C}^{-1}$ is the inverse of the covariance~\eqref{DefCab} at the fiducial model\footnote{The fit of the timing model makes it nearly singular, see the end of Sec.~\ref{SecFitData}.}
\be
{\rm C}_{(ip),(jq)}=\mu_{ij}\tilde{\cal P}^{\rm pos}_{pq}+\delta_{ij}{\cal N}^{\rm pos}_i(f_p,f_q)/4\pi\,.
\ee
In Eq.\,(\ref{FisherFinal}) the response of the correlation of each pair of pulsars to a multipole of the sky, $\mathcal{K}^{LM}_{ij}$ times the spectrum of the background, is weighted by the inverse covariance of the data, signal plus noise. 

In general the covariance must be inverted numerically. In the signal-dominated limit, i.e.\ for noiseless pulsars, it can be inverted analytically. The covariance is then the product of a matrix in the pulsars, $\mu_{ij}$, and of a matrix in the frequencies, $\tilde{\cal P}^{\rm pos}_{pq}$, so that its inverse is the product of their inverses, and the frequencies factor out of~\eqref{FisherFinal},
\begin{align}\label{Fisher2}
&\mathcal{F}(\AmpGW_{LM}, \AmpGW_{L'M'})=\nonumber\\
&\quad\frac{N_f}{2}(-1)^M\sum_{ijkl}(\mu^{-1})_{ij}\mathcal{K}_{jk}^{L-M}(\mu^{-1})_{kl}\mathcal{K}_{li}^{L'M'}\,.
\end{align}
In the trace over the frequencies, $\tilde{\cal P}^{\rm pos}$ and its inverse cancel, and each frequency mode contributes the same trace over the pulsars. The number of these modes is $N_f=2Tf_{\max}$, counting positive and negative frequencies, Eq.~\eqref{NfPerfect}. Equation~\eqref{Fisher2} is that of the ideal array, Eq.~\eqref{sigmaLregimes}. The relative error on the monopole is thus $\sigma_0/\sqrt{4\pi}=\sqrt{2/(N_fN_p)}$, and the errors on the other multipoles are limited by the pulsar term, as in Table~\ref{TabIdealMain}.

The opposite limit, in which the noise of the pulsars dominates, is also analytic (App.~\ref{AppFisherLimits}). The noises of distinct pulsars are independent, so that each of the $N_p(N_p-1)/2$ pairs measures the background independently: the Fisher matrix grows as $N_p^2$ and the errors decrease as $1/N_p$, Eq.~\eqref{Fca}, instead of $1/\sqrt{N_p}$ when the signal dominates and all the pairs see the same sky. If the noise of each pulsar is known, the auto-correlations add a contribution which is negligible only for large $N_p$.

\subsection{Errors on the energy density power spectrum}\label{NellOCat}

The angular power spectrum of the energy density is that of the angular distribution of the gravitons up to a factor, $\mathcal{C}_L^{\Omega_{\rm GW}}=(\bar\Omega_{\rm GW}/4\pi)^2\,C^{\AmpGW}_L$ (Sec.~\ref{Omega}).
We now relate the variance of the multipoles $\AmpGW_{LM}$ computed above to the one of the energy density angular power spectrum, which is the observable usually used to quantify statistical anisotropies \cite{Cusin:2017fwz}. For a given array the errors on the $2L+1$ multipoles of a given $L$ are different and correlated. Assuming Gaussian errors, Isserlis' theorem~\cite{Isserlis:1918} then gives for the spectrum~\eqref{AngularSp} of the reconstructed map
\begin{align}\label{VarClGeneral}
\text{Var}\left(\mathcal{C}_L^{\Omega_{\text{GW}}}\right)&=\frac{2}{(2 L+1)^2}\sum_{M,M'=-L}^{L}\Big[\big|\text{Cov}^L_{MM'}\big|^2\nonumber\\
&\qquad+2\,(\Omega_{\text{GW}})^\star_{LM}\,\text{Cov}^L_{MM'}\,(\Omega_{\text{GW}})_{LM'}\Big]\,,
\end{align}
where $\text{Cov}^L_{MM'}=(\bar\Omega_{\rm GW}/4\pi)^2{\cal F}^{-1}(\AmpGW_{LM},\AmpGW_{LM'})$ is the block at fixed $L$ of the inverse of the full Fisher matrix~\eqref{FisherFinal}, i.e.\ marginalised over all the other multipoles. Equation~\eqref{VarClGeneral} has two terms, the noise alone and the product of the noise with the anisotropies of the sky. This variance is over the realizations of the GW field and of the pulsar noise, at fixed sky. The multipoles $(\Omega_{\rm GW})_{LM}$ are those of our sky. The randomness of the sky, i.e.\ of the cosmological initial conditions, is a second source of stochasticity, which enters only through the cosmological average (see~\cite{Grimm:2024hgi} for a discussion of this double average).

To summarise this section, the Fisher matrix~\eqref{FisherFinal} of the timing data gives the smallest errors on the multipoles that a given array can reach. It is not diagonal, so that the errors are marginalised, and depend on the maximum multipole $L_{\max}$ of the analysis. All these errors are computed for the isotropic fiducial model. For the true sky they change at first order in the anisotropies, by a few $10^{-3}$ for the kinematic dipole and the clustering; the frequency bins dominated by a few bright binaries, which are neither Gaussian nor nearly isotropic, are treated by subtracting these binaries (Sec.~\ref{ToDet}). The next section presents the stochastic approach, in which the covariance of the data is averaged over the positions of the pulsars.

\section{Stochastic approach: average over pulsar positions}\label{SecStochastic}

In the catalogue approach the Fisher matrix is computed numerically, for the positions of the pulsars of a given array. In the stochastic approach these positions are not specified. To forecast the errors of a typical array, we draw the pulsars uniformly on the sky and average the covariance of the data over their positions. For an isotropic background this average makes the covariance diagonal in multipole space, so that the Fisher matrix, and hence the errors on the multipoles of the background, follow in closed form. Besides the signal and the noise of the pulsars, the covariance then contains a pulsar shot noise, since the multipoles $z_{\ell m}$ of the data are estimated from $N_p$ directions, which do not sample the sky optimally. The result gives the scaling of the errors with the number of pulsars, their noise and the observation time, and is compared with the catalogue approach in Sec.~\ref{SecStochVsCat}. Both the catalogue and stochastic approach are then used for the HD curve measured by a real array (Sec.~\ref{SecVarHD}). In this section we omit the fit of the timing model, which is included in Sec.~\ref{SecDetection}.

If we have a finite number $N_p$ of pulsars we get the naive estimate of the multipoles (either functions of time or frequency) as
\begin{align}\label{DefzlmN}
\tilde{z}_{\ell m}^N(f)&= 4\pi \sum_{i=1}^{N_p} w_i\, d_i(f)\, Y^\star_{\ell m}(\gr{n}_i)\,,\nonumber\\
d_i(f)&\equiv\tilde{z}(\gr{n}_i,f)+n_i(f)\,,
\end{align}
where the data $d_i$ of pulsar $i$ are its redshift complemented with an independent noise $n_i$, of spectrum~\eqref{Ncorsivo}. In Eq.\,(\ref{DefzlmN}) $w_i$ are weights normalised to $\sum_i w_i=1$, which can be chosen to weight differently pulsars with different noise properties. The simplest, but not optimal, choice is  $w_i=1/N_p$, which is equivalent to dividing the solid angle $4\pi$ into $N_p$ equal sectors.

\subsection{Covariance matrix in multipole space}\label{SecCovSt}

The estimate~\eqref{DefzlmN} is a sum over the pulsars, so that the covariance of two estimates is a double sum over pairs of pulsars,
\begin{align}\label{TwoPointN}
&{\rm C}_{\ell m}^{\ell'm'}(f,f')\equiv\langle\tilde z^N_{\ell m}(f)\,\tilde z^{N\star}_{\ell'm'}(f')\rangle_{h,{\rm psr},{\cal N}}\nonumber\\
&=(4\pi)^2\sum_{ij}w_iw_j\,\big\langle d_i(f)\,d_j^\star(f')Y^\star_{\ell m}(\gr{n}_i)\,Y_{\ell'm'}(\gr{n}_j)\big\rangle_{h,{\rm psr},{\cal N}}\,,
\end{align}
where the averages are over the GW ensemble, over the directions of the pulsars, drawn uniformly on the sky, and over their noises (App.~\ref{PoissonPulsarAverage}). Three kinds of terms appear.

The first are the products of two different pulsars, $i\neq j$. Their directions are independent, so that the average turns the sums over the pulsars into integrals over the sky. Each pair contributes $w_iw_j$ times the covariance~\eqref{GeneralCorrelationStar} of the multipoles of the Earth term. We call this covariance the signal $\mathcal S$ and, since $\sum_iw_i=1$, the sum over the pairs is proportional to it,
\begin{align}\label{DefS}
\mathcal{S}_{\ell m}^{\ell' m'}(f)&\equiv\tilde{\cal P}(f)\,c^{\rm E}_{\ell m,\ell'm'}\,,\nonumber\\
\sum_{i\neq j}w_iw_j\,\mathcal{S}_{\ell m}^{\ell' m'}(f)&=\Big(1-\sum_iw_i^2\Big)\,\mathcal{S}_{\ell m}^{\ell' m'}(f)\,,
\end{align}
with $c^{\rm E}_{\ell m,\ell'm'}$ given by~\eqref{clm}. The signal does not depend on the weights. It carries the anisotropies. It is not diagonal in multipole space unless the sky is isotropic, in which case it reduces to~\eqref{Correlationlmf}.

The second are the products of a pulsar with itself, each with the weight $w_i^2$. The two directions coincide, and the average gives the variance of the pulsar, integrated over its position,
\be\label{Selfpart}
(\mathcal S^{\rm self})_{\ell m}^{\ell'm'}(f)=4\pi\sum_iw_i^2\,\tilde{\cal P}(f)\int\dd^2\gr{n}\;\mathcal M(\gr{n},\gr{n})\,Y^\star_{\ell m}Y_{\ell'm'}\,.
\ee
We call it the self term. Its integrand is the variance of a pulsar in the direction $\gr{n}$, i.e.\ the HD correlation at zero separation, doubled by the pulsar term by~\eqref{Mtot}.

The third is the noise of the pulsars, which does not depend on the sky and has the same weights $w_i^2$ (App.~\ref{NoisyHD}),
\be\label{DefNoisef}
{\cal N}(f) \equiv\sum_{i=1}^{N_p} w_i^2 {\cal N}_i(f)\,.
\ee

The covariance~\eqref{TwoPointN} is thus the sum of the three,
\begin{align}\label{AllCovariances}
{\rm C}_{\ell m}^{\ell' m'}(f, f')&=\delta(f-f')\Big[\Big(1-\sum_iw_i^2\Big) \mathcal{S}_{\ell m}^{\ell' m'}\nonumber\\
&\quad+(\mathcal S^{\rm self})_{\ell m}^{\ell' m'}+\delta_\ell^{\ell'} \delta_m^{m'}\,{\cal N}\Big]\,,
\end{align}
where all the terms in the brackets are evaluated at the frequency $f$. We define the pulsar shot noise as what the finite number of pulsars adds to the signal, so that the covariance is the sum of the signal, of the shot noise and of the noise,
\begin{align}\label{NPgen}
(N^{\rm psr})_{\ell m}^{\ell'm'}&\equiv(\mathcal{S}^{\rm self})_{\ell m}^{\ell'm'}-\sum_iw_i^2\,\mathcal{S}_{\ell m}^{\ell'm'}\,,\nonumber\\
\text{C}_{\ell m}^{\ell' m'}(f, f')&=\delta(f-f')\Big[\mathcal{S}_{\ell m}^{\ell' m'}+(N^{\rm psr})_{\ell m}^{\ell' m'}+\delta_\ell^{\ell'} \delta_m^{m'}\,{\cal N}\Big]\,.
\end{align}
 It is a shot noise in the usual sense, in which a continuous field, here the redshift field, is sampled at a finite number of points, and each point is correlated with itself. Both $N^{\rm psr}$ and ${\cal N}$ are proportional to $\sum_iw_i^2$. With equal weights, $w_i=1/N_p$, they decrease as $1/N_p$, and they vanish for infinitely many pulsars. The noise also vanishes for noiseless pulsars, but the shot noise does not.

For an isotropic sky the variance of a pulsar is the same in all directions, and the shot noise is diagonal, $(N^{\rm psr})_{\ell m}^{\ell' m'}=\delta_\ell^{\ell'}\delta_m^{m'}N^{\rm psr}_\ell$, with
\be\label{Cp}
N_\ell^{\rm psr}(f)= \sum_i w_i^2 \left[   -C^{\rm E}_\ell(f) + 2\sum_{\ell'} (2\ell'+1) C^{\rm E}_{\ell'}(f)\right]  \,,
\ee
with $C^{\rm E}_{\ell'}=\tilde{\cal P}\,C_{\ell'}^{\rm HD,E}$. The first term removes the same-pulsar products from the signal. The second is the self term, the variance of a pulsar. The sum over $\ell'$ is the HD correlation at zero separation, $4\pi\mu^{\rm E}(0)\tilde{\cal P}$ with $\mu^{\rm E}(0)=1/3$, and the factor 2 is the pulsar term, which contributes as much as the Earth term.\footnote{For equal weights, $N^{\rm psr}_\ell=\tilde{\cal P}\,(2N^{\rm P}-C^{\rm HD,E}_\ell/N_p)$, with $N^{\rm P}$ of Eq.~\eqref{DefNP}. One $N^{\rm P}$ is the shot noise of the pulsar term, already present for a uniform array (Sec.~\ref{MuPulsar}), and the other is that of the Earth term, due to the random positions.} 

The weights $w_i$ in~\eqref{DefzlmN} can be chosen to reduce either the pulsar shot noise, with quadrature weights that account for the area around each pulsar, or the pulsar noise, with inverse-noise weights. No choice of weights can remove the part of the shot noise due to the pulsar term. It is uncorrelated between pulsars, and adds to all the multipoles of the data the same spectrum $\tilde{\cal P}N^{\rm P}$, with $N^{\rm P}=4\pi/(3N_p)$ of Eq.~\eqref{DefNP}. In the following we use $w_i=1/N_p$. 

\subsection{Errors on the multipoles}\label{EffF}

The parameters are the multipoles $\AmpGW_{LM}$ of the sky, and the data are the estimates $\tilde z^N_{\ell m}(f)$ of Eq.~\eqref{DefzlmN}, with the covariance~\eqref{AllCovariances}. Their Fisher matrix is~\eqref{FisherDef}, with the index $a$ running over $(\ell,m,f)$. We evaluate it at the isotropic fiducial model of Sec.~\ref{SecTools}, at which the covariance is diagonal,
\begin{align}\label{Dell}
{\rm C}_{\ell m}^{\ell'm'}(f,f')&=\delta(f-f')\,\delta_\ell^{\ell'}\delta_m^{m'}\,D_\ell(f)\,,\nonumber\\
D_\ell(f)&=C^{\rm E}_\ell(f)+N^{\rm psr}_\ell(f)+{\cal N}(f)\,,
\end{align}
with the shot noise~\eqref{Cp}. The covariance is diagonal also in frequency, the sum over the frequencies becomes $T\int\dd f$ (App.~\ref{AppDiscrete}), and the Fisher matrix~\eqref{FisherDef} of the parameters $\lambda_A=\AmpGW_{LM}$ and $\lambda_B=\AmpGW_{L'M'}$ reads 
\be\label{FisherStart}
\mathcal{F}_{AB}=\frac{T}{2}\int_{-f_{\max}}^{f_{\max}}\!\!\dd f\sum_{\ell m,\ell'm'}\frac{1}{D_\ell D_{\ell'}}\,\frac{\partial{\rm C}_{\ell m}^{\ell'm'}}{\partial\lambda^\star_A}\,\frac{\partial{\rm C}_{\ell'm'}^{\ell m}}{\partial\lambda_B}\,,
\ee
where ${\rm C}_{\ell m}^{\ell'm'}$ stands for the coefficient of $\delta(f-f')$ in~\eqref{AllCovariances}. The integral runs over both signs of the frequency, so that $T\int_{-f_{\max}}^{f_{\max}}\dd f=N_f$, Eq.~\eqref{NfPerfect}.

We now compute the derivatives. The covariance~\eqref{AllCovariances} depends on the $\AmpGW_{LM}$ through the signal $\mathcal S$, with the weight $1-\sum_iw_i^2$, and through the self term; the noise does not depend on them. The derivative of the signal follows from~\eqref{DefS} and~\eqref{clm}. The self term depends on the sky through the variance $\mathcal M(\gr{n},\gr{n})=2\mathcal M^{\rm E}(\gr{n},\gr{n})$ of a pulsar, which contains only its multipoles $L\le2$, Eq.~\eqref{Mnn}; inserting~\eqref{Mnn} in~\eqref{Selfpart} and using the Gaunt integral~\eqref{Gaunt} gives its derivative. The two derivatives have the same dependence on $m$ and $m'$, and their sum is
\begin{align}\label{dSself}
\frac{\partial{\rm C}_{\ell m}^{\ell'm'}}{\partial\AmpGW_{LM}}&=\tilde{\cal P}\,\tilde a_{L\ell\ell'}\,(-1)^m\sqrt{\frac{2L+1}{4\pi}}\troisj{L}{\ell}{\ell'}{M}{-m}{m'}\,,\nonumber\\
\tilde a_{L\ell\ell'}&=\Big(1-\sum_iw_i^2\Big)\,a^{\rm E}_{L\ell\ell'}\nonumber\\
&\quad+8\pi q_L\sum_iw_i^2\sqrt{(2\ell+1)(2\ell'+1)}\troisj{L}{\ell}{\ell'}{0}{0}{0}\,.
\end{align}
The first term of $\tilde a_{L\ell\ell'}$ comes from the signal, with $a^{\rm E}_{L\ell\ell'}$ of~\eqref{clm} and $F^{\rm E}_\ell=0$ for $\ell<2$; the second comes from the self term, with $q_L$ of~\eqref{qL}, and vanishes for $L\ge3$. In~\eqref{FisherStart} the sum over $m,m'$ of the products of the $m$-dependent factors gives $\delta_{LL'}\delta_{MM'}/(4\pi)$, by~\eqref{Ortho3j}, so that the Fisher matrix is diagonal,
\begin{align}\label{FisherAself}
&\mathcal{F}(\AmpGW_{LM}, \AmpGW_{L'M'})=\frac{T}{2} \frac{\delta_{LL'}\delta_{MM'}}{4\pi} \sum_{\ell, \ell'=0}^{\ell_{\rm cut}}\int_{-f_{\max}}^{f_{\max}}\!\! \frac{\tilde{\mathcal{P}}(f)^2\,\tilde a_{L\ell\ell'}^2 }{D_\ell(f)\,D_{\ell'}(f)} \dd f \,,
\end{align}
and the error on each multipole, introduced in Eq.~\eqref{sigmaLregimes} for the ideal array, is
\begin{align}\label{VarA}
\sigma_L^{-2}=\text{Var}^{-1}(\hat{\AmpGW}_{LM})
=\mathcal{F}(\AmpGW_{LM}, \AmpGW_{LM})\,.
\end{align}

Each pair of multipoles $(\ell,\ell')$ of the data, at each frequency, contributes the square of the response $\tilde{\cal P}\,\tilde a_{L\ell\ell'}$ of its covariance to $\AmpGW_{LM}$, divided by the variances $D_\ell$ and $D_{\ell'}$ of the two multipoles. This is the variance of the QML estimator of Sec.~\ref{SecTools}, which here combines, with inverse-variance weights, the bipolar combinations of the data~\cite{Hajian:2003qq}, i.e.\ the products of the two multipoles of the data which a multipole $(L,M)$ of the sky correlates. The second term of $\tilde a_{L\ell\ell'}$ in~\eqref{dSself}, due to the self term, is the information of the auto-correlations. It is available only if the noise of each pulsar is known, since the auto-correlation of a pulsar measures the sum of the signal and of its noise. Equation~\eqref{FisherAself} is for known noises, as are the forecasts of this paper; the opposite case, a free red noise per pulsar, is treated in Secs.~\ref{SecNoise} and~\ref{SecIPTA}.

The sum over $\ell$ must be cut, since the self term, unlike $C^{\rm E}_\ell\propto\ell^{-4}$, does not decay with $\ell$. The $N_p$ pulsars give at most $N_p$ independent data at each frequency, i.e.\ the multipoles up to $(\ell_{\rm cut}+1)^2=N_p$; beyond, the multipoles are combinations of the same data, which the diagonal covariance would count as independent. Hence $\ell_{\rm cut}=\lfloor\sqrt{N_p}\rfloor-1$, i.e.\ $\ell_{\rm cut}=10$ for $N_p=130$.

For the monopole, i.e.\ the amplitude $\AmpGW_{00}/\sqrt{4\pi}$ of the background, Eq.~\eqref{FisherAself} gives
\begin{align}\label{Fisos}
4\pi\sigma_0^{-2}&=\sum_{\ell=0}^{\ell_{\rm cut}}\text{SNR}_{\ell}^2\,,\\
\text{SNR}_{\ell}^2 &= \frac{2\ell+1}{2} T \int_{-f_{\max}}^{f_{\max}}\!\! \left[\frac{C^{\rm E}_\ell(f)+N^{\rm psr}_\ell(f)}{ C^{\rm E}_\ell(f) + N^{\rm psr}_\ell(f) + {\cal N}(f)} \right]^2\dd f \,,\nonumber
\end{align}
where the numerator is the derivative of the variance~\eqref{Dell} of the data with respect to the amplitude of the background. The pulsar shot noise is in the numerator because it is made of the GW signal of the pulsars, Eq.~\eqref{Cp}, and is multiplied by the same amplitude as $C^{\rm E}_\ell$. The noise ${\cal N}$ does not depend on the background, and is only in the denominator. Without noise,
\be\label{perfect}
\text{SNR}_{\ell}^2 = \frac{2\ell+1}{2} N_f\,,
\ee
for every $\ell$, with $N_f$ of Eq.~\eqref{NfPerfect}, and the sum up to $\ell_{\rm cut}$ gives $4\pi\sigma_0^{-2}\simeq N_fN_p/2$, the error of the ideal array (Sec.~\ref{SecIdealErrors}). When the noise dominates, ${\cal N}\propto1/N_p$ by~\eqref{DefNoisef}, and $\text{SNR}_{\ell}^2\propto N_p^2$. These two limits agree with those of the catalogue approach  for large $N_p$ (App.~\ref{AppFisherLimits}). The two approaches are compared in Sec.~\ref{SecStochVsCat}.

\subsection{Errors on the energy density power spectrum}\label{NellOSt}

In the stochastic approach the positions of the pulsars are random too, and the covariance of the data, hence ${\rm Var}(\hat{\AmpGW}_{LM})$ of Eq.~\eqref{VarA}, includes their average, which gives the pulsar shot noise $N^{\rm psr}_\ell$. The variances below are thus those of a typical array of $N_p$ pulsars with the given noises. The errors on the multipoles are then uncorrelated, and Eq.~\eqref{VarClGeneral} reduces to
\begin{align}\label{VarClRealisation}
&\text{Var}\left(\mathcal{C}_L^{\Omega_{\text{GW}}}\right)=\frac{2}{(2 L+1)^2}\\
&\times \sum_M \left[\text{Var}^2\left(\left(\Omega_{\text{GW}}\right)_{LM} \right)+ 2 \text{Var}\left(\left(\Omega_{\text{GW}}\right)_{LM} \right)|(\Omega_{\text{GW}})_{LM}|^2\right]\,.\nonumber
\end{align}
Moreover, $\text{Var}(\hat{\AmpGW}_{LM})$, given by~\eqref{VarA}, does not depend on $M$, and $\text{Var}((\Omega_{\rm GW})_{LM})=(\bar\Omega_{\rm GW}/4\pi)^2\,\text{Var}(\hat{\AmpGW}_{LM})$ by Eq.~\eqref{multipoles}. The sum over $M$ in~\eqref{VarClRealisation} then gives directly the spectrum of our sky, 
 \begin{align}\label{VarCl}
&\text{Var}\left(\mathcal{C}_L^{\Omega_{\text{GW}}}\right)=\frac{2}{2 L+1}\times\\
&\left[\left(\frac{\bar{\Omega}_{\text{GW}}}{4\pi} \right)^4 \text{Var}^2 \left(\hat{\AmpGW}_{LM}\right) + 2 \left(\frac{\bar{\Omega}_{\text{GW}}}{4\pi} \right)^2 \text{Var}\left(\hat{\AmpGW}_{LM}\right) \mathcal{C}_L^{\Omega_{\text{GW}}}\right]\,,\nonumber
 \end{align}
which holds for any realization of the Universe. 
In terms of
\be\label{NellOmega}
\mathcal{N}_{L}^{\Omega_\text{GW}}\equiv\left(\frac{\bar{\Omega}_{\text{GW}}}{4\pi}\right)^2\text{Var}\left(\hat{\AmpGW}_{LM}\right)\,,
\ee
the angular power spectrum of the noise of the reconstructed map, Eq.~\eqref{VarCl} reads
\be\label{VarClNell}
\text{Var}\left(\mathcal{C}_{L}^{\Omega_{\text{GW}}}\right)=\frac{2}{2L+1}\left[\left(\mathcal{N}_{L}^{\Omega_{\rm GW}}\right)^2+2\,\mathcal{N}_{L}^{\Omega_{\rm GW}}\,\mathcal{C}_{L}^{\Omega_{\text{GW}}}\right]\,.
\ee
The factor $\bar\Omega_{\rm GW}(f)/4\pi$ only converts the map of the $\AmpGW_{LM}$, which is the same at all frequencies, into an energy density at the frequency $f$. It is the same for the noise and for the sky, and cancels in the ratio to the monopole, $\mathcal{N}^{\Omega_{\rm GW}}_L/\mathcal{C}^{\Omega_{\rm GW}}_0=\sigma_L^2/4\pi$, the form used in Sec.~\ref{ToDet}.

The spectrum $\mathcal{N}_L^{\Omega_{\rm GW}}$ is the noise of the map, the analogue of the instrumental noise of a CMB map. Indeed, the reconstructed map is the sky plus an error, $\hat{\AmpGW}_{LM}=\AmpGW_{LM}+\delta\AmpGW_{LM}$, where $\delta\AmpGW_{LM}$ has zero mean and the variance $\sigma_L^2$ of Eq.~\eqref{VarA}. Averaging $|\hat{\AmpGW}_{LM}|^2$ over the realisations of the GW field and of the noise gives $|\AmpGW_{LM}|^2+\sigma_L^2$, so that the average of the spectrum of the map is $\mathcal{C}_L^{\Omega_{\rm GW}}+\mathcal{N}_L^{\Omega_{\rm GW}}$. Equation~\eqref{VarClNell} is the variance of this spectrum for a given sky. Its first term comes from the noise alone, and the second from the product of the noise with the sky. If the sky is random too, its cosmic variance, given after Eq.~\eqref{AngularSpA}, is added, and the total variance is
\be\label{VarClTot}
{\rm Var}_{\rm tot}\big(\mathcal{C}_{L}^{\Omega_{\text{GW}}}\big)=\frac{2}{2L+1}\Big(\langle\mathcal{C}_{L}^{\Omega_{\text{GW}}}\rangle_{\rm cos}+\mathcal{N}_{L}^{\Omega_{\rm GW}}\Big)^2\,.
\ee
It is that of a Gaussian map whose spectrum is the sum of those of the sky and of the noise. This is the form used in Sec.~\ref{ToDet}, where $\mathcal{N}_L^{\Omega_{\rm GW}}$ decides which anisotropies can be detected.

In summary, the average over the positions of the pulsars makes the covariance of the data diagonal for the isotropic fiducial model, and the Fisher matrix~\eqref{FisherAself} follows in closed form. Three terms enter it, namely the signal, the noise of the pulsars and the pulsar shot noise, due to their finite number. When the signal dominates, the error on the monopole decreases as $N_p^{-1/2}$, and those on the higher multipoles more slowly, because the pulsar term acts as a noise for them (Sec.~\ref{SecIdealErrors}). When the noise dominates, all the errors decrease as $1/N_p$ for large $N_p$. The auto-correlations of the pulsars measure the multipoles $L\le2$ only, and only if the noise of each pulsar is known. These errors are an estimate for a typical array, not a bound for a given one (Sec.~\ref{SecStochVsCat}).

\subsection{Catalogue versus stochastic approach}\label{SecStochVsCat}

The catalogue and the stochastic approaches, Secs.~\ref{SecCatalogue} and~\ref{SecStochastic}, answer different questions. The catalogue approach gives the errors of a given array. The data are the Fourier modes $\tilde z^{\rm pos}(\gr{n}_i,f_p)$ of each pulsar, Eq.~\eqref{zpolfn}, their covariance~\eqref{DefCab} is that of the positions and of the noise of the array, and the inverse of the Fisher matrix~\eqref{FisherFinal}, computed numerically, is the Cram\'er--Rao bound. This matrix is not diagonal, so that the errors depend on $L$ and $M$, and are marginalised.

In the stochastic approach, the pulsar positions are random variables uniformly distributed on the sky, and the data are the multipoles $\tilde z^N_{\ell m}$ of Eq.~\eqref{DefzlmN}, built from a weighted sum over pulsars. Their covariance~\eqref{AllCovariances} is averaged over GW realisations, pulsar noise and pulsar positions. The finite sampling of the sky appears as the shot noise $N^{\rm psr}_\ell$, and the noise of the individual pulsars enters only through the combination ${\cal N}=\sum_iw_i^2{\cal N}_i$. Since the ensemble of arrays is statistically isotropic, for an isotropic background this covariance is diagonal in $(\ell,m)$ and independent of $m$. The Fisher matrix~\eqref{FisherAself} is then proportional to $\delta_{LL'}\delta_{MM'}$ and independent of $M$, so that each $\AmpGW_{LM}$ is measured independently, with a variance that depends only on $L$, and Eq.~\eqref{VarCl} applies. This approach gives the typical performance of an array of $N_p$ pulsars with a given noise level and makes the scaling with $N_p$ explicit. It is however an estimate, not a bound, since it replaces the covariance of the array by its average over the positions.

The two approaches coincide in the two limits where the Fisher matrix of the catalogue approach can be evaluated analytically (App.~\ref{AppFisherLimits}), namely for the monopole of noiseless pulsars, and when the noise of the pulsars dominates. Between these limits, for the array of Table~\ref{tab:fiducial}, the stochastic estimate stays within $20\%$ of the bound for $L\le10$, and $40\%$ at $L=L_{\max}=11$ (Fig.~\ref{FigFiltered} of Sec.~\ref{SecDetection}). 

The differences have two origins. First, the sums over $\ell$ and $\ell'$ in~\eqref{FisherAself} stop at $\ell_{\rm cut}$, while Eq.~\eqref{FisherFinal} contains all the pairs of pulsars without any cut. Second, Eq.~\eqref{FisherFinal} uses the covariance~\eqref{DefCab} for the positions of the array, while the stochastic approach uses its average over the positions, Eq.~\eqref{AllCovariances}. For instance the variance of each pulsar, $\mathcal{M}_{ii}$ in~\eqref{DefCab}, is replaced by its average over the sky, the self term~\eqref{Selfpart}. Table~\ref{TabErrors} summarises the two approaches. 

\begin{table*}
\centering\footnotesize\renewcommand{\arraystretch}{1.35}\begin{tabularx}{\textwidth}{@{}l>{\raggedright\arraybackslash}X>{\raggedright\arraybackslash}X@{}}
\hline\hline
 & Catalogue approach (Sec.~\ref{SecCatalogue}) & Stochastic approach (Sec.~\ref{SecStochastic})\\
\hline
Pulsars & $N_p$ pulsars with noise ${\cal N}_i$, given positions & $N_p$ pulsars with noise ${\cal N}_i$, positions averaged\\
Data & $\tilde z^{\rm pos}(\gr{n}_i,f_p)$, Eq.~\eqref{zpolfn} & $\tilde z^N_{\ell m}(f)$, Eq.~\eqref{DefzlmN}, $\ell\le\ell_{\rm cut}=\lfloor\sqrt{N_p}\rfloor-1$\\
Covariance & Eq.~\eqref{DefCab}, not diagonal & Eq.~\eqref{AllCovariances}, diagonal for the isotropic fiducial model\\
Fisher matrix & Eq.~\eqref{FisherFinal}, numerical & Eq.~\eqref{FisherAself}\\
Errors & depend on $L$ and $M$, marginalised over $L\le L_{\max}$ (Sec.~\ref{SecFisherVar}) & $\sigma_L$, the same for all $M$\\
Limited by & randomness of the GW field, finite number of pulsars, their noise and their positions & the same, with the positions averaged\\
Noiseless pulsars & signal-dominated limit, Eq.~\eqref{Fisher2}: the ideal array of Sec.~\ref{SecPerfect}, Table~\ref{TabIdealMain} & errors on $L\ge2$ larger by 25--$45\%$ than for the ideal array (400 to 100 pulsars)\\
Status & Cram\'er--Rao bound for the array & analytic estimate, within $20\%$ of the catalogue approach for $L\le10$, and $40\%$ at $L=L_{\max}=11$, for the array of Table~\ref{tab:fiducial}\\
\hline\hline
\end{tabularx}
\caption{The two approaches in which the errors on the multipoles $\AmpGW_{LM}$ are computed, and the equations which define them. The ideal array of Sec.~\ref{SecPerfect}, with noiseless pulsars, is the limit of the catalogue approach for vanishing noise.}
\label{TabErrors}
\end{table*}

\subsection{The HD curve of a real array}\label{SecVarHD}

Besides the multipoles $\AmpGW_{LM}$, the other observable of an array is the HD curve itself, i.e.\ the correlation of the pairs as a function of their separation, reconstructed without assuming its shape. Section~\ref{SecAvBeta} gave its error in the limit of many noiseless pulsars, the cosmic variance, and showed that its mean is not changed by the anisotropies when the pairs sample all orientations. We now consider a given array, whose pulsars are noisy and whose pairs are finite in number. Both approaches of this paper are then used. The covariance~\eqref{DefCab} of the timing data of the array, which contains the noise of each pulsar, gives the error on the measured curve, as in the catalogue approach. The average over the positions of the pulsars, as in the stochastic approach, gives the typical size of the bias that the anisotropies induce on it.

In practice, for each separation $\beta$, one averages the correlations of the pairs of distinct pulsars whose separation falls in a bin around $\beta$~\cite{Allen:2022ksj,NANOGrav:2023gor}. With equal weights for the $N_\beta$ pairs of the bin, for illustration, the estimator is the version of Eq.~\eqref{Gammahat} for the pairs of a real array, built from the timing data of Sec.~\ref{SecFitData},
\be\label{Gammabin}
\hat\Gamma(\beta)=\frac{1}{N_\beta}\sum_{i<j}\frac{2}{N_f}\sum_{p=1}^{N_f/2}\frac{{\rm Re}\big[z_{(i,p)}z^\star_{(j,p)}\big]}{\tilde{\cal P}^{\rm pos}(f_p,f_p)}\,,
\ee
where the sum runs over the pairs of the bin and the frequencies are counted with the rule~\eqref{NfPerfect}; the optimal weights for a given array are derived in~\cite{Allen:2022ksj,Allen:2024uqs}. The data contain the noise of the pulsars, but the sum runs over pairs of distinct pulsars, whose noises are uncorrelated. The noise thus does not bias the estimator, and enters only its variance, through the auto-correlations of the pulsars.

At the fiducial model, the isotropic sky, the mean of the estimator is the HD curve averaged over the pairs of the bin, $\bar\mu(\beta)=\sum_{i<j}\mu_{ij}/N_\beta$. Its variance follows from Isserlis' theorem with the covariance~\eqref{DefCab}. Neglecting the correlations between frequencies due to the timing-model fit,
\begin{align}\label{VarGammabin}
{\rm Var}[\hat\Gamma(\beta)]=&\;\frac{2}{N_f^2N_\beta^2}\sum_{p=1}^{N_f/2}\sum_{i<j}\sum_{k<l}\big[C_{ik}(f_p)\,C_{jl}(f_p)\nonumber\\
&\qquad+C_{il}(f_p)\,C_{jk}(f_p)\big]\,,
\end{align}
where $C_{ij}(f_p)\equiv\mu_{ij}+\delta_{ij}\,{\cal N}^{\rm pos}_i(f_p,f_p)/[4\pi\tilde{\cal P}^{\rm pos}(f_p,f_p)]$ is the covariance~\eqref{DefCab} of the data at the frequency $f_p$, normalised by the spectrum. The double sum over the pairs of the bin has two kinds of terms. When the two pairs have no pulsar in common, only the HD correlations $\mu$ between their pulsars enter. These terms give the cosmic variance, Eq.~\eqref{VarAllen} with $\mu_\ell=\mu^{\rm E}_\ell$ for many pulsars, which remains for any number of pulsars. When the two pairs share a pulsar, its auto-correlation $C_{ii}$, which contains the pulsar term and the noise, enters. These terms give the pulsar variance of~\cite{Allen:2022dzg,Allen:2022ksj}, which decreases when pulsars are added, since the fraction of the pairs of pairs which share a pulsar is about $4/N_p$ (see~\cite{Fleury:2025sparsity} for the same effect in cosmology).

For an anisotropic sky the HD curve measured by an array, Eq.~\eqref{Gammabin}, is affected by the anisotropies. Each pair measures its own correlation, Eq.~\eqref{GHDexp}, which depends on its orientation, and the pairs of a bin, finite in number, do not sample all orientations. For given positions of the pulsars, the mean of the estimator is therefore the sum of two terms,
\begin{align}\label{MeanGammabin}
\langle\hat\Gamma(\beta)\rangle_{h,{\cal N}}&=\bar\mu(\beta)+\lambda(\beta)\,,\nonumber\\
\lambda(\beta)&\equiv\sum_{L\ge1,M}\AmpGW_{LM}\,\frac{1}{N_\beta}\sum_{i<j}\mathcal M^{LM}_{ij}\,.
\end{align}
The first, $\bar\mu(\beta)=\sum_{i<j}\mu_{ij}/N_\beta$, is the HD curve averaged over the pairs of the bin. The second is what we call the leakage of the anisotropies into the HD curve, i.e.\ the part of the measured curve which comes from the anisotropic correlations of the pairs, and which an analysis assuming an isotropic sky would attribute to the curve. If the pairs of the bin sampled all orientations it would vanish, by the property~\eqref{AvOrient}. For a given array it is a bias, set by the sky and by the positions of the pulsars. Its typical size requires an average over these positions, as in the stochastic approach.

\begin{figure}
\centering
\includegraphics[width=\columnwidth]{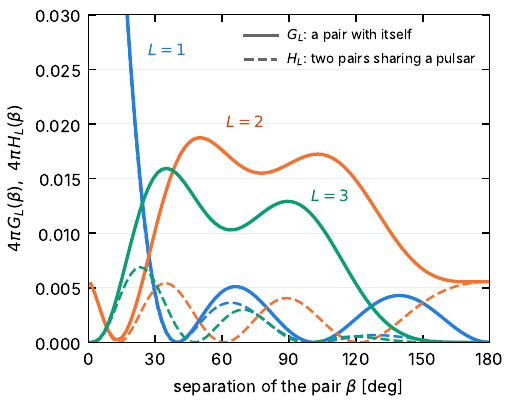}
\caption{The functions $4\pi G_L(\beta)$ (solid) and $4\pi H_L(\beta)$ (dashed) of Eq.~\eqref{GLHL}, for $L=1$, 2 and 3. For a multipole with $C^{\AmpGW}_L/C^{\AmpGW}_0=\epsilon$, the variance~\eqref{VarLeak} of the leakage is $\epsilon$ times the solid curve divided by $N_\beta$, plus four times the dashed curve divided by $N_p$. It is to be compared with the square of the HD curve, at most $1/9$.}
\label{FigLeak}
\end{figure}

With random positions, the leakage can only be characterised statistically. Its mean over the positions vanishes, again by~\eqref{AvOrient}, i.e.\ the leakage scatters around zero from one array to another. Its variance over the positions, for $N_p\gg1$, is (App.~\ref{AppLeak})
\be\label{VarLeak}
{\rm Var}_{\rm psr}[\lambda(\beta)]\simeq\sum_{L\ge1}C^{\AmpGW}_L\left[\frac{4H_L(\beta)}{N_p}+\frac{G_L(\beta)}{N_\beta}\right]\,.
\ee
It is proportional to the spectrum of our sky, through two functions of the separation. They are built from the functions $\mathcal{M}_{LM}$ of Eq.~\eqref{MLM} for a pulsar at the pole, $\gr{e}_z$, and a partner $\gr{n}_\beta$ at the angle $\beta$ from it, in the plane $\varphi=0$, where they are real,
\begin{align}\label{GLHL}
G_L(\beta)&\equiv\sum_{M=-L}^{L}\big[\mathcal{M}_{LM}(\gr{e}_z,\gr{n}_\beta)\big]^2\,,\nonumber\\
H_L(\beta)&\equiv\big[\mathcal{M}_{L0}(\gr{e}_z,\gr{n}_\beta)\big]^2\,.
\end{align}
They are shown in Fig.~\ref{FigLeak}, and the two terms of Eq.~\eqref{VarLeak} have a simple origin. If the $N_\beta$ pairs of the bin were independent, their leakages would average down as $1/N_\beta$. This is the second term, where $\sum_LC^{\AmpGW}_LG_L$ is the mean square leakage of one pair. But the pairs which share a pulsar leak in the same way, in proportion to the anisotropy of the sky in the direction of that pulsar. This common part survives the average over the partners of the pulsar; it is the term $M=0$ alone, hence $H_L\le G_L$, and it averages down only as $1/N_p$. This first term dominates for large arrays, since $N_\beta$ grows as $N_p^2$.

For the IPTA-like array of Sec.~\ref{SecDetection} (Table~\ref{tab:fiducial}), the estimator~\eqref{Gammabin}, with the frequencies weighted by their inverse variance, measures the HD curve in bins of $12^\circ$ with an error of 30 to 50\% of the curve, larger near its zeros. The expected anisotropies do not change this measurement. The kinematic dipole shifts the measured curve by about $10^{-3}$ of its error.
The largest anisotropies of a background of binaries are those of their shot noise, due to their discreteness (Sec.~\ref{SecValidity}). For the population of~\cite{Barausse:2023yrx}, which is our reference in this work, they shift the measured curve by less than $10\%$ of its error. There is therefore no need to fit the anisotropies to test the HD shape. If needed, the leakage could be removed by fitting the anisotropies together with the curve, with the QML estimator of Sec.~\ref{SecTools}, or as in the multiple-component optimal statistic of NANOGrav, which fits several correlation patterns at once, since for a non-uniform distribution of pulsars the HD correlation is not orthogonal to the monopolar and dipolar ones~\cite{Sardesai:2023mcos,NANOGrav:2023methods}.

\section{Forecasts for current arrays}\label{SecDetection}

This section applies the catalogue and the stochastic approaches to an array representative of the third IPTA data release, with 130 pulsars, and to the 25 pulsars of EPTA DR2new. We first describe how we model the noise of the pulsars (Sec.~\ref{SecNoise}) and how we marginalise the errors on the multipoles (Sec.~\ref{SecFisherVar}). We then compute these errors for the IPTA-like array and repeat the forecast for EPTA DR2new.

\subsection{Noise modelling}\label{SecNoise}

We parametrize the noise of each pulsar with the standard white plus power-law red model used in PTA analyses~\cite{Hazboun:2019vhv}. In terms of the \emph{one-sided} timing-residual noise spectral density $P^{\rm HRS}_{n,i}(f)$ of~\cite{Hazboun:2019vhv},
\be\label{PnHRS}
P^{\rm HRS}_{n,i}(f)=2\sigma_i^2\Delta\eta+\frac{A^2_{{\rm RN},i}}{12\pi^2 f_{\rm yr}^3}\left(\frac{f}{f_{\rm yr}}\right)^{-\gamma_{{\rm RN},i}}\,,\qquad f>0\,,
\ee
where $\sigma_i$ is the white noise of the times of arrival (TOAs) of the pulses of pulsar $i$, per observing epoch,\footnote{It combines the formal uncertainty $\sigma_{\rm TOA}$ of the TOAs with the parameters EFAC ($E_F$), EQUAD ($E_Q$) and ECORR ($E_C$) of PTA noise models, $\sigma_i^2=E_F^2(\sigma_{\rm TOA}^2+E_Q^2)/n_e+E_C^2$ for $n_e$ TOAs per epoch [Eq.~(85) of~\cite{Hazboun:2019vhv} and Eq.~(2) of~\cite{NANOGrav15:noise}]. ECORR, mainly due to pulse jitter, is correlated within an epoch and does not average down.} $\Delta\eta$ the observing cadence, $f_{\rm yr}=1/(1\,{\rm yr})\simeq3.17\times10^{-8}$ Hz, and $A_{{\rm RN},i}$, $\gamma_{{\rm RN},i}>0$ the amplitude and the spectral index of the red noise. With the same conventions, the GW background contributes to the residuals of a pulsar
\be
\frac{S_h}{12\pi^2f^2}=\frac{A^2}{12\pi^2f_{\rm yr}^3}(f/f_{\rm yr})^{-\gamma}\,,
\ee
with $S_h$ the strain spectral density of Eq.~\eqref{hhSpectra}, $A$ the characteristic strain at $f_{\rm yr}$, $h_c=A(f/f_{\rm yr})^{-2/3}$, and $\gamma=2-\alpha=13/3$ ($\alpha=-7/3$ of Eq.~\eqref{gamma}).

\noindent Our noise spectral density ${\cal N}_i(f)$, defined in~\eqref{Ncorsivo}, is two-sided and refers to the redshift. The two are related by
\be\label{NiFromHRS}
\frac{{\cal N}_i(f)}{4\pi}=\frac{(2\pi f)^2}{2}\,P^{\rm HRS}_{n,i}(|f|)\,,
\ee
where the factor $1/2$ converts one-sided to two-sided and $(2\pi f)^2$ converts residuals to redshift, cf.~\eqref{ReplacementTimeResiduals}. For timing residuals one simply drops the factor $(2\pi f)^2$. With these conventions, the signal and noise entering the auto-correlation of a single pulsar's residuals are directly comparable,
\be
\langle \tilde{r}_i(f)\tilde{r}^\star_i(f')\rangle=\delta(f-f')\frac{1}{2}\left[\frac{S_h(|f|)}{12\pi^2 f^2}+P^{\rm HRS}_{n,i}(|f|)\right]\,,
\ee
where $\tilde r_i$ is the Fourier transform of the timing residuals of pulsar $i$, and the first term is $\mu_{ii}\,\tilde{\cal P}(f)/(2\pi f)^2$ with $S_h=4\tilde{\cal P}$ and $\mu_{ii}=2\mu^{\rm E}(0)=2/3$, pulsar term included. For the toy model in which all pulsars have the same noise, ${\cal N}_i$ is the same for all $i$, and ${\cal N}={\cal N}_i/N_p$ for $w_i=1/N_p$, Eq.~\eqref{DefNoisef}.

We do not include a dispersion-measure (DM) noise term. DM variations are chromatic and uncorrelated between pulsars, so that they enter only the auto-correlations, like an intrinsic red noise. They are either absorbed in the timing model (NANOGrav~\cite{Hazboun:2019vhv}) or modelled as a chromatic Gaussian process (EPTA~\cite{EPTA_DR2_II}, PPTA~\cite{Goncharov:2021PPTA}, IPTA~\cite{Antoniadis:2022pcn}). We assume that they have been corrected with multi-frequency observations, any residual being absorbed in the parameters of~\eqref{PnHRS}.

The forecasts below assume that the noise of each pulsar is known. To bracket this assumption, we also consider the opposite case, in which each pulsar has a free red noise with the same spectrum as the background. The red noise adds $\frac23(A_{{\rm RN},i}/A)^2\,\tilde{\cal P}^{\rm pos}(f_p,f_q)$ to the auto-correlation of pulsar $i$ in~\eqref{DefCab}, and we marginalise over the $A^2_{{\rm RN},i}$. Since the two terms have the same spectrum, the auto-correlation measures only their sum, and any change of $\mathcal{M}_{ii}$ due to the anisotropies in the sky is absorbed by $A_{{\rm RN},i}$. The auto-correlations thus no longer carry information on the sky, which is measured by the pairs of distinct pulsars only. This is the least favourable case.

A free white-noise level per pulsar has instead almost no effect, because its spectrum is different. In the timing residuals a white noise is the same at all frequencies, while the background is strong at low frequencies and decreases steeply. The high frequencies, where the background is negligible, then measure the level of the white noise of the pulsar, which is thus known at the low frequencies, where the background is measured.

\subsection{Marginalised errors on the multipoles}\label{SecFisherVar}

In the stochastic approach the errors on the multipoles follow directly from the Fisher matrix~\eqref{FisherAself}, by Eq.~\eqref{VarA}. The average over the positions of the pulsars restores statistical isotropy, so that the multipoles decouple and the error $\sigma_L$ does not depend on $M$. Marginalising over the other multipoles then changes nothing.

In the catalogue approach the array is a given one, and it breaks statistical isotropy, through its uneven coverage of the sky and its finite number of pairs. Different multipoles are then partially degenerate. In particular, the monopole is always correlated with the anisotropic multipoles, so that its error grows when they are fitted as well~\cite{Ali-Haimoud:2020iyz}. The errors relevant for an anisotropy search are therefore the marginalised ones (Sec.~\ref{SecTools}). To compute them we use real parameters, $\AmpGW_{L0}=x_{L0}$ and $\AmpGW_{LM}=x_{LM}+\ii\,y_{LM}$ for $M>0$, since the reality condition fixes $\AmpGW_{L\,-M}=(-1)^M\AmpGW^\star_{LM}$. Writing $\varepsilon$ for any of these parameters, the Fisher matrix~\eqref{FisherFinal} becomes
\begin{align}
\mathcal{F}_{\varepsilon\varepsilon'}&=\frac12\,{\rm Tr}\Big[{\rm C}^{-1}\partial_\varepsilon {\rm C}\,{\rm C}^{-1}\partial_{\varepsilon'}{\rm C}\Big]\,,\nonumber\\
\partial_\varepsilon {\rm C}_{ab}&=\mathcal{K}^{\varepsilon}_{ij}\,\tilde{\cal P}^{\rm pos}(f_p,f_q)\,,
\end{align}
with $\mathcal{K}^{x_{L0}}=\mathcal{K}^{L0}$, $\mathcal{K}^{x_{LM}}=2\,{\rm Re}\,\mathcal{K}^{LM}$ and $\mathcal{K}^{y_{LM}}=-2\,{\rm Im}\,\mathcal{K}^{LM}$. The variance of $\hat{\AmpGW}_{LM}$ marginalised over all the multipoles with $L\le L_{\max}$ (Sec.~\ref{SecTools}) is
\be
{\rm Var}(\hat{\AmpGW}_{LM})=\big(\mathcal{F}_{L_{\max}}^{-1}\big)_{xx}+\big(\mathcal{F}_{L_{\max}}^{-1}\big)_{yy}\,,
\ee
where $x\equiv x_{LM}$, $y\equiv y_{LM}$, and $\mathcal{F}_{L_{\max}}$ is the matrix $\mathcal{F}_{\varepsilon\varepsilon'}$ restricted to $L\le L_{\max}$. For $M=0$ only the first term is present. In practice, the covariance of the data is inverted, the Fisher matrix is computed for the multipoles with $L\le L_{\max}$ only, and this matrix is inverted in turn.\footnote{This variance depends on $L_{\max}$, since fitting only the multipoles $L\le L_{\max}$ amounts to the prior $\AmpGW_{LM}=0$ for $L>L_{\max}$. We take $L_{\max}=\lfloor\sqrt{N_p}\rfloor$, the angular resolution (diffraction) limit of an array of $N_p$ pulsars~\cite{Romano:2016dpx}, which is the criterion of the NANOGrav anisotropy search~\cite{NANOGrav:2023tcn} (for searches in other data sets see~\cite{Taylor2015,Grunthal:2024sor,Chen:2026ppta}). The choice of $L_{\max}$ matters only for the multipoles close to it, whose angular scale is comparable to the spacing of the pulsars: on the finite set of pulsar pairs their templates are partly degenerate with those of the added multipoles, while those of the large scales are not.}

Unlike $\sigma_L$, the marginalised variance depends on $M$, because the array is not isotropic. Figures~\ref{FigFiltered} and~\ref{FigScaling} show one error per multipole for each approach: $\sigma_L$ for the stochastic approach and, for the catalogue approach, the quadratic mean over $M$ of the marginalised errors,
\be
\bar\sigma_L^2\equiv\frac{1}{2L+1}\sum_{M=-L}^{L}{\rm Var}(\hat{\AmpGW}_{LM})\,.
\ee
For EPTA DR2new, whose pulsars are unevenly distributed, Fig.~\ref{FigFiltered} also shows the range of the marginalised errors over $M$.

\subsection{Forecasts for an IPTA-like array}\label{SecIPTA}

\begin{figure}%
\centering
\includegraphics[width=\columnwidth]{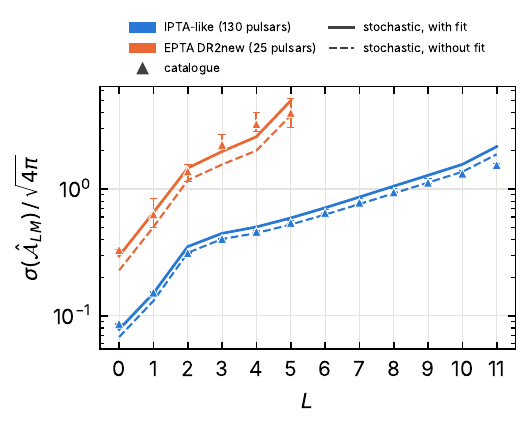}
\caption{Error on each multipole of the sky, in units of the monopole, as a function of $L$, after $T=10$~yr. Blue: the IPTA-like array of Table~\ref{tab:fiducial}, with 130 pulsars. Orange: the 25 pulsars of EPTA DR2new (Table~\ref{TabEPTA}). Triangles: catalogue approach, Eq.~\eqref{FisherFinal}, i.e.\ the errors marginalised over all the multipoles up to $L_{\max}$ (11 for the IPTA-like array, 5 for EPTA DR2new) and their quadratic mean over $M$, $\bar\sigma_L$ of Sec.~\ref{SecFisherVar}. For the IPTA-like array they are the median over 20 random uniform arrays, whose spread (16--84\%, error bars) is only 1 to 4.5\%. For EPTA DR2new the bars show the range over $M$, which is large because its pulsars are unevenly distributed on the sky. Lines: stochastic approach, Eq.~\eqref{FisherAself}, with (solid) and without (dashed) the fit of the timing model, which the catalogue approach always includes.}
\label{FigFiltered}
\end{figure}

\begin{figure*}
\centering
\includegraphics[width=\textwidth]{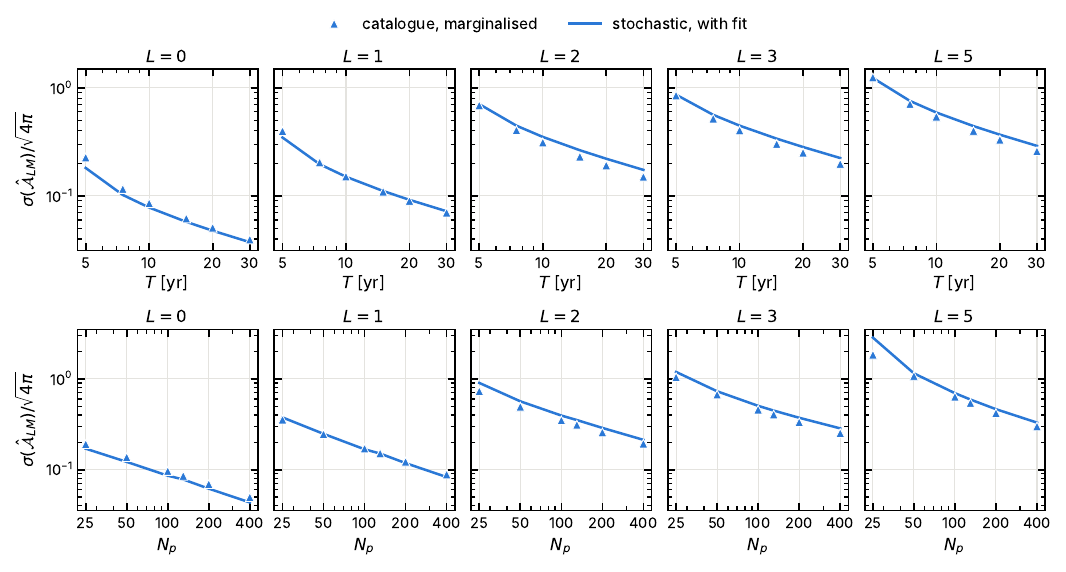}
\caption{Errors on the multipoles $L=0$, 1, 2, 3 and 5, in units of the monopole, as a function of the observation time (top, 130 pulsars) and of the number of pulsars (bottom, $T=10$~yr), with the noise of Table~\ref{tab:fiducial}. Triangles: catalogue approach, marginalised over $L\le L_{\max}=\lfloor\sqrt{N_p}\rfloor$. Line: stochastic approach. Both include the fit of the timing model. The arrays are nested: the 130 pulsars of Table~\ref{tab:fiducial}, completed with pulsars drawn uniformly on the sky.}%
\label{FigScaling}
\end{figure*}

We consider an array representative of the forthcoming third data release of the IPTA~\cite{InternationalPulsarTimingArray:2023mzf}: 130 pulsars spread uniformly on the sky, observed every 5~days for 10~yr, all with the same white noise, $\sigma_i=1\,\mu$s, and no red noise (Table~\ref{tab:fiducial}). The fiducial background is isotropic, with $h_c=A(f/f_{\rm yr})^{-2/3}$ and $A=3\times10^{-15}$ as in~\cite{QuelquejayLeclere:2026zombie}, i.e.\ $\tilde{\cal P}(f)=(A^2/4f_{\rm yr})(f/f_{\rm yr})^{-7/3}$ by Eq.~\eqref{hcdef}. From the residuals we remove a quadratic, i.e.\ the fit of the spin frequency and of its derivative, and both approaches use the frequencies $f_p=p/T$ with $|p|\le30$.\footnote{The noise level is $2\sigma_i^2\Delta\eta\simeq8.6\times10^{-7}\,{\rm s}^3$, from which ${\cal N}_i$ follows by~\eqref{NiFromHRS}. The fit has $n_{\max}=2$ for the residuals, i.e.\ $n_{\max}=1$ for the redshift in~\eqref{Defzpol}; we neglect the fit of the sky positions of~\cite{QuelquejayLeclere:2026zombie}, which removes power around $f=1/{\rm yr}$. In the stochastic approach all the pulsars have the same weight $w_i=1/N_p$ at all frequencies, the inverse-noise weighting for identical noises, so that the fit acts on each multipole of the data as on the residuals of a single pulsar, Eq.~\eqref{zpolfn}, and $\tilde{\cal P}$ in~\eqref{FisherAself} is replaced by the eigenvalues of $\tilde{\cal P}^{\rm pos}_{pq}$ relative to the filtered noise. Figure~\ref{FigScaling} and the case of a free red noise use one of the 20 random arrays of Fig.~\ref{FigFiltered}.}

Figure~\ref{FigFiltered} shows the errors on the multipoles. In the catalogue approach the monopole, i.e.\ the power of the background, is measured to $9\%$, and the errors grow with $L$, exceeding the monopole for $L\ge9$. The multipoles $L\le2$ are measured better than the higher ones because, besides the cross-correlations, the data of each pulsar alone also measure them: the variance of a single pulsar depends on the sky only through its monopole, dipole and quadrupole, Eq.~\eqref{Mnn}. The 130 auto-correlations thus add information on these three multipoles, and the errors are $15\%$ of the monopole for the dipole and $31\%$ for the quadrupole. The multipoles $L\ge3$ are measured by the pairs of distinct pulsars only, as for the ideal array of Sec.~\ref{SecPerfect}.

This gain on $L\le2$ requires the noise of each pulsar to be known. With a free red noise per pulsar (Sec.~\ref{SecNoise}), the errors on the monopole, the dipole and the quadrupole grow to $22\%$, $33\%$ and $39\%$ of the monopole, while those on $L\ge3$ change by less than $5\%$; a free white-noise level changes nothing. The errors on $L\ge3$ are therefore robust, while those on $L\le2$ in Fig.~\ref{FigFiltered} are optimistic.

The stochastic approach reproduces the catalogue errors within $20\%$ up to $L=10$. The larger difference at $L=L_{\max}=11$, $40\%$, is an edge effect: the catalogue error on the last fitted multipole is reduced (Sec.~\ref{SecFisherVar}). The fit of the timing model increases the errors by about $15\%$ relative to an analysis without the fit (dashed lines in Fig.~\ref{FigFiltered}), since it removes the lowest frequencies, where the signal dominates.

Figure~\ref{FigScaling} shows how the errors decrease with the number of pulsars and with the observation time. Where the signal dominates each pulsar adds one independent mode, and the errors on $L\le1$ decrease as $N_p^{-1/2}$, Eq.~\eqref{perfect}. For $L=2$ and 3 the decrease is slower for large arrays, since the pulsar term acts as a noise for these multipoles (Sec.~\ref{SecIdealErrors}): between 200 and 400 pulsars the error on $L=3$ decreases as $N_p^{-0.40}$, against $N_p^{-0.48}$ for the monopole. For $L=5$ the decrease is steeper at small $N_p$, since 25 pulsars do not resolve this multipole, $(L+1)^2=36>N_p$ (Sec.~\ref{SecEPTA}). With the observation time the errors first decrease steeply, as the fit removes less and less of the signal, and then as $T^{-1/2}$. In the stochastic approach the fit increases the errors, relative to those without the fit, by $35$--$60\%$ for $T=5$~yr, $11$--$15\%$ for 10~yr and $3$--$4\%$ for 30~yr.

\begin{table}
\centering
\begin{tabular}{ll}
\hline\hline
Array    & $N_p=130$ (uniform on sky), $T=10$~yr, $\Delta\eta=5$~days \\
Noise    & $\sigma_i=1\,\mu$s, $A_{{\rm RN},i}=0$ \\
Signal   & isotropic, $\alpha=-7/3$, $A=3\times10^{-15}$ \\
Analysis & $n_{\max}=2$ (residuals), $N_f=60$, $w_i=1/N_p$, $L_{\max}=11$ \\
\hline\hline
\end{tabular}
\caption{Fiducial configuration of the forecasts, based on the IPTA-like set-up of Table~II of~\cite{QuelquejayLeclere:2026zombie}, representative of the forthcoming third IPTA data release~\cite{InternationalPulsarTimingArray:2023mzf}. The analysis uses the 30 lowest frequencies, $f_{\max}=30/T\simeq95$~nHz. For this array the errors do not depend on this choice (they change by less than $10^{-6}$ with 45 frequencies), since the higher frequencies are dominated by the noise of the pulsars; for noiseless pulsars every frequency adds information, and their errors decrease as $N_f^{-1/2}$.}
\label{tab:fiducial}
\end{table}

\subsection{A real array: EPTA DR2new}\label{SecEPTA}

The IPTA-like array is idealised. A real array has fewer pulsars, unevenly distributed on the sky and with different noises, which the stochastic approach does not describe. We take the 25 pulsars of EPTA DR2new, the part of the second EPTA data release recorded with the new-generation backends~\cite{EPTA_DR2_I,EPTA_DR2_II}, with their true positions and noises (App.~\ref{AppEPTA}), a common observation time $T=10$~yr and the background of Table~\ref{tab:fiducial} [Fig.~\ref{FigFiltered}, orange]. Its pulsars are concentrated towards the inner Galaxy.

The catalogue and stochastic approaches still agree within $25\%$, but the errors are 4 to 7 times larger than for the IPTA-like array, since there are fewer pulsars and they are noisier. The power of the background, the monopole, is measured with a relative error of $33\%$, i.e.\ at about $3\sigma$, if the noise of each pulsar is known. With a free red noise per pulsar, which removes the information of the auto-correlations, the error is two to three times larger. Since the coverage of the sky is uneven, the errors of the catalogue approach also depend on $M$, i.e.\ on the orientation of the pattern relative to the pulsars. With only 25 pulsars, unevenly distributed, the dipole is poorly measured. The error on its amplitude is between $0.49$ and $0.84$ of the monopole, depending on its direction relative to the pulsars, so that the power of the background would have to change by order one across the sky for a dipole to be seen. In terms of the angular power spectrum, the $1\sigma$ error on $C^{\AmpGW}_1/C^{\AmpGW}_0$ is about $0.3$, Eq.~\eqref{VarClNell}, of the order of the $95\%$ upper limit set by NANOGrav on all the anisotropies, $C_{L>0}/C_0<20\%$~\cite{NANOGrav:2023tcn}.\footnote{As we will show, the expected anisotropies are far below this limit. The shot noise of the binaries is about $1\%$ of the monopole at $L=1$, and the clustering and the kinematic dipole are much smaller (Table~\ref{TabSKA}).}

With 25 pulsars the choice of $L_{\max}$ matters more than for the IPTA-like array. Between $L_{\max}=2$ and 8 the errors on the monopole and on the dipole increase by $15\%$, and that on the quadrupole by a factor 2, and that on the octupole by a factor 5 between $L_{\max}=3$ and 8. Twenty-five pulsars resolve only the multipoles with $(L+1)^2\lesssim N_p$, i.e.\ $L\le4$, and the higher multipoles, when fitted, are partly degenerate with the lower ones. The same limitation explains why the current bounds on the multipoles $L\ge3$ are driven by the prior~\cite{Depta:2024ykq}.

\section{Detectability of the expected anisotropies}\label{ToDet}

The anisotropies of the background carry information on its sources. A background produced by supermassive black hole binaries has a shot noise, due to the finite number of sources, and a clustering, since the binaries trace the large-scale structure~\cite{Sato-Polito:2023spo,Allen:2024mtn,Cusin:2025xle}. A cosmological background is instead produced by a much larger number of incoherent sources, and its intrinsic anisotropies have a relative amplitude of about $10^{-5}$~\cite{Bartolo:2019oiq,Geller:2018mwu}, i.e.\ $C^{\AmpGW}_L/C^{\AmpGW}_0\sim10^{-10}$. Both have in addition a kinematic dipole, due to our motion.

\begin{figure*}
\centering
\includegraphics[width=\textwidth]{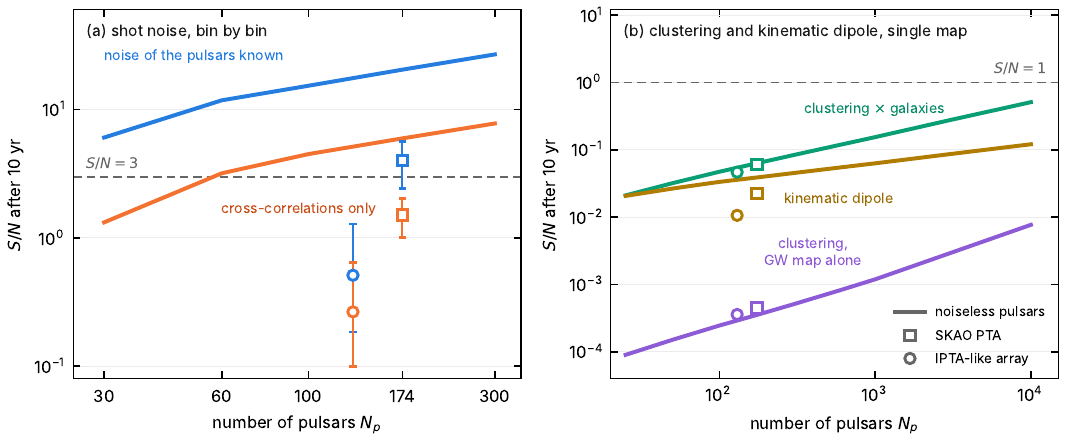}
\caption{Signal-to-noise ratio of the anisotropies of the unresolved background after ten years, as a function of the number of pulsars. Lines: noiseless pulsars; squares: SKAO PTA; circles: IPTA-like array. Medians of 200 skies of the population of~\cite{Barausse:2023yrx}. (a) Shot noise, analysed bin by bin (Sec.~\ref{SecShotToDet} and~\cite{CusinPitrou:shotnoise}). Blue: with the auto-correlations of the pulsars, which requires their noise to be known; orange: from their cross-correlations only. The bars show the 16--84\% range of the skies, since the shot noise itself changes from sky to sky. (b) Clustering, in cross-correlation with a galaxy survey (green) and from the GW map alone (purple), and kinematic dipole, searched with a template (gold), all from the map which combines all the frequency bins (Sec.~\ref{SecShotToDet}). The clustering and the kinematic dipole change little from sky to sky, by less than 20\%, and no bars are drawn. The noise of the map is that of the stochastic approach, which for noiseless pulsars overestimates the errors on $L\ge2$ by 25 to 45\% (Sec.~\ref{SecStochVsCat}), so that the clustering lines are slightly too low. Dashed: $S/N=3$ in (a), $S/N=1$ in (b).}
\label{FigDetect}
\end{figure*}

In this section we ask which of these anisotropies can be detected by current arrays and by those of the SKA era. We first describe the arrays, the population of binaries, and the background that is left once each array has subtracted the binaries that it resolves individually (Sec.~\ref{SecArrPop}). We then compare each anisotropy with the noise of the map reconstructed by each array: the shot noise (Sec.~\ref{SecShotToDet} and~\cite{CusinPitrou:shotnoise}), the clustering, also in cross-correlation with a galaxy survey (Sec.~\ref{SecClust}), and the kinematic dipole (Sec.~\ref{SecKin}). Figure~\ref{FigDetect} collects the signal-to-noise ratios. Throughout, the spectra are in units of the monopole, $C^{\AmpGW}_L/C^{\AmpGW}_0$ with $C^{\AmpGW}_0=4\pi$; in these units the noise of the map is $\sigma_L^2/4\pi$, with $\sigma_L^2$ the variance~\eqref{VarA} of the multipoles.

  \subsection{Arrays and populations}\label{SecArrPop}

We consider four kinds of arrays (Table~\ref{TabSKA}). The first two are those of Sec.~\ref{SecDetection}, EPTA DR2new and the IPTA-like array. The third is the SKAO PTA, 174 pulsars observed every two weeks~\cite{SKAOPulsarScienceWorkingGroup:2025oyu}, for which we assume a white noise of $30$~ns for all pulsars. This is optimistic, since the strategy of~\cite{SKAOPulsarScienceWorkingGroup:2025oyu} is designed to reach $1\,\mu$s per pulsar and epoch, and tens of ns only for the brightest pulsars. The last are arrays of noiseless pulsars, ${\cal N}=0$, which give the smallest noise of the map for a given number of pulsars. They stand for the limit in which the noise of each pulsar is below the background at all the frequencies used, i.e.\ below 2~ns per epoch with a cadence of 14~d for the population below, so that the errors are set only by the randomness of the GW field and by the pulsar term. We take $N_p=174$, i.e.\ the SKAO PTA without noise, and $N_p=10^3$, the number of millisecond pulsars that SKA could detect~\cite{SKAPulsarScienceWorkingGroup:2025xmp}. In all cases $T=10$~yr and we consider the stochastic approach, averaging over pulsar positions (which we assume to be random).

For the binaries we use the semi-analytic model of galaxy and black hole evolution of Barausse et al.~\cite{BarausseCatalogue,Barausse:2023yrx}, in the version whose public catalogue\footnote{Model HS-nod-SN-high-accr, \url{https://people.sissa.it/~barausse/catalogs/models_LISA_after_PTAs/}.} reproduces the measured amplitude. From it we compute $h_c=1.9\times10^{-15}$ at $f=1\,{\rm yr}^{-1}$. This catalogue is not a list of the binaries of our sky. Each of its rows is a merger, with its redshift, the masses of the two black holes and a weight from which the merger rate follows~\cite{BarausseCatalogue,CusinPitrou:shotnoise}. If each merger is preceded by a circular inspiral driven by the emission of GWs, the mean number of binaries of each row in a frequency bin of width $1/T$ is this rate times the time that a binary spends in the bin~\cite{Sesana:2008mz}, which scales as $\mathcal M^{-5/3}f^{-11/3}$ for a chirp mass $\mathcal M$.\footnote{The noise of the map depends on the power of the background relative to the noise of the pulsars. We therefore compute it with the spectrum of this population, which has about 2.5 times less power than the power law of Table~\ref{tab:fiducial}, so that the errors of this section differ from those of Secs.~\ref{SecPerfect}--\ref{SecDetection}.}

Our sky is one realisation of this mean population. We draw 200 skies, as in~\cite{CusinPitrou:shotnoise}. In each sky and each bin, the number of binaries of each row is a Poisson variable with this mean. Each binary receives a frequency within the bin, distributed as the time spent at each frequency, and an inclination $\iota$ of its orbit, with $\cos\iota$ uniform. The inclination multiplies the energy density of the binary by $\frac54(\alpha_+^2+\alpha_\times^2)$, with $\alpha_+=(1+\cos^2\iota)/2$ and $\alpha_\times=\cos\iota$ (App.~\ref{AppPol}), a factor whose mean over the inclinations is one, and which is $2.5$ for a binary seen face-on and $1/3.2$ for one seen edge-on.\footnote{The positions of the binaries are not drawn, because the shot noise averaged over the positions, Eq.~\eqref{DefNeff}, needs only their energy densities, and the clustering is computed separately (Sec.~\ref{SecClust}).} The shot noise is made by the few brightest binaries of each bin, whose number is small and changes from sky to sky~\cite{Roebber:2016cv,Becsy:2022pkn,Lin:2026var}, and we quote the median and the 16--84\% range over the 200 skies. 

A sky of binaries contains a few sources bright enough to be detected individually, with a matched filter~\cite{Zaldarriaga:2026aniso,Goncharov:2026joint}. We define the background of an array as what is left once the binaries that it resolves, with a signal-to-noise ratio above 5, are subtracted one by one, starting from the brightest~\cite{Truant:2024ecc,CusinPitrou:shotnoise}. In the search for each binary, the other binaries of its bin are a noise, which all the pulsars record with the same HD correlation as the signal, and which we include. In a typical sky the IPTA-like array resolves no binary, the SKAO PTA about three, and 174 noiseless pulsars 27 (Table~\ref{TabSKA}). All the forecasts below refer to the remaining, unresolved background.

\begin{table*}
\centering
\begin{tabular}{lcccccc}
\hline\hline
Array & $N_p$ & $\sigma_i$ & $\Delta\eta$ & resolved binaries & $N^{\rm sh}_1/C^{\AmpGW}_0$ & clustering $\times$ galaxies, $S/N$\\
\hline
EPTA DR2new, Table~\ref{TabEPTA} & 25 & wRMS & $T/N_{\rm TOA}$ & $0$ & $1.1^{+3.3}_{-0.6}\,\%$ & $0.009$\\
IPTA-like, Table~\ref{tab:fiducial} & 130 & $1\,\mu$s & 5 d & $0^{+1}_{-0}$ & $1.1^{+1.4}_{-0.7}\,\%$ & $0.05$\\
SKAO PTA~\cite{SKAOPulsarScienceWorkingGroup:2025oyu} & 174 & $30$~ns & 14 d & $3^{+1}_{-2}$ & $0.66^{+0.27}_{-0.22}\,\%$ & $0.06$\\
Noiseless pulsars & 174 & 0 & -- & $27^{+5}_{-5}$ & $0.30\,\%$ & $0.06$\\
Noiseless pulsars & $10^3$ & 0 & -- & $99^{+11}_{-11}$ & $0.13\,\%$ & $0.15$\\
\hline\hline
\end{tabular}
\caption{Arrays of Sec.~\ref{ToDet}, number of binaries that each resolves, shot noise at $L=1$, in per cent of the monopole, of the map that each array reconstructs by combining all its frequency bins (Sec.~\ref{SecShotToDet}), and signal-to-noise ratio of the clustering of its unresolved background in cross-correlation with a galaxy survey (Sec.~\ref{SecClust}). Median and 16--84\% range of 200 skies of the population of~\cite{Barausse:2023yrx}. %
 $T=10$~yr and $L_{\max}=\lfloor\sqrt{N_p}\rfloor$ in all cases.}
\label{TabSKA}
\end{table*}

\subsection{Shot noise}\label{SecShotToDet}

Each frequency bin contains different binaries, and has its own shot noise, $N^{\rm sh}(f_p)/C^{\AmpGW}_0=1/N_{\rm eff}(f_p)$ in units of the monopole, Eq.~\eqref{DefNeff}, with the sum over the unresolved binaries of the bin. It is dominated by the brightest of them~\cite{Sato-Polito:2023spo,Allen:2024mtn,Gardiner:2024beyond,Lin:2026shot}, is the same for all $L\ge1$, and grows with frequency, since the bins at high frequency contain fewer binaries. Above all, it is a different random pattern in each bin, while the clustering and the kinematic dipole are the same pattern at all frequencies. A cosmological background has no shot noise, so that its detection would establish that at least part of the background is astrophysical.

This decides how the shot noise must be measured. The forecasts of Secs.~\ref{SecCatalogue}--\ref{SecDetection} combine all the bins into a single map, $\hat{\AmpGW}_{LM}=\sum_pW_L(f_p)\,\hat{\AmpGW}_{LM}(f_p)$, with the inverse-variance weights $W_L(f_p)=\sigma_L^2/\sigma_L^2(f_p)$, where $\sigma_L^{-2}(f_p)$ is the contribution of bin $p$ to the Fisher matrix~\eqref{FisherAself}, so that $\sum_pW_L(f_p)=1$. This is the combination of the frequencies in one likelihood of Sec.~\ref{SecTools}, written explicitly. In the stochastic approach, where the bins are independent and the multipoles decouple, the best estimate of a multipole common to all the bins is the inverse-variance mean of the estimates of the bins, and its variance is the Fisher error $\sigma_L^2$. This average keeps a pattern common to all the bins, but it averages down the independent patterns of the shot noise, as it does for the noise of the map. Their variances add with the squares of the weights,
\be\label{NshMap}
N^{\rm sh}_L=\sum_pW_L^2(f_p)\,N^{\rm sh}(f_p)\,,\qquad \sigma_L^2=\sum_pW_L^2(f_p)\,\sigma_L^2(f_p)\,,
\ee
so that for $K$ bins of equal weight both are divided by $K$. Their ratio does not improve: the shot noise is measured in the single map only as well as in one bin, i.e.\ $\sqrt K$ times worse than by analysing the bins one by one and combining them. In the single map, the shot noise~\eqref{NshMap}, given at $L=1$ in Table~\ref{TabSKA}, matters mainly as a noise in the searches for the clustering and for the kinematic dipole (Secs.~\ref{SecClust} and~\ref{SecKin}).

Each bin is therefore analysed separately~\cite{CusinPitrou:shotnoise}, as in the per-frequency searches for anisotropies of~\cite{Gersbach:2026pfos}, and the bins are then combined. In one bin the noise of the map is comparable to the shot noise for the dipole and larger for $L\ge2$, so that the angular power spectrum of the map would detect the shot noise only if this noise bias were subtracted very precisely, i.e.\ if the noise of every pulsar were known. The bias is avoided as for the cross-spectra of CMB maps made by different detectors~\cite{Polenta:2005unbiased,Tristram:2005xspect}. In each bin, the cosine and the sine components of the data of a pulsar are two independent realisations of the same sky, each giving a map with its own noise. Their cross-spectrum has no noise bias, and its mean is the spectrum of the sky of the bin, i.e.\ the clustering plus the shot noise.

Figure~\ref{FigDetect}(a) shows the result, taken from~\cite{CusinPitrou:shotnoise}, in preparation; we reproduce it here so that this review gives a complete picture of the anisotropies within reach of pulsar timing arrays. The SKAO PTA would detect the shot noise of its unresolved background at about four standard deviations after ten years if the noise of its pulsars is known, and at about 1.5 from their cross-correlations alone, while present arrays are far from a detection (0.5 for the IPTA-like array). The significance changes from one sky to another and from one population to another, since the shot noise left after the subtraction is made by the few binaries just below the resolution threshold. It grows most quickly by observing longer and by modelling the noise of the pulsars. More pulsars help less, since they also resolve more binaries and leave a smaller shot noise. Even noiseless pulsars cannot resolve the whole background one binary at a time, since in the search for each binary the other binaries of its bin are a noise (Sec.~\ref{SecArrPop}): 174 noiseless pulsars leave half of the energy density unresolved, and $10^4$ pulsars a quarter. These dependences are quantified in~\cite{CusinPitrou:shotnoise}.

\subsection{Clustering}\label{SecClust}

The binaries are hosted by galaxies, which trace the large-scale structure. The energy density of the background therefore follows the distribution of matter, and has a clustering anisotropy, the same pattern in all frequency bins. We ask whether the arrays of Sec.~\ref{SecArrPop} can detect it, either in the angular power spectrum of the GW map or in its cross-correlation with a galaxy survey~\cite{Semenzato:2024mtn,Cusin:2025xle,Yang:2023eqi,EuclidCollaboration:2025yang}.

We compute the clustering with CLASS, as in~\cite{Cusin:2025xle} and with the formalism of~\cite{Cusin:2017fwz,Cusin:2017mjm,Cusin:2018rsq,Cusin:2019jpv,Pitrou:2019rjz,Alonso:2020mva}, from the redshift distribution of the unresolved binaries, which we assume to trace the galaxies, with a bias $b=1.5\sqrt{1+z}$ with respect to the matter. Only the unresolved binaries matter, and this lowers the clustering. On large angular scales the clustering is dominated by the nearest binaries, because the structures close to us subtend large angles, and these binaries are also the brightest. The mean population contains a few very bright and nearby binaries, which carry much of its power. In a given sky they are either absent, since they are rare, or bright enough to be resolved and subtracted. The unresolved background is therefore made of more distant binaries, and its clustering at $L=1$ is 3.5 times smaller than that of the whole population, before any subtraction, for the IPTA-like array, which resolves almost no binary, and 14 times smaller for the SKAO PTA. It is also hundreds to thousands of times smaller than the shot noise of the same map (Table~\ref{TabSKA}).

The spectra of the sky, for the GW energy density [$\Omega$, Eq.~\eqref{AngularSp}], for the number counts of the galaxies ($\Delta$) and for their cross-correlation, are
\begin{subequations}\label{eq:Ctot}
\begin{align}
C_L^{\Omega} &= C_L^{\Omega,{\rm cl}} + \mathcal{N}_L^{\Omega,{\rm sh}}\,, \label{eq:Ctot_Omega}\\
C_L^{\Delta} &= C_L^{\Delta,{\rm cl}} + \mathcal{N}_L^{\Delta,{\rm sh}}\,, \label{eq:Ctot_Delta}\\
C_L^{\Omega\Delta} &= C_L^{\Omega\Delta,{\rm cl}} + \mathcal{N}_L^{\Omega\Delta,{\rm sh}}\,. \label{eq:Ctot_cross}
\end{align}
\end{subequations}
Each is the sum of the clustering (cl), due to the large-scale structure that the binaries and the galaxies trace, and of a shot noise (sh). $\mathcal{N}_L^{\Omega,{\rm sh}}$ is that of the unresolved binaries in the single map, Eq.~\eqref{NshMap}; $\mathcal{N}_L^{\Delta,{\rm sh}}$ is that of the galaxies, inversely proportional to their number per steradian; and $\mathcal{N}_L^{\Omega\Delta,{\rm sh}}$ is that of the cross-spectrum, which does not vanish because the binaries are hosted by the galaxies of the survey. At $L=1$ the kinematic dipole adds to $C^\Omega_1$. In units of the monopole, the clustering and the shot noise of the GW map are $C^{\AmpGW}_L/C^{\AmpGW}_0$ and $N^{\rm sh}_L/C^{\AmpGW}_0$. As in~\cite{Cusin:2025xle}, we assume an ideal galaxy survey, which covers the full sky and all the redshifts of the binaries, with galaxies weighted in redshift so as to maximise the signal-to-noise ratio of the cross-correlation.

The reconstructed map adds to the sky its noise, $\mathcal{N}_L^{\Omega_{\rm GW}}$ of Eq.~\eqref{NellOmega}, i.e.\ $\sigma_L^2/4\pi$ in units of the monopole. This noise is uncorrelated with the sky and with the galaxies, so that it enters only the variances of the estimated spectra. For Gaussian maps, the variance of the auto-spectrum of the GW map is $2(C^\Omega_L+\mathcal{N}^{\Omega_{\rm GW}}_L)^2/(2L+1)$, Eq.~\eqref{VarClTot}, and that of the cross-spectrum is $[(C^{\Omega\Delta}_L)^2+(C^\Omega_L+\mathcal{N}^{\Omega_{\rm GW}}_L)\,C^\Delta_L]/(2L+1)$. We multiply the clustering by an amplitude, of fiducial value one, and take as signal-to-noise ratio, in numbers of standard deviations, the inverse of the error on this amplitude (App.~C of~\cite{Cusin:2025xle}). From the auto-spectrum of the GW map alone and from the cross-spectrum alone this gives
\begin{align}
\left(\frac{S}{N}\right)^2_{\Omega} &= \sum_{L=1}^{L_{\max}}\frac{2L+1}{2}\left(\frac{C_L^{\Omega,{\rm cl}}}{C_L^{\Omega}+\mathcal{N}^{\Omega_{\rm GW}}_L}\right)^2 , \label{eq:SN_auto_2}\\
\left(\frac{S}{N}\right)^2_{\Omega\Delta} &= \sum_{L=1}^{L_{\max}}\frac{(2L+1)\big(C_L^{\Omega\Delta,{\rm cl}}\big)^2}{\big(C_L^{\Omega\Delta}\big)^2+\big(C_L^{\Omega}+\mathcal{N}^{\Omega_{\rm GW}}_L\big)\,C_L^{\Delta}}\,, \label{eq:SN_cross_2}
\end{align}
which do not depend on the normalisation of the spectra.\footnote{\label{fnCusin2025}These equations correct a small error of Ref.~\cite{Cusin:2025xle}. In its Eqs.~(32)--(33) the noise of the map entered through the standard deviation of the estimated spectrum, Eq.~\eqref{VarClNell}, in place of the noise spectrum of the map, Eq.~\eqref{NellOmega}, and it also entered the cross-spectrum, Eq.~\eqref{eq:Ctot_cross}. The results for an infinite number of frequencies are unchanged; for $N_f=10$ the signal-to-noise ratio of the cross-correlation is lower, and stays below one up to $L_{\max}=40$.}

The clustering is out of reach (Table~\ref{TabSKA} and Fig.~\ref{FigDetect}(b)). In cross-correlation with a galaxy survey its signal-to-noise ratio is $0.06$ for the SKAO PTA; with the GW map alone it is about two orders of magnitude smaller. The limit is the noise of the map. Removing the shot noise would raise the signal-to-noise ratio of the SKAO PTA only to $0.07$. Removing the noise of its pulsars would hardly change it: the errors $\sigma_L$ would be divided by more than two, but 174 noiseless pulsars measure the background up to higher frequencies, where they resolve the nearby binaries, about 27 instead of three, so that the clustering of what is left is about five times weaker. More pulsars help slowly. The signal-to-noise ratio is $0.3$ for $10^4$ pulsars with the noise of the SKAO PTA, ten times the number of millisecond pulsars that SKA could detect, and $0.5$ if they are noiseless. These values are lower than in~\cite{Cusin:2025xle} because of the noise of the map, which we compute from the number, the noise and the cadence of the pulsars of each array (Sec.~\ref{SecStochastic}), while~\cite{Cusin:2025xle} described it by an effective number of frequencies, the same for all multipoles (Table~\ref{TabLit}).

This conclusion does not depend much on the population. When the shot noise of the galaxy survey is small, as here, and since $(C_L^{\Omega\Delta})^2\ll C_L^{\Omega}C_L^{\Delta}$, Eq.~\eqref{eq:SN_cross_2} reduces to $(S/N)^2_{\Omega\Delta}\simeq\sum_L(2L+1)\,r_L^2\,C_L^{\Omega,{\rm cl}}/(C_L^{\Omega}+\mathcal{N}^{\Omega_{\rm GW}}_L)$, with $r_L=C_L^{\Omega\Delta,{\rm cl}}/(C_L^{\Omega,{\rm cl}}C_L^{\Delta,{\rm cl}})^{1/2}\le1$ the correlation coefficient of the clustering of the GW energy density and of the galaxies. The signal-to-noise ratio thus grows only as the square root of the ratio of the clustering to the noise of the map. A signal-to-noise ratio of one for the SKAO PTA would require this ratio to be about 270 times larger, and a $3\sigma$ detection about 2400 times larger. A population other than that of~\cite{Barausse:2023yrx} would change the redshift distribution of the unresolved binaries and their bias by factors of order one: a bias twice as large, for instance, multiplies the clustering by four. The conclusion that the clustering is out of reach is therefore robust. The detectability of the shot noise depends more on the population, since the shot noise left after the subtraction is made by the few binaries just below the resolution threshold~\cite{CusinPitrou:shotnoise}.

\subsection{Kinematic dipole}\label{SecKin}

Our motion with respect to the frame in which the background is isotropic, presumably that of the CMB, with velocity $\beta_v=v/c\simeq1.23\times10^{-3}$~\cite{Kogut:1993ag,Aghanim:2013suk},\footnote{We assume that the background is isotropic in the rest frame of the CMB. Whether matter shares this frame is debated, since the dipole in the number counts of distant quasars points in the direction of the CMB dipole, but its amplitude is about twice as large~\cite{Secrest:2021quasars} as expected from our velocity~\cite{Ellis:1984radio}. Gravitational waves could settle this question independently of electromagnetic catalogues, since the dipoles in the number counts, the luminosity distances and the chirp masses of the binaries observed by the next generation of ground-based detectors would measure our velocity~\cite{Mastrogiovanni:2022dipole,Grimm:2023dipole}. A larger velocity would increase the kinematic dipole of the PTA background in proportion.} induces a kinematic dipole, through the aberration and the Doppler shift of the gravitons~\cite{Cusin:2022cbb,Tasinato:2023zcg}. This dipole is present for any background, and its direction and amplitude are known. In a frame whose polar axis points along our velocity it has only the component $M=0$, $|\AmpGW_{10}|=\sqrt{4\pi/3}\,\beta_v(4-n_\Omega)\simeq8\times10^{-3}$, i.e.\ $0.24\%$ of the monopole, for the spectral index $n_\Omega=2/3$ of the energy density (Sec.~\ref{SecGHD}). It can therefore be searched for with a template: one fits a single amplitude along the known direction, and the signal-to-noise ratio is the expected amplitude divided by its $1\sigma$ error. The random dipoles of the sky, due to the shot noise and to the clustering, add their variances to that of the map along this direction, so that
\be\label{SNkin}
\left(\frac{S}{N}\right)_{\rm kin}=\frac{|\AmpGW_{10}|}{\big(\sigma_1^2+N^{\rm sh}_1+C^{\AmpGW}_1\big)^{1/2}}\,,
\ee
with $\sigma_1^2$ the error of the map, Eq.~\eqref{VarA}, $N^{\rm sh}_1$ its shot noise, Eq.~\eqref{NshMap}, computed in each sky from the energy densities of the unresolved binaries, and $C^{\AmpGW}_1$ the clustering (Sec.~\ref{SecClust}).

For a background whose intrinsic anisotropies are negligible, such as a cosmological one ($C^{\AmpGW}_L/C^{\AmpGW}_0\sim10^{-10}$, against $2\times10^{-6}$ for the kinematic dipole), the error is set by the noise of the map alone. With the amplitude of the population of Sec.~\ref{SecArrPop}, the signal-to-noise ratio is then $0.01$ for the IPTA-like array, $0.03$ for the SKAO PTA, and $0.09$ and $0.2$ for 174 and $10^3$ noiseless pulsars. These values rely on the auto-correlations with known noise: with a free red noise per pulsar, the error on the dipole of the IPTA-like array is about twice as large (Sec.~\ref{SecIPTA}). For a background of binaries the situation is worse. The shot noise of the unresolved background adds a dipole of random direction, much larger than the kinematic one ($N^{\rm sh}_1/C^{\AmpGW}_0$ of Table~\ref{TabSKA}, against $C^{\AmpGW}_1/C^{\AmpGW}_0\simeq2\times10^{-6}$), which is a further noise for the template. The signal-to-noise ratio is then $0.02$ for the SKAO PTA and $0.06$ for $10^3$ noiseless pulsars, and it stays below $0.2$ for $10^4$ [Fig.~\ref{FigDetect}(b)].

The kinematic dipole is therefore a target only for backgrounds with small intrinsic anisotropies, such as cosmological ones. It is larger where the energy density decreases with frequency, as on the high-frequency side of a peaked spectrum, and it then changes with frequency, a further signature~\cite{Tasinato:2023zcg,Cruz:2024svc}. Even a dipole $2.4$ times larger than for the binaries, as for $\bar\Omega_{\rm GW}\propto f^{-4}$, would require about $4\times10^4$ noiseless pulsars to be detected at $3\sigma$. This is more pessimistic than~\cite{Cruz:2024svc}, who find that 4000 pulsars timed at 100~ns would detect the kinematic dipole at $2\sigma$ after 20~yr. Their forecast uses the weak-signal approximation, in which the covariance of the cross-correlations contains only the noise of the pulsars. It thus neglects the variance of the GW signal itself and the correlations that it induces between different pairs, which are not small when the background is comparable to the noise of the pulsars, as at the lowest frequencies of their array, and which set the errors for noiseless pulsars~\cite{Konstandin:2026frequentist}. It is in line with~\cite{Cruz:2026ska}, who find that even joint analyses of the SKAO PTA and of Gaia-like astrometry would not detect the kinematic dipole.

\section{Discussion and conclusions}\label{SecConclusions}

\begin{table*}
\centering\footnotesize\renewcommand{\arraystretch}{1.25}
\begin{tabularx}{\textwidth}{@{}>{\raggedright\arraybackslash}p{3.3cm}>{\raggedright\arraybackslash}X>{\raggedright\arraybackslash}X>{\raggedright\arraybackslash}p{2.9cm}@{}}
\hline\hline
 & Previous work & This work & Comparison\\
\hline
Cosmic variance of the HD curve & \cite{Allen:2022dzg,Allen:2022ksj} & Eq.~\eqref{VarAllen}, with $\calh^4/h^4\to1/N_f$ & same result\\
Effect of the anisotropies on the HD curve & of relative size $C_L/C_0$~\cite{Grimm:2024lfj,Grimm:2024hgi,Agarwal:2024hlj}; nearly uncorrelated with HD~\cite{Depta:2024ykq} & $C^{\AmpGW}_1/C^{\AmpGW}_0\simeq5\times10^{-5}$ for the clustering; leakage below $10\%$ of the error & same result\\
Upper limit on the anisotropies & $C_{L>0}/C_0<0.2$ (95\%), NANOGrav 15~yr~\cite{NANOGrav:2023tcn}, set by the prior~\cite{Zaldarriaga:2026aniso} & $1\sigma$ error $0.3$ on $C^{\AmpGW}_1/C^{\AmpGW}_0$, EPTA DR2new & same order\\
Shot noise of all the binaries & $C_{L\ge1}/C_0=0.005$--$0.2$ at low frequency~\cite{Gardiner:2024beyond,Sato-Polito:2023spo}, above the clustering~\cite{Allen:2024mtn,Cusin:2025xle} & $1/N_{\rm eff}=0.02$ to $0.35$ from 3 to 95~nHz~\cite{CusinPitrou:shotnoise} & same result\\
Detection of the shot noise & probability $2$--$28\%$, NANOGrav 15~yr and IPTA DR3~\cite{Lemke:2024detect} & $S/N=0.5$, IPTA-like & same conclusion\\
Clustering $\times$ galaxies & $S/N>1$ for $N_f\to\infty$, with the noise of the map described by an effective number of frequencies $N_f$~\cite{Cusin:2025xle} & $0.06$ (SKAO PTA), below one even for $10^4$ noiseless pulsars & same result for a noiseless map, i.e.\ infinitely many noiseless pulsars ($N_f\to\infty$)\\
Kinematic dipole & $2\sigma$ with 4000 pulsars at 100~ns, 20~yr~\cite{Cruz:2024svc}; out of reach with Gaia~\cite{Cruz:2026ska} & $3\sigma$ needs $2\times10^5$ noiseless pulsars ($4\times10^4$ for $\bar\Omega_{\rm GW}\propto f^{-4}$) & differs by the weak-signal approximation\\
\hline\hline
\end{tabularx}
\caption{Comparison with previous work. The $C_L$ of the papers cited are our $C^{\AmpGW}_L$.}
\label{TabLit}
\end{table*}

This review describes the PTA correlations for an anisotropic background in a single framework, in terms of the multipoles $\AmpGW_{LM}$ of the angular distribution of the gravitons. Results that were scattered in the literature, such as the generalised HD function, the cosmic variance of the HD curve, the Fisher forecasts of the anisotropies and the effect of the pulsar term on the correlations, are derived here with the same notation and the same statistical tools, so that they can be compared directly and their assumptions are explicit. The same framework gives new results, which answer the two questions raised in the Introduction: whether the anisotropies affect the measurement of the HD curve, and how well the anisotropies themselves can be measured, i.e.\ which of those expected for the PTA background are within reach of current and future arrays. Our main findings are the following.

First, the anisotropies do not affect the test of the HD correlation. They change the correlation of each pair, Eq.~\eqref{GHDexp}, but the correlation averaged over the orientations of the pairs keeps the HD shape for any sky, Eq.~\eqref{MavBeta}. A real array averages over a finite number of pairs, and part of the anisotropies leaks into the measured curve. We have computed this leakage, which vanishes on average over the positions of the pulsars, and for the expected anisotropies it is below $10\%$ of the error on the curve (Sec.~\ref{SecVarHD}). The anisotropies are measured instead through the multipoles $\AmpGW_{LM}$, which combine all pairs.

Second, we have forecast the errors on these multipoles. The Fisher matrix of the timing data of a given array, the catalogue approach, gives the Cram\'er--Rao bound. The stochastic approach introduced here, in which the covariance is averaged over the positions of the pulsars, reproduces it within $20\%$ up to $L=10$ for an IPTA-like array, and gives the scaling of the errors with the number of pulsars, their noise and the observation time. For this array the power of the background, i.e.\ the monopole of the angular distribution of the gravitons, is measured with a relative error of $9\%$, while the errors on the other multipoles grow with $L$ and exceed the monopole itself for $L\ge9$. The multipoles $L\le2$ rely on the auto-correlations, hence on a good knowledge of the noise of each pulsar. With a free red noise per pulsar, the error on the monopole grows to $22\%$. We have also shown that even noiseless pulsars measure the multipoles $L\ge3$ much less precisely than the monopole, since for them the pulsar term acts as a noise (Sec.~\ref{SecPerfect}).

Third, for a background of supermassive black hole binaries, the anisotropies which trace the large-scale structure and our motion are out of reach. We considered what is left once each array has subtracted the binaries that it resolves, with the method of~\cite{CusinPitrou:shotnoise} (Sec.~\ref{SecArrPop}), for a population which reproduces the measured amplitude. The clustering of this unresolved background has a signal-to-noise ratio of $0.06$ for the SKAO PTA in cross-correlation with a galaxy survey, and stays below one even for $10^4$ pulsars. The limit is the noise of the map. Better timing helps little, since a more precise array also resolves the nearby binaries which dominate the clustering on large scales. A different population would not change this conclusion. The kinematic dipole, known in direction and amplitude, is smaller than the dipole due to the shot noise, with a signal-to-noise ratio of $0.02$ for the SKAO PTA, and is a target only for backgrounds with small intrinsic anisotropies, for which a $3\sigma$ detection would require about $4\times10^4$ noiseless pulsars, even where a peaked spectrum enhances it.

Fourth, the anisotropy within reach is the shot noise, i.e.\ the discreteness of the sources. The shot noise of the unresolved background tests whether the bulk of the signal is made of binaries, since a cosmological background has none. Since it differs from one frequency bin to the next, it must be measured in each bin separately, with an estimator that needs no model of the noise of the maps (Sec.~\ref{SecShotToDet} and~\cite{CusinPitrou:shotnoise}). For the population above, the SKAO PTA resolves about three binaries in ten years, and would detect the shot noise of the rest at about four standard deviations if the noise of its pulsars is known, and at about 1.5 from their cross-correlations alone. The significance depends on the sky and on the population, since this shot noise is made by the few binaries just below the resolution threshold. Observing longer and modelling the noise of the pulsars help most. More pulsars help less, since they also resolve more binaries. Even with noiseless pulsars, part of the background is irreducible, half of its energy density for 174 pulsars and a quarter for $10^4$: it cannot be resolved one binary at a time, since the other binaries of a bin are a noise for the search for each of them.

Our results agree with previous work wherever the assumptions coincide (Table~\ref{TabLit}). Our catalogue approach is the full-covariance Fisher forecast of~\cite{babak2024forecasting,Depta:2024ykq}, which extends the weak-signal forecasts of~\cite{Ali-Haimoud:2020ozu,Ali-Haimoud:2020iyz} (see also~\cite{Hotinli:2019tpc} for harmonic-space estimators and~\cite{Taylor:2020bumpy,Sato-Polito:2023spo,Lemke:2024detect} for realistic skies). The differences come from two ingredients of our forecasts. The first is the noise of the reconstructed map, which we compute for each array from its pulsars. The second is the randomness of the GW field, which sets this noise even for noiseless pulsars, and which forecasts in the weak-signal approximation neglect. If it is neglected, an isotropic sky can appear anisotropic~\cite{Konstandin:2024fyo,Domcke:2025aniso}, and it limits the detectable anisotropies to $C_1/C_0\gtrsim10^{-2}$~\cite{Konstandin:2026frequentist}; searches which include it, frequency by frequency, are developed in~\cite{Gersbach:2026pfos}. With the description of the noise map of~\cite{Cusin:2025xle}, by an effective number of frequencies, we recover their results for the clustering in cross-correlation with galaxies; computed for real arrays, this noise keeps the signal-to-noise ratio below one.

Our errors also give detection thresholds. For an isotropic sky, Eq.~\eqref{VarClNell} gives the standard deviation $[2/(2L+1)]^{1/2}\sigma_L^2$ of the estimated spectrum, so that a multipole $L$ is detected at $3\sigma$ only if its spectrum exceeds $C^{\rm th}_L=3[2/(2L+1)]^{1/2}\sigma_L^2$. For the dipole of the IPTA-like array, $C^{\rm th}_1/C^{\AmpGW}_0\simeq0.06$ if the noise of each pulsar is known and $0.3$ with a free red noise per pulsar, i.e.\ from the cross-correlations only. With twice the observation time the first would be about three times lower (Fig.~\ref{FigScaling}). Thresholds for realistic NANOGrav data with 20~yr of observation are given in~\cite{Pol:2022sjn}.

To learn about the population of binaries, the shot noise should be analysed together with the searches for single sources. The resolved binaries probe the massive end of the population, the shot noise of each bin the binaries just below the resolution threshold, and the monopole all of them. Together they distinguish many faint binaries from a few bright ones~\cite{CusinPitrou:shotnoise,Goncharov:2026joint}. %

In short, a background of supermassive black hole binaries reveals its discreteness in two steps. The brightest binaries are found first, one by one, as continuous waves. What is left keeps a shot noise which is, among the anisotropies of the background, the first within reach, in the SKA era. The anisotropies of the PTA background are thus first a probe of its discreteness, i.e.\ of its astrophysical origin, rather than of the large-scale structure.\\

\noindent\textbf{Acknowledgements}
We thank Anna-Malin Lemke, Pierre Fleury and Martin Pijnenburg  for discussions and feedback. The work of GC is supported by CNRS and SNSF Ambizione grant  PZ00P2-193292.

\appendix

\makeatletter\phantomsection\addtocontents{toc}{\protect\contentsline{section}{Appendices}{}{\@currentHref}}\makeatother%
\makeatletter\addtocontents{toc}{\protect\let\protect\l@sectionsaved\protect\l@section\protect\let\protect\l@section\protect\l@subsection}\makeatother

\section{Rotations and spherical harmonics}\label{AppRotations}

This appendix gathers the relations on spherical harmonics and rotations  used in this article. We use the conventions of \cite{Challinor:2005jy} to define spherical harmonics and the Wigner rotation coefficients, which are defined by
\be
Y_{\ell m} = \langle {\gr{n}} | \ell m \rangle\,,\qquad
D^\ell_{m' m} = \langle \ell m' | R | \ell m \rangle
\ee
where an active rotation is parameterized with Euler angles as
\be\label{DefEulerAngles}
R(\phi,\theta,\gamma) = R_z(\phi) \cdot R_y (\theta) \cdot R_z (\gamma)\,.
\ee
The active rotation of spherical harmonics is defined by the inverse passive transformation of the direction since 
\be\label{Ylmrotation}
R[Y_{\ell m}](\gr{n}) \equiv \langle {\gr{n}}| R | \ell m \rangle=  Y_{\ell m}(R^{-1} \cdot \gr{n})=D^\ell_{Mm}(R) Y_{\ell M}(\gr{n})\,.
\ee
The Wigner coefficients are related to the small Wigner coefficients $d^\ell_{m m'}$, those of a rotation $R_y$, by
\be
D^\ell_{m m'}(\phi,\theta,\gamma) = {\rm e}^{-\ii m \phi} d^\ell_{m
  m'}(\theta) {\rm e}^{-\ii m' \gamma}\,.
\ee
In particular when $m=\pm2$ and $m'=\pm2$ and writing $\cos \theta = x$, the small Wigner coefficients are expressed  in terms of Jacobi polynomials as
\be\label{dlmmJacobi}
d^\ell_{m' m}(\theta)=\left(\frac{1+x}{2}\right)^\frac{|m+m'|}{2}\left(\frac{1-x}{2}\right)^\frac{|m-m'|}{2}P_{\ell-2}^{(|m-m'|,|m+m'|)}(x)\,,
\ee
which, by their orthogonality, satisfy in particular
\bea\label{JacobiMagic}
\frac{2}{2\ell+1} &=& \int_{-1}^1 \dd x \left(\frac{1+x}{2}\right)^{4} \left(P_{\ell-2}^{(0,4)}(x)\right)^2 \nonumber\\
&=&\int_{-1}^1 \dd x \left(\frac{1-x}{2}\right)^{4} \left(P_{\ell-2}^{(4,0)}(x)\right)^2 \,.
\eea

The Wigner coefficients are also related to the spin-weighted spherical harmonics through
\be\label{DlmmYslm}
D^\ell_{ms} (\phi,\theta,\gamma) =  {}_s Y_{\ell\,-m}(\theta,\phi)
(-1)^m \sqrt{\frac{4\pi}{2\ell+1}} {\rm e}^{-\ii s \gamma}\,.
\ee
The most useful properties are
\be\label{UsefulDproperty1}
D^\ell_{m' m}(R^{-1}) = D^{\ell \star}_{m m'}(R) = (-1)^{m-m'}D^{\ell}_{-m \,-m'}(R)\,,
\ee
\be\label{Dofoppositedirection}
D^\ell_{Mm}(\varphi+\pi,\pi-\theta,0) = (-1)^\ell D^\ell_{M\, -m}(\varphi,\theta,0)\,,
\ee
from which we deduce in particular
\be\label{ConjugateYlm}
{}_s Y^\star_{\ell m} = (-1)^{s+m} {}_{-s} Y_{\ell\,-m}\,.
\ee

The orthogonality property of Wigner coefficients is expressed as
\be\label{EqOrthogonalityDlmm}
\int \frac{\dd^3 R}{8 \pi^2} D^\ell_{ms}(R) D^{\ell' \star}_{m' s'}(R) =
\frac{\delta_{\ell \ell'} \delta_{m m'} \delta_{s s'}}{2\ell+1}\,,
\ee
where an integral on all rotations is defined as
\be
\int \dd^3 R \equiv \int_0^{2\pi}\dd \gamma \int_0^\pi \sin \theta \dd
\theta \int_0^{2\pi} \dd \phi = 8\pi^2\,.
\ee
In particular this leads to the orthonormality of spin-weighted spherical harmonics
\be\label{OrthoYslm}
\int \dd^2 \gr{n} {}_s Y_{\ell m}(\gr{n}) {}_{s}Y^\star_{\ell'm'}(\gr{n}) = \delta_{\ell \ell'} \delta_{m m'}\,,
\ee
whose counterparts for $s=0$ are the addition theorem and the completeness relation
\bea
\sum_{m} Y_{\ell m}(\gr{n}) Y^\star_{\ell m}(\gr{n}') &=& \frac{2\ell+1}{4\pi}
P_\ell(\gr{n} \cdot \gr{n}') \,,\label{AdditionYlm}\\
\sum_\ell \frac{(2\ell+1)}{4\pi}P_\ell(\gr{n}\cdot\gr{n}') &=& \delta^2_D(\gr{n},\gr{n}')\,,\label{AdditionYlm2}
\eea
where $\delta^2_D$ is the Dirac delta on the unit sphere.

The integral of three spin-weighted spherical harmonics is
\begin{align}\label{Gaunt}
&\int {}_{s_1} Y_{\ell_1m_1} \,{}_{s_2} Y_{\ell_2m_2}\, {}_{s_3} Y_{\ell_3m_3} \dd^2 \gr{n} =\sqrt{\frac{(2 \ell_1 +1)(2 \ell_2 +1)(2 \ell_3 +1)}{4\pi}}\nonumber\\
&\qquad\times\troisj{\ell_1}{\ell_2}{\ell_3}{m_1}{m_2}{m_3}\troisj{\ell_1}{\ell_2}{\ell_3}{-s_1}{-s_2}{-s_3}\,.
\end{align}
The Wigner 3j symbols which enter the previous expression satisfy
\be\label{Ortho3j}
\sum_{m_1 m_2} \troisj{\ell_1}{\ell_2}{L}{m_1}{m_2}{M} \troisj{\ell_1}{\ell_2}{L'}{m_1}{m_2}{M'} = \frac{\delta^L_{L'} \delta^M_{M'}}{2L+1}\,,
\ee
when the triangular inequality is satisfied, and
\be\label{Ortho3jbis}
\sum_{LM} (2L+1)\troisj{L}{\ell_1}{\ell_2}{M}{m_1}{m_2}\troisj{L}{\ell_1}{\ell_2}{M}{m'_1}{m'_2} = \delta^{m_1}_{m'_1}\delta^{m_2}_{m'_2}\,.
\ee
 With $m'_1=m_1$ and $m'_2=m_2$, it gives the two sums
{\begin{align}\label{Sum3j}
&\sum_{\ell'}(2\ell'+1)\troisj{L}{\ell}{\ell'}{0}{0}{0}^2=1\,,\nonumber\\
&\sum_{\ell'}\delta^{\rm even}_{L+\ell+\ell'}(2\ell'+1)\troisj{L}{\ell}{\ell'}{0}{-2}{2}^2\simeq1\,.
\end{align}}
In the second one, the terms with $L+\ell+\ell'$ odd are suppressed by $2L(L+1)/\ell^2$ for $\ell\gg L$.
Compatibility of~\eqref{Gaunt} with~\eqref{OrthoYslm} implies
\be\label{Troisj0ll}
\troisj{0}{\ell}{\ell'}{0}{m}{-m'} = \delta_{\ell \ell'}\delta_{m m'}\frac{(-1)^{\ell+m'}}{\sqrt{2\ell+1}}\,.
\ee
Another useful property, which follows from (\ref{Troisj0ll}) and the orthogonality relation, is
\be
\sum_m (-)^m \left(\begin{array}{ccc}\ell&\ell&L\\
m&-m&0
\end{array}
\right)=\delta_{L0} (-)^{\ell} \sqrt{\frac{2\ell+1}{2 L+1}}\,.
\ee

\section{Generalised HD at zero separation and the pulsar term in multipole space}\label{mathcalM00}

This appendix derives the generalised HD function at zero separation, Eq.~\eqref{Mnn} with its coefficients $q_L$, which gives the pulsar term (Sec.~\ref{MuPulsar}) and the information carried by the auto-correlations (Sec.~\ref{EffF}), and then the contribution of the pulsar term to the correlation of the multipoles of the data.

The variance of a single pulsar is an average of the GW intensity over the sky, in which each direction is weighted by the response of the pulsar to waves coming from that direction. To show this, we keep the integral over $\hat{\gr{k}}$ in the derivation of~\eqref{Finalzz}, and use~\eqref{PP} for the radial integral,
\begin{align}\label{Mdirection}
\mathcal{M}^{\rm E}(\gr{n}_1,\gr{n}_2)=\;&\frac{1}{8\pi}\int\dd^2\hat{\gr{k}}\;\AmpGW(\hat{\gr{k}})\nonumber\\
&\times\sum_{m=\pm2}F^{(m)}_{\rm E}(\hat{\gr{k}},\gr{n}_1)\,F^{(m)\star}_{\rm E}(\hat{\gr{k}},\gr{n}_2)\,.
\end{align}
The antenna pattern has a closed form. Inserting~\eqref{hijExpansion} with~\eqref{DefGeneralQij} in~\eqref{Defzo}, and comparing with~\eqref{zolm1}, it is given by the integral along the line of sight
\begin{align}\label{Fclosed}
F^{(m)}_{\rm E}(\hat{\gr{k}},\gr{n})&=\frac{\ii k}{2}\,e^{(m)}_{ij}(\hat{\gr{k}})\,n^in^j\int_0^\infty\dd\chi'\,{\rm e}^{-\ii k\chi'(1-\hat{\gr{k}}\cdot\gr{n})}\nonumber\\
&=\frac{e^{(m)}_{ij}(\hat{\gr{k}})\,n^in^j}{2\,(1-\hat{\gr{k}}\cdot\gr{n})}\,.
\end{align}
Expanding the plane wave in multipoles before the integral gives back~\eqref{antennao} with~\eqref{DefFlo}. In the frame where $\hat{\gr{k}}$ is the $z$ axis, with $\cos\theta\equiv\hat{\gr{k}}\cdot\gr{n}$, the polarization tensors~\eqref{DefPolarization} give
\be\label{Fez}
F^{(\pm2)}_{\rm E}=\frac{(n_x\pm\ii n_y)^2}{2(1-\cos\theta)}=\frac{\sin^2\theta}{2(1-\cos\theta)}\,{\rm e}^{\pm2\ii\phi}=\frac{1+\cos\theta}{2}\,{\rm e}^{\pm2\ii\phi}\,.
\ee
Setting $\gr{n}_1=\gr{n}_2=\gr{n}$ in~\eqref{Mdirection} we get
\be\label{Mnnbeam}
\mathcal{M}^{\rm E}(\gr{n},\gr{n})=\frac{1}{16\pi}\int\dd^2\hat{\gr{k}}\;\AmpGW(\hat{\gr{k}})\,(1+\hat{\gr{k}}\cdot\gr{n})^2\,.
\ee
The weight $(1+\hat{\gr{k}}\cdot\gr{n})^2$ is the response of the Earth term of the pulsar. It is maximal for waves coming from the direction of the pulsar and vanishes for waves coming from the opposite direction. This weight is that of the Earth term. The pulsar term is the same wave, received at the pulsar a time $\chi(1-\hat{\gr{k}}\cdot\gr{n})/c$ earlier: it has the same response and differs only by the phase $\Phi=k\chi(1-\hat{\gr{k}}\cdot\gr{n})$, Eq.~\eqref{zpmode}. For most directions this phase is large, $k\chi\sim10^3$, so that the pulsar term adds its own power to that of the Earth term and doubles the variance of the pulsar, $\mathcal{M}_{ii}=2\mathcal{M}^{\rm E}_{ii}$, Eq.~\eqref{Mtot}. Only for waves coming from within about $(k\chi)^{-1/2}\simeq1^\circ$ of the pulsar is the phase small: the pulse then travels along with the wave, and the two terms cancel. Equation~\eqref{Mtot} neglects this small region, which is valid if the intensity of the sky does not vary on such small angles. For an isotropic background~\eqref{Mnnbeam} gives $\mu^{\rm E}(0)=1/3$. The weight is a polynomial of degree two in $\cos\theta$,
\begin{align}\label{beamLegendre}
&(1+\cos\theta)^2=\sum_{L=0}^{2}c_L\,P_L(\cos\theta)\,,\nonumber\\
&c_0=\frac43\,,\quad c_1=2\,,\quad c_2=\frac23\,.
\end{align}

We now insert the expansion of $\AmpGW$ in spherical harmonics in~\eqref{Mnnbeam}. By the addition theorem~\eqref{AdditionYlm} and the orthonormality~\eqref{OrthoYslm},
\be\label{FunkHecke}
\int\dd^2\hat{\gr{k}}\;Y_{LM}(\hat{\gr{k}})\,P_\ell(\hat{\gr{k}}\cdot\gr{n})=\frac{4\pi}{2L+1}\,\delta_{\ell L}\,Y_{LM}(\gr{n})\,,
\ee
that is, each Legendre polynomial of the weight selects only the multipole of the sky with the same index. Since the weight stops at $P_2$, only $L\le2$ survives,
\begin{align}
&\mathcal{M}^{\rm E}(\gr{n},\gr{n})=\sum_{L\le2}\sum_M q_L\,\AmpGW_{LM}Y_{LM}(\gr{n})\,,\nonumber\\
&q_L=\frac{c_L}{4(2L+1)}\,,\quad\text{i.e.}\quad q_0=\frac13\,,\quad q_1=\frac16\,,\quad q_2=\frac1{30}\,.
\end{align}
A single pulsar, through its auto-power and its pulsar term~\eqref{Mtot}, thus measures only the monopole, dipole and quadrupole of the GW sky. The multipoles $L\ge3$ require pairs of distinct pulsars.

We now write the pulsar term in multipole space. The redshifts of $N_p$ pulsars spread uniformly over the sky determine the $N_p$ multipoles with $\ell\le\ell_{\rm cut}$. Restricted to these multipoles, the $\delta_{ij}$ of~\eqref{Mtot} becomes the function
\be\label{DefDelta}
\Delta(\gr{n}_1,\gr{n}_2)\equiv\frac{4\pi}{N_p}\sum_{\ell\le\ell_{\rm cut}}\sum_mY_{\ell m}(\gr{n}_1)Y^\star_{\ell m}(\gr{n}_2)\,,
\ee
which is one for $\gr{n}_1=\gr{n}_2$ and vanishes for directions separated by more than the distance between two pulsars. Equation~\eqref{Mtot} is then equivalent to the total correlation function
\be\label{whitemodel}
\mathcal{M}(\gr{n}_1,\gr{n}_2)\simeq\mathcal{M}^{\rm E}(\gr{n}_1,\gr{n}_2)+\mathcal{M}^{\rm E}(\gr{n}_1,\gr{n}_1)\,\Delta(\gr{n}_1,\gr{n}_2)\,.
\ee
For an isotropic sky the second term is $\Delta/3$, which by the addition theorem is a sum of Legendre polynomials $(2\ell+1)P_\ell(\cos\beta_{12})/4\pi$ with the same coefficient $4\pi/(3N_p)$ for all $\ell\le\ell_{\rm cut}$. Compared with the expansion~\eqref{Defmul} of the HD curve, this is the white spectrum $N^{\rm P}$ of~\eqref{DefNP}. For any sky, the contribution of the pulsar term to $c_{\ell_1 m_1, \ell_2 m_2}$ is the projection of the second term of~\eqref{whitemodel} on $Y^\star_{\ell_1m_1}(\gr{n}_1)\,Y_{\ell_2m_2}(\gr{n}_2)$, i.e.\ its integral over the two directions $\gr{n}_1$ and $\gr{n}_2$ against these two harmonics. The integral over $\gr{n}_2$ follows from the orthonormality of the spherical harmonics, and gives $(4\pi/N_p)\,\Theta(\ell_{\rm cut}-\ell_2)\,Y_{\ell_2m_2}(\gr{n}_1)$. The integral over $\gr{n}_1$ of $\mathcal{M}^{\rm E}(\gr{n}_1,\gr{n}_1)\,Y^\star_{\ell_1m_1}Y_{\ell_2m_2}$ follows from~\eqref{Mnn} and the Gaunt integral~\eqref{Gaunt}. Together they give
\be
\begin{aligned}\label{CorrelationlmTot}
\langle z_{\ell_1 m_1}(\eta_1)z^{\star}_{\ell_2 m_2}(\eta_2)\rangle_{h} &= {\cal P}(\eta_1-\eta_2)c_{\ell_1 m_1, \ell_2 m_2}\,,\\%
c_{\ell_1 m_1, \ell_2 m_2}&=c^{{\rm E}}_{\ell_1m_1, \ell_2m_2}+c^{{\rm P}}_{\ell_1m_1, \ell_2m_2}
\end{aligned}
\ee
with the pulsar contribution
\begin{align}\label{cpulsar}
&c^{{\rm P}}_{\ell_1m_1, \ell_2m_2}=(-1)^{m_1}\sum_{L\le2,M}\AmpGW_{LM}\sqrt{\frac{2L+1}{4\pi}}\nonumber\\
&\qquad\times a^{\rm P}_{L\ell_1\ell_2}\troisj{L}{\ell_1}{\ell_2}{M}{-m_1}{m_2}\,,\nonumber\\
&a^{{\rm P}}_{L\ell_1\ell_2}\equiv\frac{4\pi q_L}{N_p}\,\Theta(\ell_{\rm cut}-\ell_1)\,\Theta(\ell_{\rm cut}-\ell_2)\nonumber\\
&\qquad\times\sqrt{(2\ell_1+1)(2\ell_2+1)}\troisj{L}{\ell_1}{\ell_2}{0}{0}{0}\,.
\end{align}
The total $c$ thus has the form~\eqref{clm}, with $a^{\rm E}_{L\ell_1\ell_2}\to a_{L\ell_1\ell_2}\equiv\, a^{\rm E}_{L\ell_1\ell_2}+a^{{\rm P}}_{L\ell_1\ell_2}$, where $a^{\rm P}_{L\ell_1\ell_2}=0$ when $L\ge3$. For an isotropic sky only $L=0$ remains in~\eqref{cpulsar}. The two 3j symbols impose $\ell_1=\ell_2$ and $m_1=m_2$, and $c^{\rm P}$ reduces to $N^{\rm P}$, diagonal and the same for all the multipoles. The dipole and the quadrupole of the sky add terms which couple $\ell_1$ to $\ell_1\pm1$ and to $\ell_1$, $\ell_1\pm2$.

We finally derive the variance~\eqref{VarGammaPerfect} of the HD curve for an anisotropic sky. The multipoles of the data have the correlation~\eqref{GeneralCorrelationStar}, with the total coefficients $c_{\ell m,\ell'm'}$ of~\eqref{CorrelationlmTot}. By Isserlis' theorem, the covariance of the power spectra of two multipoles $\ell$ and $\ell'$ at one frequency is proportional to the sum of the squares of these coefficients, which by the orthogonality~\eqref{Ortho3j} of the 3j symbols is
\be\label{I2}
\sum_{mm'}\big|c_{\ell m,\ell'm'}\big|^2=\sum_L\frac{(2L+1)\,C^{\AmpGW}_L}{4\pi}\,a_{L\ell\ell'}^2\,.
\ee
Integrating over the frequencies with~\eqref{NfPerfect}, the spectra~\eqref{DefChatHD} have the covariance
\begin{align}\label{CovClAniso}
{\rm Cov}\big(\hat C^{\rm HD}_\ell,\hat C^{\rm HD}_{\ell'}\big)=\frac{2}{N_f}\,\frac{\sum_L(2L+1)\,C^{\AmpGW}_L\,a_{L\ell\ell'}^2}{4\pi\,(2\ell+1)(2\ell'+1)}\,,
\end{align}
and inserting it in~\eqref{Gammahat} gives~\eqref{VarGammaPerfect}. For an isotropic sky only $L=0$ contributes, the covariance is diagonal, and each multipole has the relative variance $2/[(2\ell+1)N_f]$ of Sec.~\ref{SecAvBeta}. A dipole, such as the kinematic one, does not change the variances and only correlates neighbouring multipoles. The mean of the spectra follows in the same way from the trace of the coefficients, $\sum_mc_{\ell m,\ell m}=(2\ell+1)\,C^{\rm HD}_\ell$ for any sky: on the diagonal the 3j symbol in~\eqref{clm} imposes $M=0$, and the sum over $m$ selects the monopole.

\section{Statistical characterization of anisotropies}\label{AppStatAniso}

This appendix discusses the two kinds of anisotropies, stochastic and kinematic, and derives the kinematic dipole~\eqref{iso}.

The nature of the anisotropies decides which observable characterizes them best. Stochastic anisotropies, e.g.\ for an astrophysical background tracing the large-scale structure, leave no imprint on the mean HD correlation, only on its variance, and are best characterized by the angular power spectrum of the energy density. A preferred direction, i.e.\ a breaking of statistical isotropy, modifies instead the mean correlation of each pair, while the average over the pairs keeps the HD shape (Sec.~\ref{SecAvBeta}).

For sources tracing the large-scale structure,
\begin{equation}
    \Omega_{\text{GW}}=\int_{\eta_*}^{\eta_0}\dd\eta\,\partial_{\eta}\left(\frac{\bar{\Omega}_{\text{GW}}}{4\pi}\right)\left[1+\delta^g(\eta, \gr{n})\right]\,,
\end{equation}
where $\eta$ is here the conformal time along the past light cone, from the farthest sources ($\eta_*$) to today ($\eta_0$), and $\delta^g$ is the galaxy overdensity. Since $\langle\delta^g_{LM}\rangle_{\rm cos}=0$, Eq.~\eqref{OmegaA} gives
\be
\langle \AmpGW_{LM}\rangle_{\text{cos}}=\sqrt{ 4\pi}\delta_{M0}\delta_{L0}\,,
\ee
so that, after the cosmological average, the anisotropies do not contribute to the redshift correlations~\eqref{Finalzz}, \eqref{Correlationdirf}, \eqref{Correlationlm} and~\eqref{GeneralCorrelationStar}, in agreement with~\cite{Grimm:2024hgi}. They contribute to the four-point function, i.e.\ to the variance of the HD curve, but this contribution is typically well below the cosmic variance (and the shot noise of the sources), see~\cite{Grimm:2024hgi}. They are better detected with an observable quartic in the redshift, such as the angular power spectrum of the energy density, Sec.~\ref{NellOCat}.

If the observer moves with velocity ${\bf v}=\beta_v\hat{\bf v}$ with respect to the frame of the sources, typically the CMB frame, the energy density is, to all orders in $\beta_v$~\cite{Cusin:2022cbb} (see also~\cite{Tasinato:2023zcg,Cruz:2024svc} for PTAs),
\be\label{CusinTas}
\Omega_{\text{GW}}(\gr{n},f)=\Doppler^4 \Omega'_{\text{GW}}\left(\frac{\gr{n}+\hat{\bf{v}}\left[(\gamma-1) \xi-\gamma \beta_v\right]}{\gamma(1-\beta_v \xi)},\Doppler^{-1}f\right)\,,
\ee
where primes denote the frame of the sources, $\gamma=1/\sqrt{1-\beta_v^2}$, $\Doppler=\sqrt{1-\beta_v^2}/(1-\beta_v \xi)$ is the Doppler factor and $\xi=\gr{n}\cdot {\hat{\bf{v}}}$. For an isotropic emission two effects enter. The Doppler shift and the aberration multiply the energy density per solid angle and per logarithmic interval of frequency by $\Doppler^4$, and the Doppler shift moves the observed frequency along the spectrum. For a spectrum $\Omega'_{\rm GW}(f)\propto f^{n_\Omega}$, where $n_\Omega$ is the spectral index of the energy density, this second effect gives the factor $\Doppler^{-n_\Omega}$. Since $\bar\Omega_{\rm GW}\propto f^3\tilde{\cal P}$, Eq.~\eqref{EqOmegaGW}, and $\tilde{\cal P}\propto f^\alpha$, Eq.~\eqref{gamma}, $n_\Omega=\alpha+3$, i.e.\ $2/3$ for binaries. At linear order in $\beta_v$, $\Doppler\simeq1+\beta_v\xi$, and
\begin{align}\label{OmegaLinear}
\Omega_{\text{GW}}(\gr{n},f)=\Omega'(f)\left[1+\xi \beta_v (4-n_{\Omega})\right]\,,
\end{align}
i.e.\ a dipole. With the polar axis along $\hat{\bf v}$, the only multipoles are
\be\label{iso}
\AmpGW_{00}=\sqrt{4\pi}\,,\quad
\AmpGW_{10}=\sqrt{\frac{4\pi}{3}}\beta_v(4-n_{\Omega})\,.
\ee
For an anisotropic emission, at linear order in $\beta_v$, $\AmpGW(\gr{n})=\AmpGW'(\gr{n})[1+\beta_v(4-n_\Omega)\cos\theta]+\beta_v\sin\theta\,\partial_\theta\AmpGW'(\gr{n})$, and the multipoles mix as
\begin{align}\label{AmixingGeneral}
\AmpGW_{LM}=\AmpGW'_{LM}&+\beta_v\big[(L+3-n_\Omega)\,\kappa_{LM}\,\AmpGW'_{L-1, M}\nonumber\\
&-(L-2+n_\Omega)\,\kappa_{L+1, M}\,\AmpGW'_{L+1, M}\big]+\mathcal{O}(\beta_v^2)\,,
\end{align}
with $\kappa_{LM}\equiv\sqrt{(L^2-M^2)/[(2L-1)(2L+1)]}$. The mixing is diagonal in $M$ and tridiagonal in $L$. The kinematic anisotropies are the same in every realization of the Universe. They therefore survive the cosmological average and modify the mean correlation of each pair (Fig.~\ref{FigGHDkin}), while they cancel in the average over pairs, Sec.~\ref{SecAvBeta}. Both the HD correlation and the angular power spectrum of the energy density probe them.

\section{Polarized backgrounds: derivations}\label{AppPol}

This appendix derives the three results of Sec.~\ref{SecPolarized}. Two notions of polarization should be distinguished. A single wave has a definite polarization, given by its amplitudes in the two helicities, which are linear in the field. The polarization of a background is instead defined by quadratic averages of the field, its Stokes parameters: the difference between the intensities of the two helicities is its circular polarization, and their correlation its linear polarization. A background made of fully polarized waves is thus unpolarized on average if the polarizations of the waves are random.

A circularly polarized background has different intensities in the two helicities $m=\pm2$. We describe it by adding to the distribution function of the gravitons, in the first line of~\eqref{Defstath}, a term odd in the helicity,
\begin{equation}\label{DefDV}
\begin{split}
&\mathcal{D}(\gr{k})\;\to\;\mathcal{D}(\gr{k})+\frac{m}{2}\,\mathcal{D}_V(\gr{k})\,,\\
&\mathcal{D}_V(\gr{k})=\Diso(k)\,\mathcal{V}(\hat{\gr{k}})\,,
\end{split}
\end{equation}
so that $2\mathcal{D}_V$ is the difference between the intensities of the two helicities. The angular part $\mathcal{V}$ is expanded in multipoles $\mathcal{V}_{LM}$ as the intensity in~\eqref{AnisoStat}. With the definition~\eqref{DefH}, Eq.~\eqref{EqStatH} becomes
\begin{align}\label{EqStatHV}
&\langle H^{(m)}(\gr{k},\eta) H^{(m')\star}(\gr{k}',\eta')\rangle_{h} =\delta_{m m'} (2\pi)^3 \delta(\gr{k}-\gr{k}')\nonumber\\
&\quad\times\Big\{\mathcal{D}(\gr{k}) \cos[k (\eta-\eta')]+\ii\,\frac{m}{2}\,\mathcal{D}_V(\gr{k})\sin[k(\eta-\eta')]\Big\}\,.
\end{align}
The term of the circular polarization is odd in the time lag, while that of the intensity is even.

We then repeat the steps of Secs.~\ref{SecDirTime} and~\ref{SecFreqMult}. The two helicities now enter the sum over $m$ with opposite signs, and the selection rule of Eq.~\eqref{aEdef}, which keeps the even values of $\ell_1+\ell_2+L$, is replaced by its complement, which keeps the odd ones. The correlation~\eqref{GeneralCorrelationStar} of the multipoles of the redshift becomes
\begin{align}\label{CorrelationV}
&\langle \tilde{z}^{\rm E}_{\ell_1 m_1}(f_1) \tilde{z}^{{\rm E}\star}_{\ell_2 m_2}(f_2) \rangle_{h} = \delta(f_1-f_2)\tilde{\cal P}(f_1)\nonumber\\
&\qquad\times\left[c_{\ell_1 m_1, \ell_2 m_2}^{\text{E}}+{\rm sgn}(f_1)\,c_{\ell_1 m_1, \ell_2 m_2}^{{\rm E},\mathcal{V}}\right]\,,
\end{align}
where $c^{{\rm E},\mathcal{V}}$ is obtained from~\eqref{clm} by replacing the multipoles of the intensity by those of $\mathcal{V}$ and the even selection rule by the odd one. Since the intensity and $\mathcal{V}$ are real functions on the sphere, both coefficients are Hermitian matrices, and so is the covariance~\eqref{CorrelationV}. This is the odd-parity structure found in~\cite{Belgacem:2020nda}. Three properties follow.

First, an isotropic circular polarization leaves no trace in the timing data. For $L=0$ the 3j symbols impose $\ell_1=\ell_2$, an even value of $\ell_1+\ell_2+L$, which the odd selection rule excludes. Only the multipoles $L\ge1$ of $\mathcal{V}$ can be measured~\cite{Kato:2015bye,Belgacem:2020nda}.

Second, the circular polarization is separated from the intensity by a symmetry. In the direction basis, Eq.~\eqref{CorrelationV} gives the cross-spectrum of two pulsars,
\begin{align}\label{CrossSpecV}
&\langle \tilde{z}^{\rm E}(\gr{n}_1,f_1)\, \tilde{z}^{{\rm E}\star}(\gr{n}_2,f_2) \rangle_{h} = \delta(f_1-f_2)\tilde{\cal P}(f_1)\nonumber\\
&\qquad\times\left[\mathcal{M}^{\rm E}(\gr{n}_1,\gr{n}_2)+\ii\,{\rm sgn}(f_1)\,\mathcal{M}^{\rm E}_{\mathcal{V}}(\gr{n}_1,\gr{n}_2)\right]\,.
\end{align}
 The first term is that of an unpolarized background, Eq.~\eqref{Correlationdirf}. In the second,
\begin{align}\label{DefMV}
\mathcal{M}^{\rm E}_{\mathcal{V}}(\gr{n}_1,\gr{n}_2)\equiv\;&\frac{1}{4\pi}\int\dd^2\hat{\gr{k}}\,\mathcal{V}(\hat{\gr{k}})\nonumber\\
&\times{\rm Im}\big[F^{(2)}_{\rm E}(\hat{\gr{k}},\gr{n}_1)F^{(2)\star}_{\rm E}(\hat{\gr{k}},\gr{n}_2)\big]
\end{align}
is real and antisymmetric in the exchange of the two pulsars. This second term, $\ii\,\mathcal{M}^{\rm E}_{\mathcal{V}}$ at positive frequency, is the transform of $c^{{\rm E},\mathcal{V}}$ to the direction basis, as the first is that of $c^{\rm E}$.\footnote{The function $\mathcal{M}^{\rm E}_{\mathcal{V}}$ follows from $c^{{\rm E},\mathcal{V}}$, i.e.\ from Eq.~\eqref{clm} with the odd selection rule, and not from the same substitution in Eq.~\eqref{GeneralisedHD}. The two equations give the same correlation, in the multipole and in the direction basis, only because the intensity involves the even values of $L+\ell+\ell'$. Their terms differ by a factor $(-1)^{L+\ell+\ell'}$, equal to one for these values and to $-1$ for the odd ones. Replacing $\delta^{\rm even}$ by $\delta^{\rm odd}$ in Eq.~\eqref{GeneralisedHD} thus gives $-\mathcal{M}^{\rm E}_{\mathcal{V}}$, with the wrong sign. We checked Eq.~\eqref{CrossSpecV}, sign included, against a numerical computation of the correlation from the antenna patterns of the two helicities.} Both functions $\mathcal{M}^{\rm E}$ and $\mathcal{M}^{\rm E}_{\mathcal{V}}$ are real, but the first is symmetric in the exchange of the two pulsars and the second antisymmetric. The real part of the cross-spectrum of two pulsars therefore measures the intensity, and its imaginary part the circular polarization, without any assumption on the sky. Being antisymmetric, $\mathcal{M}^{\rm E}_{\mathcal{V}}(\gr{n},\gr{n})=0$, and the circular polarization does not contribute to the correlation of a pulsar with itself. This has a consequence for the pulsar term. For $k\chi\gg1$ the pulsar terms of two different pulsars are uncorrelated, so that the pulsar term appears only in the correlation of a pulsar with itself, Eq.~\eqref{Mtot}. The circular polarization thus has no pulsar term.

Third, fitting the circular polarization does not change the errors on the intensity. The errors on parameters fitted together are given by the inverse of their Fisher matrix. For Gaussian data, its entries are traces of products of the inverse covariance of the data and of its derivatives with respect to two parameters, Eq.~\eqref{FisherDef}. For the unpolarized fiducial model, the covariance and its derivatives with respect to the $\AmpGW_{LM}$ are symmetric in the exchange of the two pulsars, while its derivatives with respect to the $\mathcal{V}_{LM}$ are antisymmetric. An entry which mixes the two kinds of parameters is then the trace of the product of a symmetric and an antisymmetric matrix, which vanishes. The Fisher matrix is block diagonal, and the errors on the $\AmpGW_{LM}$ are the same whether or not the $\mathcal{V}_{LM}$ are fitted. This holds for any positions and noises of the pulsars, provided they are observed with the same sampling, as assumed in this paper; with different time spans we find correlations of order $10^{-3}$. The multipoles of the circular polarization can thus be estimated separately~\cite{Belgacem:2020nda,Sato-Polito:2021efu,JimenezCruz:2024cpo}.

A linearly polarized background has instead correlated amplitudes in the two helicities. This correlation has the same dependence on the time lag as the intensity, even, so that its contribution to the cross-spectrum of two pulsars is also real and symmetric. On the sphere it is a field of spin weight 4, whose multipoles start at $L=4$~\cite{AnilKumar:2023yfw} (see also~\cite{Chu:2021krj,Bernardo:2023jhs}). Unlike the circular polarization, it is not separated from the intensity by a symmetry, and its multipoles can be correlated with the $\AmpGW_{LM}$ in the Fisher matrix. The correlation is small when many multipoles of the redshift are measured, and negligible for the lowest multipoles of the linear polarization in the regime where they can be detected~\cite{AnilKumar:2023yfw}. 

For a background of binaries, the polarization comes from the waves of the individual binaries. In its own axes, a binary of inclination $\iota$ emits plus and cross components with the real amplitudes $\alpha_+=(1+\cos^2\iota)/2$ and $\alpha_\times=\cos\iota$, in units of those of a face-on binary, the cross component being a quarter of a period out of phase with the plus one. Its complex amplitudes are thus $\alpha_+$ and $\ii\alpha_\times$, and its Stokes parameters, which are real quadratic combinations of them, are $I=\alpha_+^2+\alpha_\times^2$, $Q=\alpha_+^2-\alpha_\times^2$, $U=0$ and $V=2\alpha_+\alpha_\times$. They satisfy $I^2=Q^2+U^2+V^2$, since a single wave is fully polarized. As for the intensity, Eq.~\eqref{DefNeff}, the shot noise of each Stokes parameter is proportional to the sum of its squares over the binaries; in other axes $Q$ and $U$ mix, but $Q^2+U^2$ does not change. For inclinations uniform in $\cos\iota$, $\langle V^2\rangle/\langle I^2\rangle=69/71\simeq0.97$ and $\langle Q^2\rangle/\langle I^2\rangle=2/71\simeq0.03$.

\section{Discrete frequency spectrum}\label{AppDiscrete}

This appendix relates the Fourier transform used in the main text to the Fourier coefficients measured over a finite observation time, and gives the rules~\eqref{Correspondence} and~\eqref{Correspondence2} to go from one to the other.

In practice, we do not have access to the full frequency spectrum, since the experiment lasts a finite time. For an observation time $T$, we can only access the discrete Fourier series coefficients for the frequency 
\be
f_p = p/T\quad \text{with}\quad 1 \leq |p| \leq T f_{\rm max}\,,
\ee
where 
\be
f^{-1}_{\rm max} \equiv 2\Delta \eta\,,
\ee
is set by the cadence of observations $\Delta \eta$ and the Nyquist criterion. This is the highest frequency contained in the data; the forecasts of this paper use only the frequencies up to $f_{\max}=30/T$ (Table~\ref{tab:fiducial}). We denote the discrete Fourier series coefficients with a subscript $T$, to distinguish them from the Fourier transform $\tilde z(f)$ used in the main text. They are defined as
\be\label{Defzn}
\tilde{z}_T(f_p) \equiv \int_{-T/2}^{T/2} z(t) {\rm e}^{- 2 \pi \ii f_p t} \dd t\,.
\ee
Hence the relation between the discrete Fourier series coefficients and the Fourier transform is
\be\label{rawtildez}
\tilde{z}_T(f_p) = T \int \dd f \tilde{z}(f) \sinc\left(\pi (f- f_p) T \right)\,.
\ee
It is standard to use the approximation
\be\label{sincdelta}
\sinc(\pi x) \simeq \delta(x)\,,
\ee
such that 
\be\label{zTz}
\tilde{z}_T(f_p) \simeq \tilde{z}(f_p)\,.
\ee
We chose not to normalize~\eqref{Defzn} by the factor $1/T$ to get this approximate equality between the Fourier series coefficients and the Fourier transform. For this reason we drop the subscript $T$ in the main text and in the rest of this appendix, and write $\tilde z(f_p)$ for the measured coefficients.

The relations traditionally used when going from discrete to continuous and back are
\begin{subequations}
\begin{align}
\frac{1}{T}\sum_{p} &\leftrightarrow \int_{\rm obs} \dd f\equiv  \int_{-f_{\rm max}}^{-1/T} \dd f + \int_{1/T}^{f_{\rm max}} \dd f \,,\label{Correspondence}\\
T \delta_{pq}&\leftrightarrow \delta(f_p-f_q)\,.\label{Correspondence2}
\end{align}
\end{subequations}
By using these results, the correlations~\eqref{CorrelationdirfIso} and \eqref{Correlationlmf} of an isotropic sky (Earth term) for discrete frequencies  $f_p,f_q$,  are approximately replaced  by
\begin{subequations}
\begin{align}
\langle \tilde{z}(\gr{n}_1,f_p) \tilde{z}^\star(\gr{n}_2,f_q) \rangle_h &\simeq \mu^{\rm E}(\beta_{12}) T \delta_{pq} \tilde{\cal P}(f_p)\,,\\
\langle \tilde{z}_{\ell_1 m_1}(f_p) \tilde{z}^\star_{\ell_2 m_2}(f_q) \rangle_h &\simeq \delta_{\ell_1}^{\ell_2} \delta_{m_1}^{m_2} C_{\ell_1}^{{\rm HD},{\rm E}} T \delta_{pq} \tilde{\cal P}(f_p)\,.\label{zzF}
\end{align}
\end{subequations}

\section{Timing-model fit: derivations}\label{AppFit}

This appendix derives the transmission function~\eqref{Transfer} of the timing-model fit and the window~\eqref{pseudoDirac} of the Fourier coefficients, which are defined in Sec.~\ref{SecFitData}.
We denote the redshift of a pulsar, or one of its multipoles, as $z(t)$. The pulsar redshift is 
related to its Fourier transform through 
\be
z(t) = \int \tilde{z}(f) {\rm e}^{\ii 2\pi f t}\dd f\,,
\ee
with autocorrelation
\be
\langle \tilde{z}(f) \tilde{z}^\star(f')\rangle_{h} = \delta(f-f')S(f)\,.
\ee
Concretely, for autocorrelations in direction space $S(f) = \tilde{\mathcal{P}}(f) \mu_{ii}$ ($=2/3\,\tilde{\mathcal{P}}$, pulsar term included), and for multipole space autocorrelations $S(f) = \tilde{\mathcal{P}}(f) C_\ell^{\rm HD}$. In the anisotropic case $\mu_{ii}\to\mathcal{M}(\gr{n},\gr{n})=2\mathcal{M}^{\rm E}(\gr{n},\gr{n})$ in direction space (including the pulsar term), while in multipole space $S(f)$ is replaced by the full angular covariance $\mathcal{S}^{\ell'm'}_{\ell m}(f)$ of~\eqref{DefS}. The two differ by the pulsar term, because $C^{\rm HD}_\ell$ of~\eqref{DefClHDtot} includes its shot noise $N^{\rm P}$, as appropriate for the data of a given array, whereas $\mathcal{S}$ contains the Earth term only, the pulsar term entering the stochastic approach through the self term~\eqref{Selfpart}, i.e.\ through $N^{\rm psr}$. The filtering acts in the same way on both. Since the filtering acts on time only, everything below applies element by element to the angular covariance. 
Let us define the scalar product (this corresponds to the ordinary least squares described in \cite{Hazboun:2019vhv})
\be\label{DefFunctionScalarProduct1}
\{ f(t) , g(t) \} = \frac{1}{T}\int_{-T/2}^{T/2} f^\star(t) g(t)\dd t\,.
\ee
We notice that a set of functions which are orthogonal for this scalar product is given by the Legendre polynomials $P_n$ since
\be
\{ P_n(2t/T),P_{n'}(2t/T)\} = \delta_{n n'} \frac{1}{2n+1}\,.
\ee
Using
\be\label{ProjPnexp}
\{ P_n(2t/T), {\rm e}^{\ii 2\pi f t}\} = \ii^n j_n(\pi f T)\,,
\ee
the pulsar redshift is expanded in Legendre polynomials (see also~\cite{Allen:2025legendre}) as
\be
z(t) = \sum_n z_n P_n(2t/T)\,,
\ee
with coefficients
\be\label{Defcoeffzn}
z_n \equiv \frac{\{P_n(2t/T), z(t)\}}{\{ P_n(2t/T),P_n(2t/T)\}}= \ii^n (2n+1)\int j_n(\pi f T)\tilde{z}(f)\dd f\,.
\ee
The signal after the fit is~\eqref{Defzpol}.

The total initial power (before subtraction) is
\bea
\langle \{ z(t),z(t)\}\rangle_{h} &=& \sum_{n=0}^\infty \frac{\langle z_n z_n^\star \rangle_{h}}{2n+1}\\
&=& \sum_{n=0}^\infty \int (2n+1)j_n^2(\pi f T)S(f)\dd f\,,\nonumber
\eea
which, using $\sum_n (2n+1)j_n^2(x)=1$, can be resummed to give
\be\label{Eqchi2}
\langle \{ z(t), z(t) \}\rangle_{h}=\int S(f)\dd f\,,
\ee
as expected. For the residual signal after fitting the polynomials, we simply get
\be
\langle \{ z^{\rm pos}(t), z^{\rm pos}(t) \}\rangle_{h}  =\int S(f){\cal T}(f)\dd f\,,
\ee
with the transmission function~\eqref{Transfer}.

An annual modulation, e.g.\ from the fit of the sky positions, can be fitted in a second step, since for $f_{\rm earth}\gg1/T$ it is nearly orthogonal to the polynomials. It multiplies the transmission function~\eqref{Transfer} by ${\cal T}^{\rm earth}(f)\simeq1-\sinc^2[\pi(f-f_{\rm earth})T]-\sinc^2[\pi(f+f_{\rm earth})T]$, i.e.\ it removes the power in a band of width $\sim1/T$ around $f_{\rm earth}$. Hereafter we neglect it, and fit only the polynomials, which are needed for the regularity at $f\to0$.

The fit acts on the measured data, signal plus noise, and the projection is linear, so the noise defined in~\eqref{Ncorsivo} is filtered in exactly the same way. In real space,
\be\label{EqNoise2}
\langle \{ n_i(t), n_j(t) \}\rangle_{\mathcal{N}}=\delta_{ij}\int \frac{\mathcal{N}_i(f)}{4\pi}\dd f\,,
\ee
and using the same filtering procedure as in (\ref{Defzpol}), one has
\be\label{EqNoise3}
\langle \{ n^{\text{pos}}_i(t), n^{\text{pos}}_j(t) \}\rangle_{\mathcal{N}}=\delta_{ij}\int \frac{\mathcal{N}_i(f)}{4\pi}\mathcal{T}(f)\dd f\,,
\ee
where the transmission function is given in (\ref{Transfer}).

So far we assumed a continuous frequency spectrum. The measured spectrum is discrete, $f_p=p/T$, with the Fourier coefficients~\eqref{Defzn}, and the Fourier modes after filtering are projections of the real-space ones,
\be
\tilde{z}^{\rm pos}(f) = T\{{\rm e}^{\ii 2\pi f t}, z^{\rm pos}(t)\}\,.
\ee
Hence, for $f_p=p/T$, using the decomposition~\eqref{Defzpol}, with coefficients~\eqref{Defcoeffzn} and the projections~\eqref{ProjPnexp}, we get Eq.~\eqref{zpolfn}, with the window~\eqref{pseudoDirac}. Similarly, for the pulsar noise one has
\be
\tilde{n}_i^{\rm pos}(f) = T\{{\rm e}^{\ii 2\pi f t}, n_i^{\rm pos}(t)\}\,.
\ee
and Eq.\,(\ref{EqNoise3})  becomes Eq.~\eqref{NoisePosTwoPoint}.

\section{Analytic limits of the catalogue Fisher matrix}\label{AppFisherLimits}

This appendix evaluates the Fisher matrix~\eqref{FisherFinal} of the catalogue approach in the two limits where the covariance can be inverted analytically, namely the signal-dominated limit~\eqref{Fisher2}, for a uniform coverage of the sky, and the noise-dominated limit.
For a generic set of pulsar directions the signal-dominated limit~\eqref{Fisher2} cannot be simplified further. At best, we could use the approximation $(\mu^{-1})_{ij} \simeq (4\pi/N_p)^2(\mu^{\rm E})^{-1}(\beta_{ij})$, where the latter is the inverse kernel in the limit of an infinite number of pulsars, obtained by inversion in the $\ell\geq 2$ multipolar subspace (see section VI.C of \cite{Allen:2022ksj}, Eq.~(6.18))
\be
(\mu^{\rm E})^{-1}(\beta_{ij}) = \sum_{\ell\geq2} \frac{1}{C_\ell^{\rm HD,E}} \frac{(2\ell+1)}{4\pi} P_\ell(\cos \beta_{ij})\,.
\ee
Here $(\mu^{\rm E})^{-1}(\beta)$ is the inverse kernel, not $1/\mu^{\rm E}(\beta)$. Moreover $\mu_{ij}$ contains the pulsar term, through the factor $1+\delta_{ij}$, while this approximation does not. This is the origin of the divergence discussed after Eq.~\eqref{Fisher3}. With this, replacing the sums over directions by integrals and using the results of App.~\ref{AppRotations}, a long but straightforward calculation gives
\begin{align}\label{Fisher3}
&\mathcal{F}(\AmpGW_{LM}, \AmpGW_{L'M'})=\frac{N_f}{2}\frac{\delta_{LL'}\delta_{MM'}}{4\pi} \times \nonumber\\
&\sum_{\ell\ell'}(2\ell+1)(2\ell'+1)\delta^{\text{even}}_{L+\ell+\ell'}\left(
\begin{array}{ccc}
L&\ell&\ell'\\
0&-2&2
\end{array}
\right)^2\,.
\end{align}
For the monopole this is Eq.~\eqref{perfect} summed over $\ell$. The sums over $\ell,\ell'$ diverge, because the continuum approximation of the inverse covariance holds only for the multipoles which are not dominated by the pulsar term. Its variance, the HD correlation at zero separation, Eq.~\eqref{Mtot}, acts as a white noise per pulsar, even for noiseless pulsars, the shot noise $N^{\rm P}$ of Eq.~\eqref{DefNP}. For a roughly uniform array it dominates the multipoles above $\ell_\star=(3N_p)^{1/4}$ (Sec.~\ref{MuPulsar}), and the sums are effectively cut there ($\ell_\star\simeq4$ for $N_p=100$).

In the noise-dominated limit, for pulsars with the same noise, the inverse covariance is diagonal in the pulsars and the Fisher matrix factorises,
{\begin{align}\label{FisherNoiseDom}
\mathcal{F}(\AmpGW_{LM}, \AmpGW_{L'M'})=\;&\frac{(4\pi)^2}{2}\,{\rm Tr}\Big[\big({\cal N}^{\rm pos}_i\big)^{-1}\tilde{\cal P}^{\rm pos}\big({\cal N}^{\rm pos}_i\big)^{-1}\tilde{\cal P}^{\rm pos}\Big]\nonumber\\
&\times (-1)^M\sum_{jk}\mathcal{M}_{jk}^{L-M}\mathcal{M}_{kj}^{L'M'}\,,
\end{align}}
where ${\cal N}^{\rm pos}_i$ and $\tilde{\cal P}^{\rm pos}$ are matrices in the space of the frequencies $(f_p,f_q)$ and the trace is over the frequencies. We replaced $\mathcal{K}^{LM}_{ij}$ by $\mathcal{M}^{LM}_{ij}$, and, below, the sums over the pulsars by integrals, which neglects the auto-correlations, $j=k$. For the monopole they add to the Fisher matrix a relative contribution $48/(N_p-1)$, since $\langle\mu^{\rm E}(\beta)^2\rangle=1/108$ against $(2\mu^{\rm E}(0))^2=4/9$; for the array of Table~\ref{tab:fiducial} they carry $27\%$ of the information on the monopole and $39\%$ on the dipole. Equation~\eqref{Fca} thus holds for large $N_p$, or when the noise of each pulsar is not known; since all the pulsars have the same noise, the result does not depend on $i$. For a uniform array, replacing the sums over the pulsars by integrals,
{\be
(-1)^M\sum_{jk}\mathcal{M}_{jk}^{L-M}\mathcal{M}_{kj}^{L'M'}=\Big(\frac{N_p}{4\pi}\Big)^{2}\,\frac{\delta_{LL'}\delta_{MM'}}{4\pi}\sum_{\ell\ell'}\big(a^{\rm E}_{L\ell\ell'}\big)^2\,,
\ee}
hence
{\begin{align}\label{Fca}
\mathcal{F}(\AmpGW_{LM}, \AmpGW_{L'M'})=\;&\frac{N_p^2}{2}\,\frac{\delta_{LL'}\delta_{MM'}}{4\pi}\sum_{\ell\ell'}\big(a^{\rm E}_{L\ell\ell'}\big)^2\nonumber\\
&\times{\rm Tr}\Big[\big({\cal N}^{\rm pos}_i\big)^{-1}\tilde{\cal P}^{\rm pos}\big({\cal N}^{\rm pos}_i\big)^{-1}\tilde{\cal P}^{\rm pos}\Big]\,.
\end{align}}
For an isotropic sky and a continuous spectrum,
\begin{align}
&\mathcal{F}\left(\frac{\AmpGW_{00}}{\sqrt{4\pi}}, \frac{\AmpGW_{00}}{\sqrt{4\pi}}\right)=\frac{T}{2}N_p^2\sum_{\ell}(2\ell+1)\int \dd f \left[\frac{C_{\ell}^{\rm E}(f)}{\mathcal{N}_i(f)}  \right]^2\,,
\end{align}
so that the error decreases as $1/N_p$, as in~\eqref{Fisos} in the noise-dominated regime.

\section{Pulsar shot noise}\label{PoissonPulsarAverage}

The pulsar shot noise arises because $N_p$ pulsars sample the redshift field at a finite number of points, each of which is correlated with itself. We derive it for noiseless pulsars, whose data are the redshifts $\tilde z(\gr{n}_i,f)$ with their Earth and pulsar terms; the noise is added in App.~\ref{NoisyHD}. The covariance~\eqref{TwoPointN} is averaged first over the GW ensemble, Eq.~\eqref{Mtot},
\begin{align}\label{MtotF}
\langle\tilde z(\gr{n}_i,f)\,\tilde z^\star(\gr{n}_j,f')\rangle_h&=\delta(f-f')\,\tilde{\cal P}(f)\,\mathcal{M}_{ij}\,,\nonumber\\
\mathcal{M}_{ij}&=\mathcal{M}^{\rm E}(\gr{n}_i,\gr{n}_j)\left(1+\delta_{ij}\right)\,.
\end{align}
where the factor $1+\delta_{ij}$ is the pulsar term, and then over the positions of the pulsars, drawn independently and uniformly. The directions of two different pulsars are independent, while those of a pulsar with itself coincide, so that
\begin{align}\label{PsrAv}
&(4\pi)^2\langle\mathcal{M}_{ij}\,Y^\star_{\ell m}(\gr{n}_i)\,Y_{\ell'm'}(\gr{n}_j)\rangle_{\rm psr}\nonumber\\
&\quad=\begin{cases}c^{\rm E}_{\ell m,\ell'm'} & (i\neq j)\,,\\[2pt] 4\pi\int\dd^2\gr{n}\;\mathcal{M}(\gr{n},\gr{n})\,Y^\star_{\ell m}Y_{\ell'm'} & (i=j)\,.\end{cases}
\end{align}
where the first case follows from the expansion~\eqref{McExp} and the orthonormality~\eqref{OrthoYslm}. Neither case depends on the pulsars, and the sums of the weights are $\sum_{i\neq j}w_iw_j=1-\sum_iw_i^2$ and $\sum_iw_i^2$, so that
\begin{align}\label{Npfull}
{\rm C}_{\ell m}^{\ell'm'}(f,f')=\delta(f-f')\,\tilde{\cal P}(f)\,\Big[&\Big(1-\sum_iw_i^2\Big)\,c^{\rm E}_{\ell m,\ell'm'}\nonumber\\
+4\pi\sum_iw_i^2&\int\dd^2\gr{n}\;\mathcal{M}(\gr{n},\gr{n})\,Y^\star_{\ell m}Y_{\ell'm'}\Big]\,.
\end{align}
i.e.\ the signal~\eqref{DefS} with the weight $1-\sum_iw_i^2$ plus the self term~\eqref{Selfpart}: Eq.~\eqref{AllCovariances} without noise. For an isotropic sky $\mathcal{M}(\gr{n},\gr{n})=2\mu^{\rm E}(0)$, with $4\pi\mu^{\rm E}(0)\tilde{\cal P}=\sum_L(2L+1)C^{\rm E}_L$ by Eq.~\eqref{Defmul}. Subtracting $\sum_iw_i^2\,\mathcal{S}$ from the self term, Eq.~\eqref{NPgen}, gives the shot noise~\eqref{Cp},
\be\label{finalshot}
N_\ell^{\rm psr}=\sum_iw_i^2\Big[-C^{\rm E}_\ell+2\sum_{\ell'}(2\ell'+1)\,C^{\rm E}_{\ell'}\Big]\,,
\ee
where the factor 2 is the pulsar term. For equal weights and $\mu^{\rm E}(0)=1/3$, $N_\ell^{\rm psr}=(8\pi\tilde{\cal P}/3-C^{\rm E}_\ell)/N_p$.

\section{Pulsar noise contribution}\label{NoisyHD}

This appendix derives the contribution~\eqref{DefNoisef} of the noise of the pulsars to the covariance~\eqref{AllCovariances}.

In App.~\ref{PoissonPulsarAverage} we have evaluated the two-point function of the redshift multipoles, assuming that the pulsars are noiseless. We now add the contribution of their noise. The starting point is Eq.\,(\ref{DefzlmN}), where we retain only the noise part since noise and signal do not correlate. For the one-point function we get
\be
\langle z_{\ell m}^N \rangle_{\rm psr} = \sqrt{4\pi} \delta_{\ell 0} \delta_{m 0} \sum_i w_i n_i(f)\,,
\ee
and assuming random noise realisations, $\langle z_{\ell m}^N \rangle_{{\rm psr}, \mathcal{N}}=0$. We now need to compute the noise contribution to the two-point function, which will give an additional term in (\ref{Npfull}). One has
\begin{align}
  \langle z_{\ell m}^N z_{\ell' m'}^{N\star}\rangle_{\rm psr} &=(4\pi)^2\sum_{ij} w_i w_j n_i(f) n_j(f')^\star\nonumber\\
  &\quad\times\langle Y_{\ell m}^\star({\bf{n}}_i)Y_{\ell' m'}({\bf{n}}_j)\rangle_{\rm psr}\,.
\end{align}

We separate the products of two different pulsars from those of a pulsar with itself,
\begin{align}
  \langle z_{\ell m}^N z_{\ell' m'}^{N\star}\rangle_{\rm psr} &=4\pi\sum_{ij, i\neq j} w_i w_j n_i(f) n_j(f')^\star\delta_{0\ell}\delta_{0 \ell'}\delta_{0 m}\delta_{0 m'}\nonumber\\
 &+4\pi \sum_{i}w_i^2 n_i(f) n_i^\star(f')\delta_{\ell \ell'}\delta_{m m'}\,.
\end{align}
The first term vanishes after taking the noise average and the second gives, using (\ref{Ncorsivo}), 
\begin{align}
    \langle z_{\ell m}^N z_{\ell' m'}^{N\star}\rangle_{\mathcal{N},{\rm psr}}&=\delta(f-f')\mathcal{N}(f) \delta_{\ell \ell'}\delta_{mm'}\,
\end{align}
where 
\be
\mathcal{N}(f)=\sum_i w_i^2 \mathcal{N}_i(f)\,.
\ee
Notice that one would obtain the same result by taking the noise average first, then the average over the positions. This term adds to the signal and to the pulsar shot noise in the covariance of the redshift multipoles, see Eq.\,(\ref{AllCovariances}).

\section{Leakage of the anisotropies into the binned HD curve}\label{AppLeak}

\begin{table*}
\centering
\footnotesize
\begin{tabular}{lccccccccc}
\hline\hline
Pulsar & $\alpha$ (J2000) & $\delta$ (J2000) & $T$ [yr] & $N_{\rm TOA}$ & $\Delta\eta_{\rm eff}$ [d] & $\sigma_i\equiv$ wRMS [$\mu$s] & $\sigma^{\rm med}_{w}$ [$\mu$s] & $\log_{10}A_{\rm RN}$ & $\gamma_{\rm RN}$ \\
\hline
J0030$+$0451 & 00:30:27.43 & $+$04:51:39.7 & 9.78 & 3347 & 1.07 & 2.27 & 3.65 & $-14.72^{+1.26}_{-1.29}$ & $4.60^{+2.27}_{-3.36}$ \\
J0613$-$0200 & 06:13:43.98 & $-$02:00:47.2 & 10.07 & 1750 & 2.10 & 0.94 & 1.36 & -- & -- \\
J0751$+$1807 & 07:51:09.16 & $+$18:07:38.5 & 10.08 & 2469 & 1.49 & 1.45 & 1.94 & -- & -- \\
J0900$-$3144 & 09:00:43.95 & $-$31:44:30.9 & 9.86 & 5525 & 0.65 & 3.27 & 3.14 & $-12.72^{+0.12}_{-0.13}$ & $1.19^{+0.44}_{-0.4}$ \\
J1012$+$5307 & 10:12:33.44 & $+$53:07:02.3 & 10.08 & 4188 & 0.88 & 1.05 & 1.81 & $-12.99^{+0.12}_{-0.1}$ & $1.25^{+0.37}_{-0.34}$ \\
J1022$+$1001 & 10:22:58.00 & $+$10:01:52.8 & 10.08 & 1804 & 2.04 & 0.88 & 2.05 & $-15.42^{+1.9}_{-2.44}$ & $3.79^{+3.04}_{-3.56}$ \\
J1024$-$0719 & 10:24:38.68 & $-$07:19:19.4 & 10.08 & 2112 & 1.74 & 1.07 & 2.37 & -- & -- \\
J1455$-$3330 & 14:55:47.97 & $-$33:30:46.4 & 9.27 & 2433 & 1.39 & 2.55 & 7.59 & $-13.28^{+0.27}_{-1.74}$ & $1.52^{+4.59}_{-1.37}$ \\
J1600$-$3053 & 16:00:51.90 & $-$30:53:49.4 & 9.91 & 2598 & 1.39 & 0.87 & 0.54 & -- & -- \\
J1640$+$2224 & 16:40:16.74 & $+$22:24:08.8 & 10.22 & 1546 & 2.41 & 1.03 & 3.44 & -- & -- \\
J1713$+$0747 & 17:13:49.53 & $+$07:47:37.5 & 10.08 & 4001 & 0.92 & 0.17 & 0.32 & $-13.73^{+0.37}_{-0.62}$ & $1.79^{+2.25}_{-1.42}$ \\
J1730$-$2304 & 17:30:21.67 & $-$23:04:31.1 & 9.93 & 1163 & 3.12 & 0.83 & 1.56 & -- & -- \\
J1738$+$0333 & 17:38:53.97 & $+$03:33:10.9 & 9.98 & 749 & 4.87 & 2.56 & 4.00 & -- & -- \\
J1744$-$1134 & 17:44:29.41 & $-$11:34:54.7 & 9.75 & 1541 & 2.31 & 0.45 & 0.95 & -- & -- \\
J1751$-$2857 & 17:51:32.69 & $-$28:57:46.5 & 9.43 & 305 & 11.29 & 2.48 & 3.40 & -- & -- \\
J1801$-$1417 & 18:01:51.07 & $-$14:17:34.5 & 9.74 & 384 & 9.26 & 3.20 & 4.30 & -- & -- \\
J1804$-$2717 & 18:04:21.13 & $-$27:17:31.3 & 9.54 & 648 & 5.38 & 1.98 & 5.80 & -- & -- \\
J1843$-$1113 & 18:43:41.26 & $-$11:13:31.1 & 10.08 & 736 & 5.00 & 2.36 & 1.42 & -- & -- \\
J1857$+$0943 & 18:57:36.39 & $+$09:43:17.2 & 9.98 & 1156 & 3.15 & 1.08 & 1.57 & -- & -- \\
J1909$-$3744 & 19:09:47.43 & $-$37:44:14.5 & 9.04 & 2289 & 1.44 & 0.28 & 0.32 & $-15.13^{+0.86}_{-0.64}$ & $5.72^{+1.21}_{-2.2}$ \\
J1910$+$1256 & 19:10:09.70 & $+$12:56:25.5 & 9.91 & 460 & 7.87 & 2.04 & 2.70 & -- & -- \\
J1911$+$1347 & 19:11:55.20 & $+$13:47:34.4 & 9.92 & 811 & 4.47 & 0.92 & 1.21 & -- & -- \\
J1918$-$0642 & 19:18:48.03 & $-$06:42:34.9 & 10.08 & 1138 & 3.24 & 1.37 & 1.92 & -- & -- \\
J2124$-$3358 & 21:24:43.85 & $-$33:58:44.9 & 9.68 & 1601 & 2.21 & 2.23 & 3.95 & -- & -- \\
J2322$+$2057 & 23:22:22.34 & $+$20:57:02.7 & 9.68 & 674 & 5.25 & 4.32 & 11.10 & -- & -- \\
\hline
\end{tabular}
\caption{The 25 pulsars of the EPTA DR2new dataset. Sky positions are from the DR2 timing solutions~\cite{EPTA_DR2_I} (epoch MJD 55000; J0030$+$0451, J1022$+$1001 and J1730$-$2304 are fitted in ecliptic coordinates and converted here to equatorial ones with the IAU 2006 obliquity~\cite{Capitaine:2003}; proper motions are neglected). The time span $T$ and the achromatic red-noise parameters (medians with 95\% intervals, for the favoured noise models only; ``--'' means no achromatic red noise in the favoured model) are from Table~4 of~\cite{EPTA_DR2_II} (Table~5 in the arXiv version). $N_{\rm TOA}$, the per-band median TOA uncertainties and the weighted RMS (wRMS) of the timing residuals are from Table~2.2 of~\cite{QuelquejayLeclere:2025thesis}. In~\eqref{PnHRS} we adopt $\sigma_i={\rm wRMS}$ and $\Delta\eta=\Delta\eta_{\rm eff}\equiv T/N_{\rm TOA}$, the mean TOA spacing; only the product $\sigma_i^2\Delta\eta$ enters the white-noise level. Since EPTA DR2 includes no ECORR, this product is the same whether per-TOA or per-epoch quantities are used. For comparison, $\sigma^{\rm med}_w$ is the inverse-variance combination of the per-band median uncertainties, $(\sigma^{\rm med}_w)^{-2}=N_{\rm TOA}^{-1}\sum_b N_b\sigma_b^{-2}$.}
\label{TabEPTA}
\end{table*}

This appendix derives the variance~\eqref{VarLeak} of the leakage of the anisotropies into the measured HD curve. Its two terms have a simple origin. Each pair of the bin leaks by its own amount, and if the pairs were independent their leakages would average down as $1/N_\beta$. The pairs which share a pulsar leak instead in the same way, in proportion to the anisotropy of the sky in the direction of that pulsar, and this common part averages down only as $1/N_p$. For given positions of the pulsars, the mean~\eqref{MeanGammabin} of the estimator of the curve is the HD curve plus the leakage $\lambda(\beta)$, which is the average over the $N_\beta$ pairs of the bin of the anisotropic part of the correlation of each pair,
\be\label{LeakDef}
\lambda(\beta)=\frac{1}{N_\beta}\sum_{i<j}\lambda_{ij}\,,\qquad\lambda_{ij}\equiv\sum_{L\ge1,M}\AmpGW_{LM}\,\mathcal M^{LM}_{ij}=\mathcal{M}_{ij}-\mu_{ij}\,.
\ee
The sky is fixed, and the $N_p$ pulsars are drawn independently and uniformly on the sky; $\langle\dots\rangle_{\rm psr}$ denotes the average over their positions, at fixed $N_\beta$. Since the mean of the leakage vanishes, by Eq.~\eqref{AvOrient}, its variance is
\be\label{LeakVarSum}
{\rm Var}_{\rm psr}(\lambda)=\frac{1}{N_\beta^2}\sum_{i<j}\,\sum_{k<l}\big\langle\lambda_{ij}\,\lambda_{kl}\big\rangle_{\rm psr}\,,
\ee
a double sum over the pairs of the bin.

The average over the positions is an integral over the direction of each pulsar, $\int\dd^2\gr{n}/4\pi$, and the double sum~\eqref{LeakVarSum} contains three kinds of products. Two pairs with no pulsar in common involve four independent positions: their leakages are independent and average to zero. A pair with itself gives the mean square leakage of one pair, which involves the function $G_L$ of Eq.~\eqref{GLHL}. Two different pairs which share a pulsar give the square of the leakage of that pulsar averaged over its partners, which involves $H_L$. Both averages follow from the transformation~\eqref{MLMrot} of the functions $\mathcal{M}_{LM}$ under rotations.

For a pair with itself we use the frame of Eq.~\eqref{GLHL}, with a pulsar at the pole and its partner at the angle $\beta$ in the plane $\varphi=0$. Since $Y_{\ell m}(\gr{e}_z)=\delta_{m0}\,[(2\ell+1)/4\pi]^{1/2}$, Eq.~\eqref{MLM} gives
\begin{align}\label{MLMframe}
\mathcal{M}_{LM}(\gr{e}_z,\gr{n}_\beta)&=(-1)^M\sqrt{\frac{2L+1}{4\pi}}\sum_{\ell\ell'}a^{\rm E}_{L\ell\ell'}\sqrt{\frac{2\ell+1}{4\pi}}\nonumber\\
&\quad\times\troisj{L}{\ell}{\ell'}{-M}{0}{M}\,Y_{\ell'M}(\beta,0)\,,
\end{align}
which is real, with $\mathcal{M}_{L\,-M}=(-1)^M\mathcal{M}_{LM}$. Any other pair of separation $\beta$ is obtained from this one by a rotation, which mixes the $\mathcal{M}_{LM}$ of a given $L$ with the unitary matrix $D^L$. The sum of their squared moduli is therefore the same for all pairs of separation $\beta$,
\be\label{GL}
\sum_{M}\big|\mathcal{M}_{LM}(\gr{n},\gr{n}')\big|^2=G_L(\beta)\,,
\ee
with $G_L$ given by Eq.~\eqref{GLHL}. For pulsars drawn uniformly, averaging over the positions of a pair of the bin is averaging over its orientations, and with~\eqref{MLMrot} and the orthogonality~\eqref{EqOrthogonalityDlmm} of the Wigner matrices,
\be
\big\langle\mathcal M^{LM}_{ij}\,\mathcal M^{L'M'\star}_{ij}\big\rangle_{\rm psr}=\delta_{LL'}\delta_{MM'}\,\frac{G_L(\beta)}{2L+1}\,.
\ee
With $C^{\AmpGW}_L=\sum_M|\AmpGW_{LM}|^2/(2L+1)$, each of these products gives $\langle\lambda_{ij}^2\rangle_{\rm psr}=\sum_{L\ge1}C^{\AmpGW}_L\,G_L(\beta)$.

For two pairs which share a pulsar, $(i,j)$ and $(i,k)$, the partners $\gr{n}_j$ and $\gr{n}_k$ of the shared pulsar are independent, so that the product averages to the square of the average of the leakage over the partners of pulsar $i$, averaged in turn over $\gr{n}_i$. We thus need the average of $\mathcal{M}_{LM}$ over the partners of a given pulsar. Let the pulsar be in the direction $\gr{n}$, and average over the directions $\gr{n}'$ at the angle $\beta$ from it. In the frame where $\gr{n}$ is the pole this is an average over the azimuth of the partner, which keeps only $M=0$, since $\mathcal{M}_{LM}$ depends on the azimuth as ${\rm e}^{\ii M\varphi}$. Rotating back with~\eqref{MLMrot}, and expressing the Wigner matrix with Eq.~\eqref{DlmmYslm},
\be\label{AvPartners}
\big\langle\mathcal{M}_{LM}(\gr{n},\gr{n}')\big\rangle_{\gr{n}'}=\sqrt{\frac{4\pi}{2L+1}}\;Y_{LM}(\gr{n})\,\mathcal{M}_{L0}(\gr{e}_z,\gr{n}_\beta)\,.
\ee
The leakage of a pulsar averaged over its partners is thus $\mathcal{M}_{L0}(\gr{e}_z,\gr{n}_\beta)$ times the multipole $L$ of the sky in the direction of the pulsar, $[4\pi/(2L+1)]^{1/2}\sum_M\AmpGW_{LM}Y_{LM}(\gr{n})$. By the addition theorem of the spherical harmonics, the sum over $M$ of the squared moduli of~\eqref{AvPartners} does not depend on $\gr{n}$, and is the function $H_L$ of Eq.~\eqref{GLHL},
\be\label{HL}
\sum_{M}\Big|\big\langle\mathcal{M}_{LM}(\gr{n},\gr{n}')\big\rangle_{\gr{n}'}\Big|^2=H_L(\beta)\,.
\ee
The orthogonality of the spherical harmonics then gives $\langle\lambda_{ij}\lambda_{ik}\rangle_{\rm psr}=\sum_{L\ge1}C^{\AmpGW}_L\,H_L(\beta)$. The two functions differ by the order of the operations. In $G_L$ the functions are squared and then averaged over the partners, in $H_L$ they are averaged and then squared, so that $H_L\le G_L$. For a bin of finite width, the averages over the partners include the separations of the bin, with the weight $\sin\beta$.

It remains to count the products. There are $N_\beta$ products of a pair with itself. A pulsar with $d$ partners in the bin enters $d(d-1)$ ordered products of two pairs which share it. For pulsars drawn uniformly, $d$ is a binomial variable, with $N_p-1$ trials and the probability $p_\beta=2N_\beta/[N_p(N_p-1)]$ that a pair falls in the bin, so that there are $N_p\langle d(d-1)\rangle=4N_\beta^2(N_p-2)/[N_p(N_p-1)]\simeq4N_\beta^2/N_p$ products of this kind. Adding the contributions and dividing by $N_\beta^2$ gives
\be\label{VarLeakExact}
{\rm Var}_{\rm psr}[\lambda(\beta)]=\sum_{L\ge1}C^{\AmpGW}_L\left[\frac{4(N_p-2)}{N_p(N_p-1)}\,H_L(\beta)+\frac{G_L(\beta)}{N_\beta}\right]\,,
\ee
which reduces to Eq.~\eqref{VarLeak} for $N_p\gg1$.

For the dipole the sums in Eq.~\eqref{MLMframe} can be done, and
\begin{align}\label{DipoleORF}
\mathcal{M}_{10}(\gr{e}_z,\gr{n}_\beta)&=\frac{1}{8\sqrt{3\pi}}\Big\{(1+\cos\beta)\nonumber\\
&\quad+3(1-\cos\beta)\Big[(1+\cos\beta)+4\ln\sin\frac\beta2\Big]\Big\}\,,\nonumber\\
\mathcal{M}_{1\,\pm1}(\gr{e}_z,\gr{n}_\beta)&=\mp\frac{\sin\beta}{8\sqrt{6\pi}}\Big\{1\nonumber\\
&\quad+3(1-\cos\beta)\Big[1+\frac{4}{1+\cos\beta}\ln\sin\frac\beta2\Big]\Big\}\,,
\end{align}
so that $G_1=\mathcal{M}_{10}^2+2\mathcal{M}_{11}^2$ and $H_1=\mathcal{M}_{10}^2$. These are the dipole overlap reduction functions of~\cite{Mingarelli:2013dsa} [their Eqs.~(63)], divided by $-4\pi$; in general our functions are theirs times $(-1)^L/4\pi$, the sign coming from the opposite convention for the direction of the waves. At $\beta=0$ the two functions coincide, $4\pi G_1=4\pi H_1=1/12$; $\mathcal{M}_{10}$ vanishes at $\beta\simeq$ $40^\circ$ and $101^\circ$, where the pairs which share a pulsar do not contribute to the leakage of a dipole.

We checked Eqs.~\eqref{MLMframe}--\eqref{DipoleORF} against a direct integration of the antenna patterns of the two pulsars over the directions of the waves, and the variance against random arrays of 40 and 100 pulsars, for bins of separation $30^\circ$--$40^\circ$, $80^\circ$--$100^\circ$ and $140^\circ$--$160^\circ$ and for $L=1$, 2 and 3. Equation~\eqref{VarLeakExact} agrees with the Monte Carlo within $5\%$, and Eq.~\eqref{VarLeak} within $7\%$.

\section{The EPTA DR2new array}\label{AppEPTA}

The EPTA DR2new dataset is defined in Sec.~\ref{SecDetection}, and the sources of the data of each pulsar are given in the caption of Table~\ref{TabEPTA}. The red noise is written with the normalisation of~\eqref{PnHRS} and $f_{\rm ref}=f_{\rm yr}$. Only seven pulsars have red noise. We neglect the DM noise, assuming that it is corrected (Sec.~\ref{SecNoise}). As white noise we take the weighted RMS of the DR2new residuals (Table~\ref{TabEPTA}), $\sigma_i={\rm wRMS}$, with $\Delta\eta=T/N_{\rm TOA}$. For white residuals this is the inverse-variance level, and it accounts approximately for the EFAC and EQUAD corrections; for pulsars with red noise it slightly overestimates the white level, so that our forecasts are conservative. The median TOA uncertainties would instead overestimate it for pulsars with a broad distribution of uncertainties, e.g.\ by a factor $2.6$ for J2322$+$2057. In both approaches the noise of each pulsar is filtered by the timing-model fit, which increases the errors by about $30\%$, twice as much as for the array of Table~\ref{tab:fiducial}. With the weights $w_i=1/N_p$, the noise~\eqref{DefNoisef} of the stochastic approach is the average of the noise spectra of the pulsars divided by $N_p$. Inverse-noise weights, $w_i\propto1/{\cal N}_i$ computed with the white noise only, are not useful here, because the two pulsars with the smallest noise, J1909$-$3744 and J1713$+$0747, would carry most of the weight, $\sum_iw_i^2\simeq0.5$, and the cross-correlations would be lost.

\makeatletter\addtocontents{toc}{\protect\let\protect\l@section\protect\l@sectionsaved}\makeatother%
\bibliography{HDbib}

\end{document}